\documentclass[final,3p,times,twocolumn]{elsarticle}

\usepackage{booktabs}
\usepackage{multirow}
\usepackage{makecell}
\usepackage{amsmath}
\usepackage{amssymb}
\usepackage{pifont}
\usepackage{algorithm}
\usepackage{algpseudocode}
\usepackage{subcaption}
\usepackage[table]{xcolor}
\usepackage{tikz}

\usepackage{xurl}
\usepackage[colorlinks=true,
            linkcolor=blue,   
            citecolor=blue,   
            urlcolor=blue]{hyperref}    
\definecolor{QPUTwinHeader}{HTML}{DCEAF5}
\definecolor{QPUTwinStripe}{HTML}{F3F7FA}
\definecolor{QPUTwinGroup}{HTML}{E8F0F7}
\definecolor{QPUTwinHighlight}{HTML}{DDF3EE}
\definecolor{QPUTwinNavy}{HTML}{17324D}
\definecolor{QPUTwinTeal}{HTML}{0B7285}
\definecolor{QPUTwinAlgorithm}{HTML}{F2F7FA}
\definecolor{QPUTwinMuted}{HTML}{607D8B}

\algrenewcommand{\alglinenumber}[1]{\textcolor{QPUTwinTeal}{\scriptsize #1}}
\algrenewcommand{\algorithmicrequire}{\textcolor{QPUTwinTeal}{\textbf{Require:}}}
\algrenewcommand{\algorithmicfor}{\textcolor{QPUTwinNavy}{\textbf{for}}}
\algrenewcommand{\algorithmicwhile}{\textcolor{QPUTwinNavy}{\textbf{while}}}
\algrenewcommand{\algorithmicif}{\textcolor{QPUTwinNavy}{\textbf{if}}}
\algrenewcommand{\algorithmicelse}{\textcolor{QPUTwinNavy}{\textbf{else}}}
\algrenewcommand{\algorithmicend}{\textcolor{QPUTwinNavy}{\textbf{end}}}
\algrenewcommand{\algorithmicreturn}{\textcolor{QPUTwinTeal}{\textbf{return}}}
\algrenewcommand{\algorithmiccomment}[1]{\hfill\textcolor{QPUTwinMuted}{\(\triangleright\) #1}}
\newsavebox{\qputalgobox}
\newenvironment{qputalgorithmic}[1][0]{%
  \setlength{\fboxsep}{6pt}%
  \begin{lrbox}{\qputalgobox}%
  \begin{minipage}{\dimexpr\linewidth-2\fboxsep\relax}%
  \begin{algorithmic}[#1]%
}{%
  \end{algorithmic}%
  \end{minipage}%
  \end{lrbox}%
  \noindent\colorbox{QPUTwinAlgorithm}{\usebox{\qputalgobox}}\par%
}

\DeclareRobustCommand{\cmark}{\textcolor{green!45!black}{\ding{51}}}
\DeclareRobustCommand{\xmark}{\textcolor{red!70!black}{\ding{55}}}
\DeclareRobustCommand{\pmark}{\tikz[baseline=-0.55ex]{\fill[orange!85!black] (0,0) -- (90:0.85ex) arc (90:270:0.85ex) -- cycle; \draw[orange!85!black, line width=0.45pt] (0,0) circle (0.85ex);}}
\newcommand{\qputwin}{\textsc{QPUTwin}}
\newcommand{\cHelios}{\cite{quantinuum2025helios,qcr2026helios}}
\newcommand{\cForte}{\cite{ionq2026forte,chen2024forte}}
\newcommand{\cAnkaa}{\cite{rigetti2024ankaa3}}
\newcommand{\cEmerald}{\cite{iqm2025emerald,qcr2025emerald}}
\newcommand{\cHeron}{\cite{javadiabhari2024qiskit}}
\newcommand{\cNighthawk}{\cite{javadiabhari2024qiskit}}
\newcommand{\cWillow}{\cite{cirq2026}}
\newcommand{\cAer}{\cite{javadiabhari2024qiskit,qiskitaer2026}}
\newcommand{\cQsim}{\cite{qsim2026}}
\newcommand{\cQulacs}{\cite{suzuki2021qulacs}}
\newcommand{\cCirq}{\cite{cirq2026}}
\newcommand{\cBraket}{\cite{braketsdk2026}}
\newcommand{\ket}[1]{\lvert #1\rangle}

\newcommand{\Tr}{\operatorname{Tr}}

\begin{document}

\begin{frontmatter}

\title{QPUTwin: Calibration-Faithful, Service-Oriented Digital Twins of Trapped-Ion and Superconducting Quantum Processors}

\author{Koustav Kumar Mondal\corref{cor1}}
\ead{koustavkumar.mondal@student.unimelb.edu.au}

\author{Rajkumar Buyya}
\ead{rbuyya@unimelb.edu.au}
\cortext[cor1]{Corresponding author}

\affiliation{organization={Quantum Cloud Computing and Distributed Systems (qCLOUDS) Lab, \\
School of Computing and Information Systems, The University of Melbourne},
city={Melbourne}, state={Victoria}, country={Australia}}

\begin{abstract}
Quantum processors are offered as shared cloud services, so compilation, scheduling, queueing and device topology affect the results and the response time that users obtain. Resource-management frameworks such as iQuantum and QFaaS describe a processor only by abstract attributes, and high-performance simulators do not model a device, a queue or a service. In this paper, we propose \qputwin{}, which provides calibration-faithful digital twins of seven commercial quantum processing units (QPUs) through a fault-tolerant and horizontally scalable service for the Open Quantum Assembly Language (OpenQASM). Four twins (Quantinuum Helios, IonQ Forte, Rigetti Ankaa-3 and IQM Emerald) use published device medians, and three (IBM Heron~r3, IBM Nighthawk and Google Willow) use the per-qubit and per-coupler calibration snapshots that IBM and Google published in their software development kits (SDKs). Each twin compiles a circuit exactly to the native gates of the vendor, routes it on the device topology, applies a noise model that reproduces each published gate fidelity and records whether each parameter is published or assumed, and schedules the gates in time. We compared \qputwin{} with Qiskit Aer, qsim, Qulacs, Cirq and the Amazon Braket simulators. The ideal output distributions agree to $1.2\times10^{-14}$, and \qputwin{} is the fastest noisy density-matrix engine from about ten qubits (3.2-15$\times$ faster than Qiskit Aer on one thread). A \qputwin{} job is faster than the emulation workflows of IBM and Google in 107 of 108 cases (geometric mean 4.8-10.2$\times$), and the IBM and Google twins agree with the noise models of the vendors to a median fidelity difference of at most 0.0014. The service handles 917 jobs/s with three orchestrators and completed all 96\,082 jobs of a ten-minute test in which every virtual CPU (vCPU) of the host was busy.
\end{abstract}


\end{frontmatter}

\section{Introduction}
\label{sec:intro}
\vspace{-0.3cm}
Quantum computers store information in qubits \cite{shehata2026bridging, beck2024integrating}. Unlike classical bits, qubits can exist in superposition and become entangled \cite{nahar2026qiov}. The hardware that holds and controls these qubits is called a quantum processing unit (QPU). QPUs are built in several ways, using superconducting circuits, trapped ions, neutral atoms or photons \cite{pan2024tensor}. Superconducting and trapped-ion devices are the most mature today. They are also costly and hard to maintain. Instead, commercial trapped-ion and superconducting quantum processors are operated as shared resources that users access remotely \cite{shehata2026bridging}. A circuit sent to such a processor passes through a software stack \cite{beck2024integrating}. The stack compiles the circuit for the device and maps it onto the device connectivity. It then queues the circuit with jobs from other users and returns the sampled outcomes \cite{cranganore2024paving}. So the performance that a user observes depends on this software stack as well as on the qubits. Many open problems in quantum computing are systems problems of this kind \cite{raj2026quantum}. Examples are compilation for different native gate sets~\cite{kusyk2021survey}, routing under limited connectivity~\cite{li2019sabre,nannicini2022optimal,peham2023optimal}, distribution of work across processors~\cite{ferrari2023modular,bisicchia2026cutshoot}, selection of the number of shots~\cite{bisicchia2026shots}, and execution of hybrid quantum-classical workloads as cloud services~\cite{nguyen2024qfaas,cicconetti2025serverless}. Experiments on these problems are slow, costly and hard to repeat on real hardware. Queue times are long, calibrations change between runs, and vendors do not expose their compilation internals or a breakdown of their latency. Two lines of research have addressed this problem separately. The first line builds models of quantum computing environments. iQuantum~\cite{nguyen2024iquantum} describes a processor by a record of attributes, such as qubit count, topology and error rates, to evaluate scheduling policies. QFaaS~\cite{nguyen2024qfaas} orchestrates quantum functions across providers, but it uses the software development kits (SDKs) of the vendors for compilation, noise and simulation. Cicconetti~\cite{cicconetti2025serverless} evaluates hybrid serverless platforms with a trace-driven simulator. None of these works executes a circuit with a device-level physical model. The second line builds faster simulators~\cite{hillmich2022approximating,pan2024tensor,li2026dagfusion,teranishi2025lazy,jiao2026communication,wei2025qutrefoil,cicero2025simulation,leonteva2026benchmarking}. These simulators compute quantum states exactly, but they do not model a device, a calibration, a schedule, a queue or a service.

Therefore, neither line can measure several effects that are important for systems research. A discrete-event model cannot show that a 20-qubit circuit routed on a square lattice requires the simulation of 24 qubits. A simulator cannot show that a routed circuit can lose up to 0.20 in fidelity while its qubits wait in the device schedule. Neither of them can divide the 6-7\,ms that a small job spends in a quantum cloud service into orchestration, network, compilation and simulation time. Quantum software testing has the same requirement. On real devices, noise makes test results ambiguous~\cite{muqeet2024mitigating}, and Ramalho et al.~\cite{ramalho2025testing} report the lack of realistic and reproducible execution environments as a main obstacle.

In this paper, we address this problem with \emph{quantum digital twins}. We define a digital twin as a classical model of a specific quantum processing unit (QPU) that reproduces the gates, connectivity, errors and timing of the device, and that is offered with the interface, scheduling behaviour and observability of the real cloud service. We propose \qputwin{}, an open-source system that provides twins of seven commercial processors: the trapped-ion Quantinuum Helios~\cHelios{} and IonQ Forte~\cForte{}, and the superconducting Rigetti Ankaa-3~\cAnkaa{}, IQM Emerald~\cEmerald{}, IBM Heron~r3~\cHeron{}, IBM Nighthawk~\cNighthawk{} and Google Willow~\cWillow{}. The main contributions of this paper are as follows:

\noindent\textbf{(C1) Calibration-faithful device models.} Each twin compiles the Open Quantum Assembly Language (OpenQASM) 2.0/3.x~\cite{cross2017openqasm,cross2022openqasm3} to the native gates of the vendor with a numerical certificate of exactness, enforces the device topology, and applies a composite noise channel whose depolarising strength reproduces each published average fidelity. Each parameter is tagged as published or assumed (Section~\ref{sec:devices}).

\noindent\textbf{(C2) A fused execution engine.} A fusion planner and an executor with lazy qubit activation and lazy permutation are used by the statevector and density-matrix engines. A single-buffer mode reduces the peak memory from $2\times$ to $1.5\times$ the size of the state. A batched trajectory executor runs many trajectories in one fused simulation and remains exact (Section~\ref{sec:engines}).

\noindent\textbf{(C3) A calibration-aware router.} The router first searches for a layout that needs no SWAP gates. If no such layout exists, it runs several trials of the SWAP-based bidirectional heuristic search (SABRE) router, selects the trial with the smallest compiled circuit, and then moves the routed circuit to the qubits with the best calibration (Section~\ref{sec:routing}).

\noindent\textbf{(C4) A fault-tolerant, fair and scalable service} with a durable lease-based job store, least-recently-served fair sharing, replica discovery and a high-availability (HA) gateway (Section~\ref{sec:service}).

\noindent\textbf{(C5) Additive latency telemetry} that divides each round trip into orchestration, network, compilation and engine time (Section~\ref{sec:telemetry}).

\noindent\textbf{(C6) An evaluation} against five simulators~\cAer{}\cQsim{}\cQulacs{}\cCirq{}\cBraket{}, the noise models and emulation workflows of the vendors, and the Qiskit transpiler~\cite{javadiabhari2024qiskit}, with closed-loop, open-loop, soak, burst, fairness and whole-host load tests (Section~\ref{sec:evaluation}).

A narrated video shows the twins at work, from compilation and noise to routing, load and fault recovery: \url{https://youtu.be/Gcb2OVOX6tg}. The rest of the paper is organised as follows. Section~\ref{sec:related} discusses related work. Section~\ref{sec:architecture} describes the system architecture. Sections~\ref{sec:devices}-\ref{sec:telemetry} describe the device models, the execution engines, the routing method, the service and the telemetry. Section~\ref{sec:evaluation} reports the evaluation. Section~\ref{sec:threats} discusses threats to validity, and Section~\ref{sec:conclusion} concludes the paper. The appendices give additional diagrams and results.

\begin{table*}[ht]
\caption{Feature comparison with related systems (\cmark{} provided, \pmark{} partial, \xmark{} not provided; FaaS: function as a service; DQC: distributed quantum computing; SOTA: state of the art).}
\label{tab:features}
\centering
\small
\setlength{\tabcolsep}{3.2pt}
\resizebox{\textwidth}{!}{%
\rowcolors{3}{QPUTwinStripe}{white}
\begin{tabular}{@{}l c ccccc cccc ccc@{}}
\toprule
\rowcolor{QPUTwinGroup}
& & \multicolumn{5}{c}{\textbf{Systems \& orchestration}} & \multicolumn{4}{c}{\textbf{Device fidelity}} & \multicolumn{3}{c}{\textbf{Execution \& evidence}} \\
\cmidrule(lr){3-7}\cmidrule(lr){8-11}\cmidrule(l){12-14}
\rowcolor{QPUTwinHeader}
\textbf{Work} & \textbf{Venue} &
\makecell{Resource\\orchestr.} & \makecell{Distributed\\execution\\(service/FaaS)} & \makecell{Fault-tolerant\\scheduling} & \makecell{Low\\latency\\(measured)} & \makecell{Scala-\\bility} &
\makecell{Native-gate\\compilation} & \makecell{Topology\\enforcement\\\& routing} & \makecell{Calibrated\\noise +\\provenance} & \makecell{Gate-\\timing\\model} &
\makecell{State-level\\execution} & \makecell{Latency\\decompo-\\sition} & \makecell{Cross-\\validated\\vs.\ SOTA} \\
\midrule
\rowcolor{QPUTwinGroup}
\multicolumn{14}{@{}l}{\textit{Quantum cloud, serverless and resource-management frameworks}} \\
iQuantum~\cite{nguyen2024iquantum} & SPE'24 & \cmark & \pmark & \xmark & \xmark & \cmark & \xmark & \pmark & \pmark & \pmark & \xmark & \xmark & \xmark \\
QFaaS~\cite{nguyen2024qfaas} & FGCS'24 & \cmark & \cmark & \xmark & \pmark & \cmark & \xmark & \xmark & \xmark & \xmark & \pmark & \xmark & \xmark \\
Serverless model~\cite{cicconetti2025serverless} & TQE'25 & \pmark & \pmark & \xmark & \pmark & \pmark & \xmark & \xmark & \xmark & \xmark & \xmark & \xmark & \xmark \\
Cut\&Shoot~\cite{bisicchia2026cutshoot} & TQE'26 & \cmark & \cmark & \pmark & \xmark & \cmark & \xmark & \xmark & \xmark & \xmark & \pmark & \xmark & \xmark \\
DQC compiler~\cite{ferrari2023modular} & TQE'23 & \pmark & \pmark & \xmark & \xmark & \cmark & \pmark & \pmark & \xmark & \xmark & \xmark & \xmark & \xmark \\
\midrule
\rowcolor{QPUTwinGroup}
\multicolumn{14}{@{}l}{\textit{High-performance simulation and emulation}} \\
Lazy qubit reordering~\cite{teranishi2025lazy} & TQC'25 & \xmark & \pmark & \xmark & \xmark & \cmark & \xmark & \xmark & \xmark & \xmark & \cmark & \xmark & \xmark \\
DAG gate fusion~\cite{li2026dagfusion} & TQE'26 & \xmark & \xmark & \xmark & \xmark & \xmark & \xmark & \xmark & \xmark & \xmark & \cmark & \xmark & \xmark \\
CPU+GPU clusters~\cite{jiao2026communication} & TPDS'26 & \xmark & \pmark & \xmark & \xmark & \cmark & \xmark & \xmark & \xmark & \xmark & \cmark & \xmark & \xmark \\
Emulator benchmark~\cite{leonteva2026benchmarking} & TQC'26 & \xmark & \xmark & \xmark & \xmark & \cmark & \xmark & \xmark & \xmark & \xmark & \cmark & \xmark & \cmark \\
\midrule
\rowcolor{QPUTwinHighlight}
\textbf{\qputwin{} (this work)} & - & \cmark & \cmark & \cmark & \cmark & \cmark & \cmark & \cmark & \cmark & \cmark & \cmark & \cmark & \cmark \\
\bottomrule
\end{tabular}}
\end{table*}

\vspace{-0.5cm}
\section{Related Work}
\label{sec:related}
\vspace{-0.3cm}

We divide prior work into four research lines. Table~\ref{tab:features} compares the most closely related systems, and Appendix Figure~\ref{fig:landscape} places the works of all four lines on a timeline.

\noindent\textbf{(i) Classical simulation of quantum circuits.} Exact simulation stores the $2^n$ amplitudes of a statevector or the $4^n$ entries of a density matrix. Several methods reduce the memory. Approximate decision diagrams reduce the size at a controlled loss of fidelity~\cite{hillmich2022approximating}, tensor-network contraction on graphics processing units (GPUs) simulates circuits that are too wide for a statevector~\cite{pan2024tensor}, and matrix-product-state emulators perform best at utility scale on central processing unit (CPU) hardware~\cite{leonteva2026benchmarking}. Other methods reduce data movement in statevector simulation. Li et al.\ derive larger gate fusions from the dependence directed acyclic graph (DAG)~\cite{li2026dagfusion}, Teranishi et al.\ delay and combine qubit reorderings across GPUs~\cite{teranishi2025lazy}, and Jiao et al.\ optimise partitioning and communication together on CPU+GPU clusters~\cite{jiao2026communication}. Special hardware increases the capacity further, for example the field-programmable gate array (FPGA) simulator Qu-Trefoil~\cite{wei2025qutrefoil}. Cicero et al.\ review these techniques~\cite{cicero2025simulation}. The production simulators Qiskit Aer~\cAer{}, qsim~\cQsim{}, Qulacs~\cQulacs{}, Cirq~\cCirq{} and the Amazon Braket local simulators~\cBraket{} implement many of these methods, and Section~\ref{sec:evaluation} compares \qputwin{} with all five. These works simulate abstract circuits. They do not model a specific device, and their engines are libraries and not services.

\noindent\textbf{(ii) Compilation and qubit mapping.} In general, the mapping of a circuit onto limited connectivity is a nondeterministic polynomial-time hard (NP-hard) problem. The bidirectional SABRE heuristic~\cite{li2019sabre}, which the Qiskit transpiler uses~\cite{javadiabhari2024qiskit}, is the reference method for heuristic routing. Nannicini et al.\ formulate assignment and routing as an integer program~\cite{nannicini2022optimal}, Peham et al.\ find subarchitectures that are sufficient for optimal mapping~\cite{peham2023optimal}, Steinberg et al.\ study how the topology affects noise-aware assignment~\cite{steinberg2022topological}, and Ye et al.\ consider the effect of SWAP choices on each other~\cite{ye2024mutual}. Li et al.\ build benchmarks with known near-optimal solutions~\cite{li2025qknob}, and Kusyk et al.\ survey the field~\cite{kusyk2021survey}. Compilation for trapped ions~\cite{chang2025drivethrough,yale2025realization} and noise-aware gate reordering~\cite{saravanan2022pauli} are further topics. These compilers produce circuits, but they do not execute them under the noise and timing of the device. Therefore, they estimate the fidelity cost of a mapping instead of measuring it.

\noindent\textbf{(iii) Quantum cloud and resource management.} QFaaS runs hybrid code as serverless functions on Kubernetes and reports response times of 49-180\,ms for functions that use simulators~\cite{nguyen2024qfaas}. iQuantum is a discrete-event toolkit for the evaluation of scheduling and offloading policies across the quantum cloud-edge continuum~\cite{nguyen2024iquantum}, and Cicconetti evaluates hybrid serverless platforms with a trace-driven simulator~\cite{cicconetti2025serverless}. Other works distribute work by cutting circuits across processors~\cite{bisicchia2026cutshoot}, by compiling for networked processors~\cite{ferrari2023modular} and by stopping shots adaptively~\cite{bisicchia2026shots}, and quantum networks have their own simulators~\cite{diadamo2021qunetsim,wu2024parallel}. In all of these works, the processor is either a remote provider whose internals are not visible or a record of attributes that does not change any quantum state.

\noindent\textbf{(iv) Noise in testing and benchmarking.} Russo et al.\ show that the benefit of error mitigation depends on the platform and the benchmark~\cite{russo2023testing}. Pelofske et al.\ show that zero-noise extrapolation increases the measured quantum volume~\cite{pelofske2024increasing}. Muqeet et al.\ show that tests on ideal simulators cannot distinguish faults from noise~\cite{muqeet2024mitigating}, and Ramalho et al.\ list noise among the main obstacles to testing quantum programs~\cite{ramalho2025testing}. Each of these studies needs an execution environment that has the noise of a specific device, is repeatable and can be observed.

\noindent\textbf{(v) Research gaps.} These four lines leave four gaps. \textbf{G1}: simulators do not model devices, so the fidelity and size cost of compilation cannot be measured. \textbf{G2}: compilers estimate fidelity instead of executing circuits under calibrated noise and timing. \textbf{G3}: cloud frameworks orchestrate abstract or opaque processors and do not report a decomposed latency. \textbf{G4}: noise-aware evaluation has no reproducible environment in which each parameter has a recorded source. \qputwin{} addresses G1, G2 and G4 by executing compiled circuits under calibrated device models with provenance tags, and G3 by running these models inside a fault-tolerant service with telemetry.
Table~\ref{tab:features} compares related systems on eleven capabilities in three groups. We do not give credit for a capability that a work delegates to an external SDK, or that it states as a goal without describing a mechanism. Table~\ref{tab:features} shows two results. (1) The systems columns and the device columns are complementary across prior work. The frameworks that orchestrate and scale do not model device physics, and the engines that execute circuits exactly do not have a service layer. (2) The evidence columns are almost empty. Only the emulator benchmark of Leonteva et al.~\cite{leonteva2026benchmarking} cross-validates against independent simulators, and no work divides the latency that a user observes into its components. Section~\ref{sec:threats} states the limits of \qputwin{}, including that its job store coordinates replicas on a single host.

\vspace{-0.5cm}
\section{System Architecture}
\label{sec:architecture}
\vspace{-0.3cm}

\begin{figure}[t]
\centering
\includegraphics[width=\columnwidth]{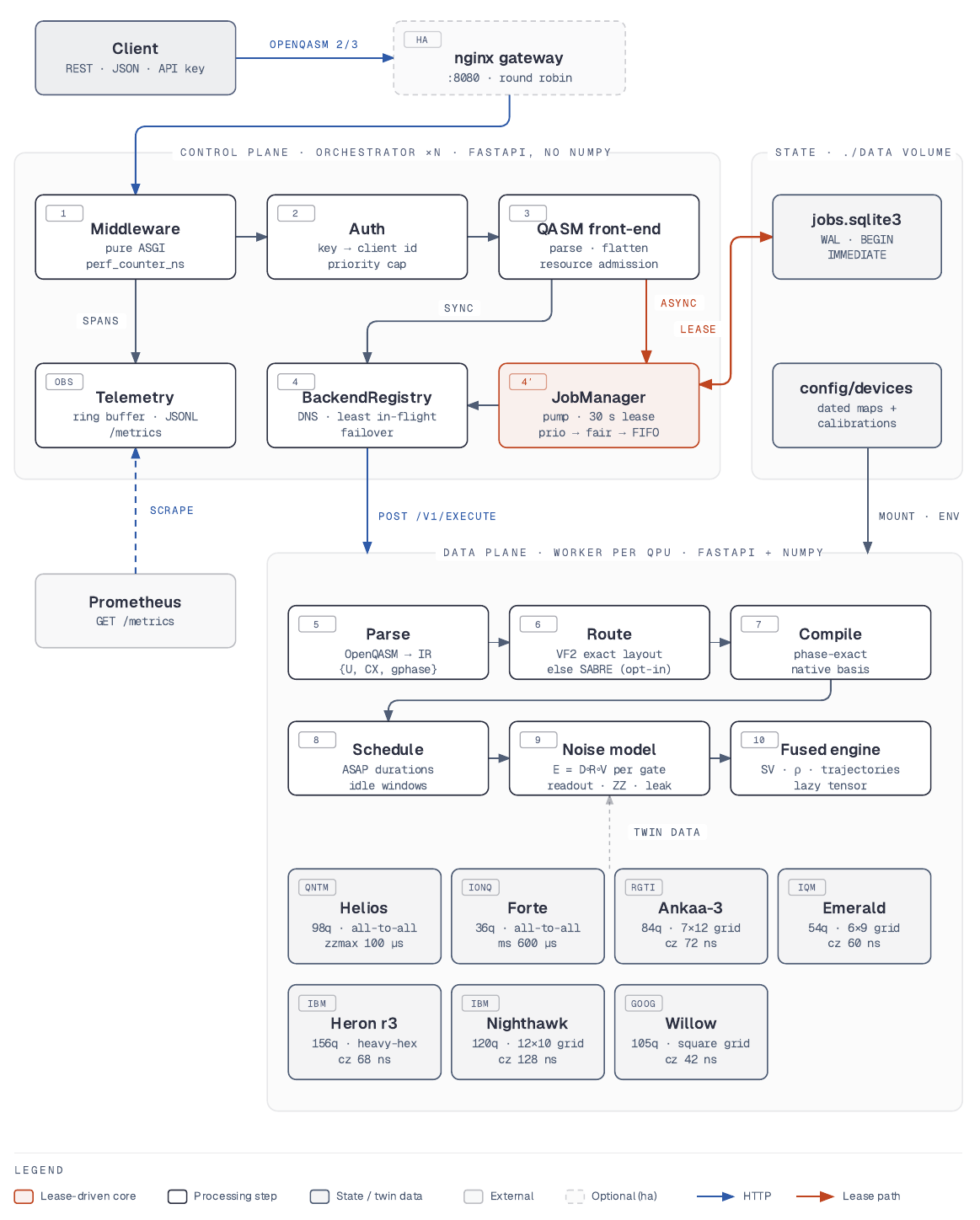}
\caption{\qputwin{} architecture: control plane (steps 1-4), shared state, and one worker per processor (steps 5-10).}
\label{fig:architecture}
\end{figure}

\qputwin{} has two tiers (Figure~\ref{fig:architecture}). The \emph{orchestrator} performs the functions of the control plane of a provider. It authenticates clients and limits their priorities by key, checks the syntax of the program, admits the job against the resources of the target device, queues and dispatches asynchronous jobs, and collects the telemetry. The orchestrator does not check topology or native gates. These checks take place inside the twin, in the same way as inside the compiler of a vendor, so that the latency of rejecting an invalid program can be measured separately from the latency of executing a valid program. The \emph{workers} perform the functions of a device. One container image runs as seven services, and an environment variable selects the device module. Each service can be replicated. The orchestrator finds the replicas through the Domain Name System (DNS) of the container network and sends each request to the replica with the fewest requests in flight.
\begin{table*}[!ht]
\caption{Modelled processors (QCCD: quantum charge-coupled device; MS: M{\o}lmer-S{\o}rensen gate). The Ankaa-3 and Emerald coupling maps are synthetic lattices; the Heron~r3, Nighthawk and Willow maps and calibrations are the vendors' published snapshots.}
\label{tab:devices}
\centering
\small
\resizebox{\textwidth}{!}{%
\rowcolors{2}{QPUTwinStripe}{white}
\begin{tabular}{@{}llllrll@{}}
\toprule
\rowcolor{QPUTwinHeader}
\textbf{Twin} & \textbf{Sources} & \textbf{Technology} & \textbf{Connectivity} & \textbf{Qubits} & \textbf{Native gates (1Q $\cdot$ 2Q)} & \textbf{CX realised with} \\
\midrule
Quantinuum Helios & \cHelios & trapped ion ($^{137}$Ba$^{+}$, QCCD) & all-to-all & 98 & \texttt{u1q}, virtual \texttt{rz} $\cdot$ \texttt{zzmax}, \texttt{rzz} & 1 ZZMax \\
IonQ Forte & \cForte & trapped ion ($^{171}$Yb$^{+}$) & all-to-all & 36 & \texttt{gpi}, \texttt{gpi2}, virtual \texttt{rz} $\cdot$ \texttt{ms}, \texttt{zz} & 1 MS~\cite{sorensen1999quantum} \\
Rigetti Ankaa-3 & \cAnkaa & superconducting & $7\times12$ lattice & 84 & \texttt{rx}$(k\pi/2)$, virtual \texttt{rz} $\cdot$ \texttt{cz}, \texttt{iswap} & 1 CZ \\
IQM Emerald & \cEmerald & superconducting & $6\times9$ lattice & 54 & \texttt{prx}, virtual \texttt{rz} $\cdot$ \texttt{cz} & 1 CZ \\
IBM Heron r3 & \cHeron & superconducting & heavy-hex (\texttt{ibm\_boston}) & 156 & \texttt{sx}, \texttt{x}, virtual \texttt{rz} $\cdot$ \texttt{cz} & 1 CZ \\
IBM Nighthawk & \cNighthawk & superconducting & $12\times10$ lattice (\texttt{ibm\_miami}) & 120 & \texttt{sx}, \texttt{x}, virtual \texttt{rz} $\cdot$ \texttt{cz} & 1 CZ \\
Google Willow & \cWillow & superconducting & square grid (\texttt{willow\_pink}) & 105 & \texttt{phased\_xz}, virtual \texttt{rz} $\cdot$ \texttt{cz} & 1 CZ \\
\bottomrule
\end{tabular}}
\end{table*}
\begin{table*}[ht]
\caption{Provenance of the packaged calibration (device medians; $^{\S}$ medians of a vendor snapshot that also gives every qubit and coupler).}
\label{tab:provenance}
\centering
\small
\resizebox{\textwidth}{!}{%
\rowcolors{2}{QPUTwinStripe}{white}
\begin{tabular}{@{}lccccccc@{}}
\toprule
\rowcolor{QPUTwinHeader}
\textbf{Twin} & \textbf{1Q fidelity} & \textbf{2Q fidelity} & \textbf{Readout} & \textbf{Gate durations} & \textbf{$T_1$/$T_2$ ($\mu$s)} & \textbf{Published / assumed fields} & \textbf{Sources} \\
\midrule
Quantinuum Helios & 0.999975 (P) & 0.99921 (P) & 0.99967 (P) & A & not modelled$^{\ast}$ & 3 / 6 & \cHelios \\
IonQ Forte & 0.9998 (P) & 0.996 (P) & 0.995 (P) & A (Aria values) & A (Aria values) & 4 / 10 & \cite{ionq2026forte,microsoft2026ionq} \\
Rigetti Ankaa-3 & 0.999 (A) & 0.990 (P, iSWAP) & 0.97 (A) & 72\,ns iSWAP (P), rest A & A & 2 / 9 & \cAnkaa \\
IQM Emerald & 0.9993 (P) & 0.995 (P) & 0.97 (A) & A & 54.7 / 16.6 (P$^\dagger$) & 4 / 5 & \cite{iqm2025emerald,qcr2025emerald,vu2026dicke} \\
IBM Heron r3$^{\S}$ & 0.99986 (P) & 0.99873 (P) & 0.9956 (P) & 32 / 68\,ns, read-out 2.2\,$\mu$s (P) & 292 / 353 (P) & 13 / 1 & \cHeron \\
IBM Nighthawk$^{\S}$ & 0.99980 (P) & 0.99707 (P) & 0.9821 (P) & 32 / 128\,ns, read-out 2.4\,$\mu$s (P) & 330 / 242 (P) & 12 / 2 & \cNighthawk \\
Google Willow$^{\S}$ & 0.99973 (P) & 0.99725 (P) & 0.9928 (P) & 25 / 42\,ns, read-out 600\,ns (P) & 70.2 / 49.0 (P / P$^\ddagger$) & 10 / 0 & \cWillow \\
\bottomrule
\end{tabular}}
\end{table*}
For a synchronous request, the orchestrator parses the program, converts it to the basis $\{U, \mathrm{CX}\}$ (CX: controlled-NOT) in which OpenQASM defines its standard library~\cite{cross2017openqasm,cross2022openqasm3}, checks it against the qubit count of the device and the memory budget of the worker, and forwards it. The worker parses the program again and keeps vendor-native gates as opaque gates, so that each of them maps to one hardware operation. Then the worker routes the program if the client requests routing, compiles it to native gates, schedules it in time, compacts it onto the qubits that it uses, selects an engine, and simulates and samples it. The worker returns the counts together with compilation, noise and timing reports (Appendix Figure~\ref{fig:pipeline}). For an asynchronous request, the orchestrator writes the job to a durable job store and then acknowledges it. Any orchestrator instance can claim and execute the job (Section~\ref{sec:service}).

The design follows three principles. (1) The twin rejects a program that violates the device connectivity and reports the statement and the qubit pair that cause the violation. The program is routed only if the client requests routing, and the cost of routing is then reported. (2) Each device parameter has a provenance tag, synthetic coupling maps are labelled as synthetic, and a strict mode refuses noisy runs that use unpublished values. (3) Each latency component is a duration measured in one process with a monotonic clock, so that the components add up to the totals. The orchestrator and the workers share one core library (Appendix Figure~\ref{fig:classes}). The orchestrator imports only the parts of the library that do not use numpy, which keeps its container image small.

\vspace{-0.5cm}
\section{Calibration-Faithful Device Models}
\label{sec:devices}
\vspace{-0.3cm}

This section describes the native gates and the compilation, the calibration data, the noise channel and the timing model of the twins. Each value that a twin uses has a recorded source.

\vspace{-0.4cm}
\subsection{Devices, native gates and exact compilation}
\label{sec:native}
Table~\ref{tab:devices} lists the seven twins and their coupling graphs (Appendix Figure~\ref{fig:topologies}). The compiler (Appendix Figure~\ref{fig:compiler}) does not use any vendor or third-party SDK at run time. It fuses the runs of single-qubit gates on each qubit. It rewrites each CX as $e^{i\varphi}(L_1\otimes L_2)\,E\,(R_1\otimes R_2)$, where $E$ is the native entangler of the device: one ZZMax gate, one M{\o}lmer-S{\o}rensen (MS) gate~\cite{sorensen1999quantum} or one controlled-Z (CZ) gate. It merges the local factors into the neighbouring single-qubit blocks and resynthesises each block in the form $V=e^{i\alpha}R_z(\zeta)R(\theta,\phi)$ with ZYZ Euler angles. The device realises this form with its native single-qubit gate and a virtual $R_z$. Each step is exact, so the compiler checks each job numerically: the unitary of the native circuit equals the unitary of the source circuit, including the global phase, to below $10^{-12}$. This certificate is returned with the result. The twins remove the couplers that the IBM snapshots mark as inactive (1 of 176 on Heron and 7 of 218 on Nighthawk). Therefore, a job that needs one of these couplers is rejected, as it would fail on the device. Each two-qubit operation must use an edge of the remaining graph; otherwise, the job is rejected before any engine runs.

\begin{figure}[ht]
\centering
\includegraphics[width=\columnwidth]{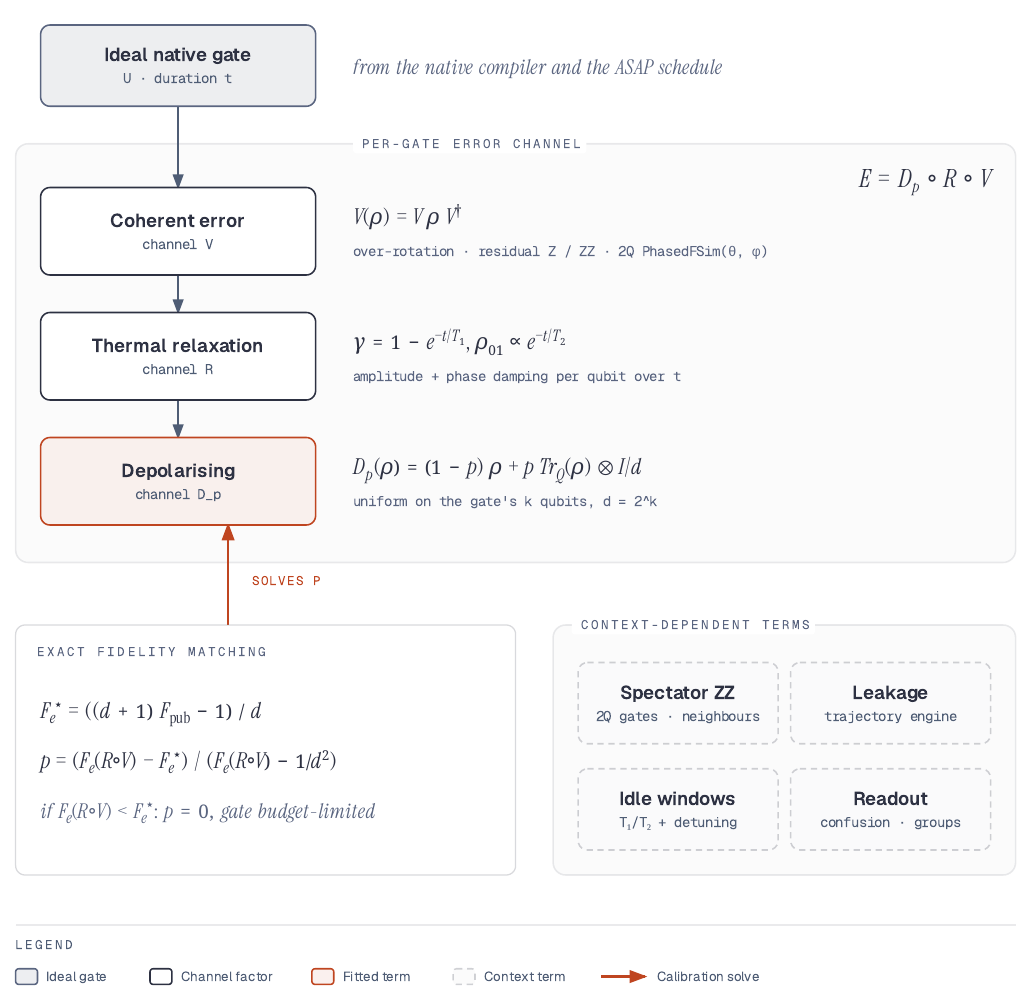}
\caption{Composite error channel applied after each physical gate.}
\label{fig:noise}
\end{figure}

\vspace{-0.4cm}
\subsection{Calibration data and provenance}
\label{sec:calibration}
Each twin uses a calibration file in which every field has a provenance tag (Appendix Figure~\ref{fig:calibration}). The four median-based twins (Helios, Forte, Ankaa-3 and Emerald) use device medians from vendor publications. The IBM and Google twins use the calibration snapshots that the vendors publish in their SDKs: \texttt{ibm\_boston} for Heron~r3 and \texttt{ibm\_miami} for Nighthawk (both dated 17 April 2026 and included in Qiskit~\cite{javadiabhari2024qiskit}), and \texttt{willow\_pink} for Willow (16 August 2024, included in Cirq~\cite{cirq2026}). These snapshots give a value for each qubit and each coupler: coherence times, asymmetric readout errors, gate errors and gate lengths, and for Willow the signed entangler angle errors of each coupler. A converter produces the \qputwin{} calibration files from these snapshots offline. It converts the Pauli errors of Google to average gate errors ($e_{\mathrm{avg}}=\tfrac{d}{d+1}e_{\mathrm{P}}$). Google does not publish $T_2$ for Willow, so the converter derives it with the formula of the Cirq noise model and tags it as derived. Table~\ref{tab:provenance} summarises the data.\footnote{In Table~\ref{tab:provenance}, P: published by the vendor; P$^\dagger$: published third-party characterisation; P$^\ddagger$: derived from published data; A: assumed (a value typical of the technology, recorded with its reason); $^{\ast}$: the coherence of hyperfine qubits is much longer than the circuit durations, so memory error is included in the gate infidelity. The assumed fields of the IBM twins are $T_2$ values limited to $2T_1$ on four qubits and the reset duration of Nighthawk.} For the median-based twins, the gate fidelities come from vendor publications, and few durations and coherence times are published.

\begin{figure*}[ht]
\centering
\begin{subfigure}[b]{0.5\textwidth}
\centering
\includegraphics[width=\linewidth,height=0.3\textheight,keepaspectratio]{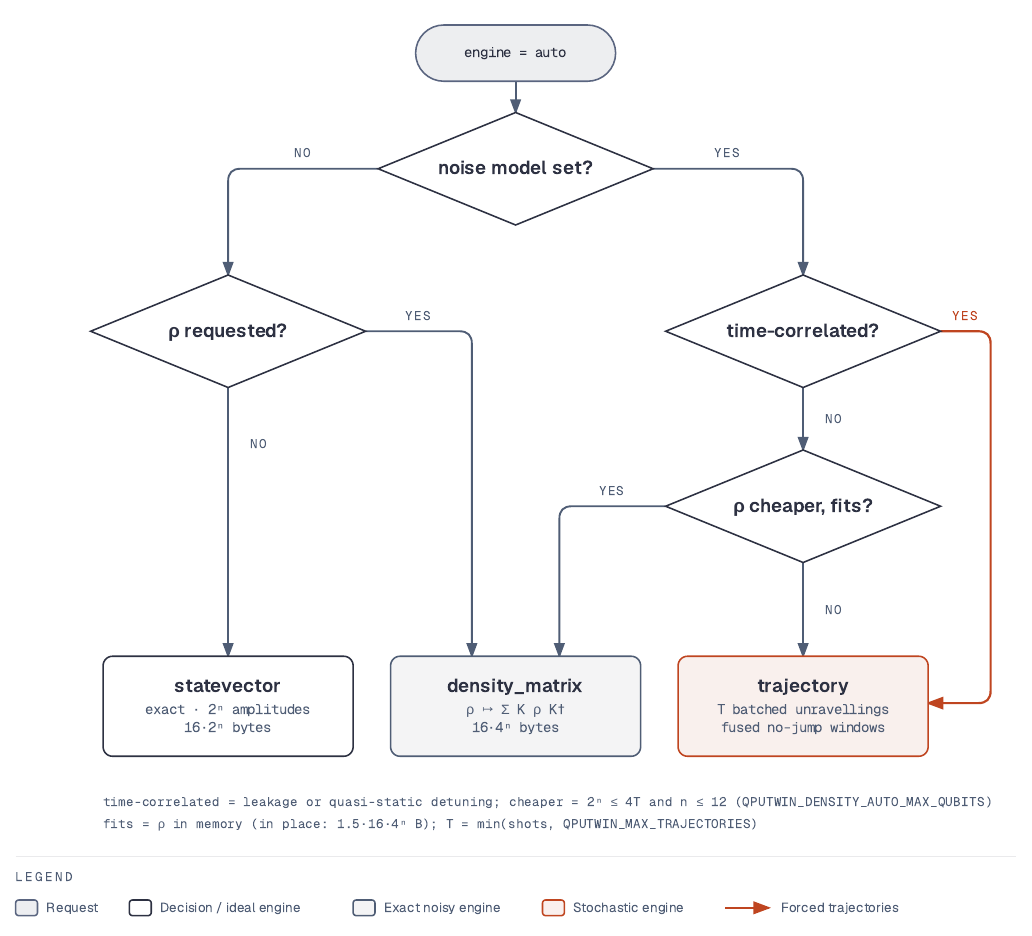}
\caption{Engine selection (\texttt{engine = auto})}
\end{subfigure}\hfill
\begin{subfigure}[b]{0.46\textwidth}
\centering
\includegraphics[width=\linewidth,height=0.3\textheight,keepaspectratio]{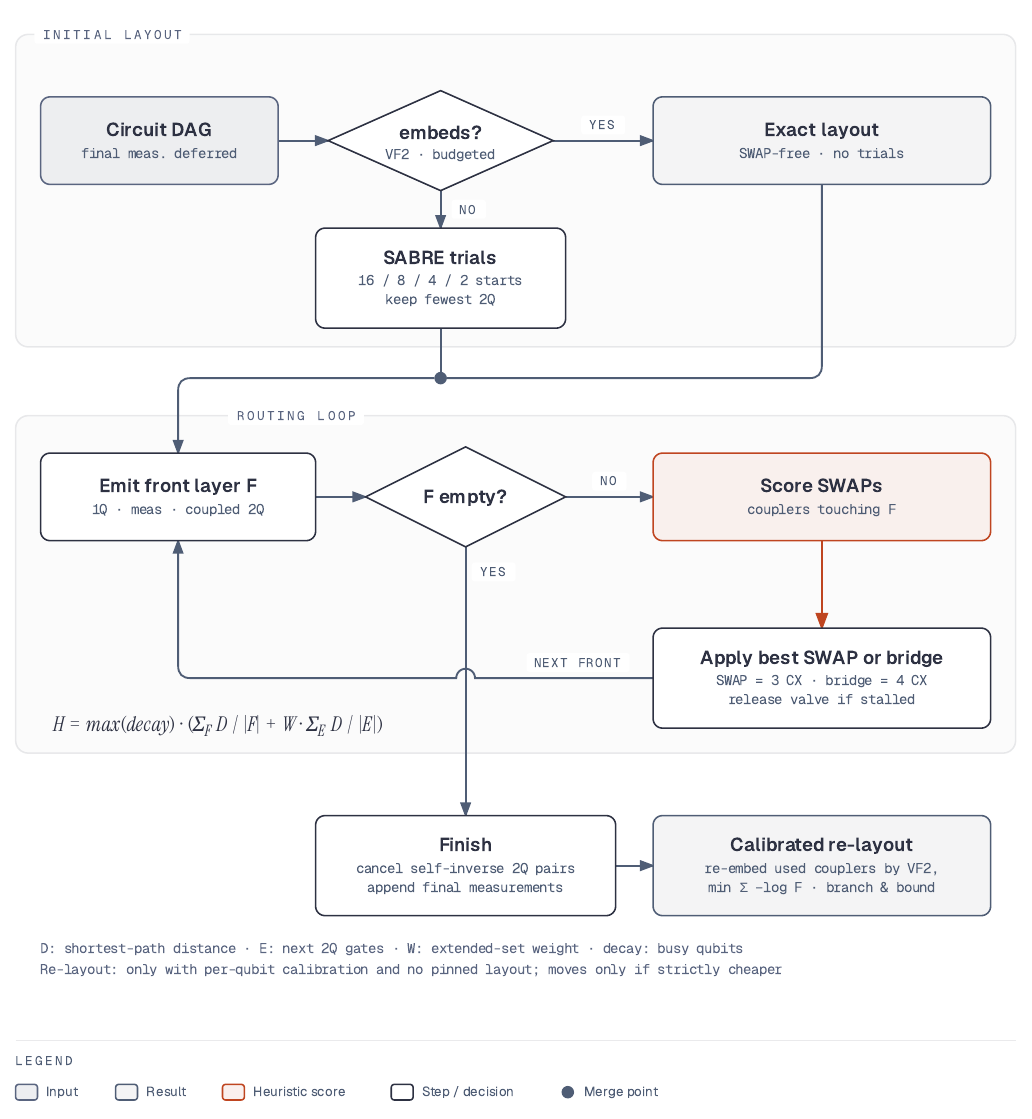}
\caption{Exact-layout-first routing}
\end{subfigure}
\caption{(a) Automatic engine selection by noise, cost model ($2^n\le4T$) and memory; (b) exact-layout-first routing: a SWAP-free embedding is tried before SABRE trials, and the smallest compiled circuit is kept.}
\label{fig:engineselect}
\end{figure*}
For Forte, the durations and coherence times are the values that IonQ published for its earlier Aria system~\cite{microsoft2026ionq}, and they are tagged as assumed. Each noisy result lists the parameters that it used, grouped by provenance, and in strict mode a worker refuses any noisy run that uses an assumed value. Results that depend on assumed durations should be read as model predictions. These are mainly the absolute hardware times and the idle-decoherence penalty of the median-based twins. For the IBM and Google twins, all durations are published, and IBM also publishes the delay between shots (250\,$\mu$s on Heron and 4\,ms on Nighthawk).

\vspace{-0.4cm}
\subsection{Composite noise channel}
\label{sec:noise}
After each physical gate $U$ on $k$ qubits ($d=2^k$), the twin applies the channel $\mathcal{E}=\mathcal{D}_p\circ\mathcal{R}\circ\mathcal{V}$ (Figure~\ref{fig:noise}). The coherent term $\mathcal{V}$ over-rotates the gate, $U\mapsto U^{1+\epsilon}$, adds a residual $Z$ or $ZZ$ phase and, on two-qubit gates, adds a residual phased fermionic-simulation gate $\mathrm{PhasedFSim}(\theta,\varphi)$. Google publishes $\theta$ and $\varphi$ for each Willow coupler. The relaxation term $\mathcal{R}$ applies amplitude damping with $\gamma=1-e^{-t/T_1}$ and pure dephasing so that the coherences decay as $e^{-t/T_2}$ during the gate duration $t$. The depolarising term is $\mathcal{D}_p(\rho)=(1-p)\rho+p\,\Tr_Q(\rho)\otimes I/d$. If $p$ were set independently, the error of $\mathcal{R}$ and $\mathcal{V}$ would be counted twice. Therefore, \qputwin{} computes $p$ as follows. The published average gate fidelity $F$ is converted to an entanglement fidelity~\cite{nielsen2002simple}, $F_e^{\star}=((d+1)F-1)/d$, and the following identities hold:
\begin{equation}
\begin{aligned}
F_e(\mathcal{D}_p\circ\mathcal{X})
  &= (1-p)\,F_e(\mathcal{X})+\frac{p}{d^2},\\
F_e(\mathcal{R}\circ\mathcal{V})
  &= \frac{1}{d^2}\sum_k\bigl|\Tr(K_kV)\bigr|^2.
\end{aligned}
\end{equation}
where $\{K_k\}$ are the Kraus operators of $\mathcal{R}$. The depolarising probability for which the composite channel reaches the target fidelity is
\begin{equation}
p=\frac{F_e(\mathcal{R}\circ\mathcal{V})-F_e^{\star}}{F_e(\mathcal{R}\circ\mathcal{V})-1/d^2}.
\label{eq:solve}
\end{equation}
If relaxation and coherent error alone are larger than the published error, Eq.~\eqref{eq:solve} gives a negative value. In this case, the twin sets $p=0$ and reports the gate as budget-limited. This applies to 6 of the 182 couplers of Willow. The test suite checks on a Choi state that the composite channel reaches the target fidelity to $10^{-10}$. Each twin also applies the following error terms when calibration data exist, and each term can be switched on or off: relaxation in every idle window of the schedule, $ZZ$ crosstalk on coupled spectator qubits, reset errors, independent or correlated readout errors, a phenomenological leakage model, and quasi-static detuning drawn once per trajectory. The last term gives a Gaussian Ramsey decay instead of an exponential decay.

\vspace{-0.5cm}
\subsection{Gate-duration model}
\label{sec:timing}
An as-soon-as-possible (ASAP) schedule assigns a start time to each native operation. It uses the gate durations, the parallelism limits of the device and, for Helios, the ion-transport time of its quantum charge-coupled device (QCCD) architecture. For IonQ Forte, we assume that one entangling gate runs at a time, because IonQ does not publish its gate parallelism. The schedule gives the estimated hardware time per shot and per job, and the idle windows in which the noise model applies relaxation (Appendix Figure~\ref{fig:schedule}). For example, on Emerald a four-qubit Greenberger-Horne-Zeilinger (GHZ) circuit completes its gates after 340\,ns and spends the other 1\,500\,ns of a 1.84\,$\mu$s shot in readout. On Helios, the same circuit takes 490\,$\mu$s, and the last qubit of the chain waits 220\,$\mu$s before its first entangling gate.

\vspace{-0.5cm}
\section{Execution Engines}
\label{sec:engines}
\vspace{-0.3cm}

\qputwin{} has three engines: an ideal statevector engine, an exact density-matrix engine for noisy circuits, and a Monte-Carlo trajectory engine for wide noisy circuits and time-correlated noise. The automatic selection (Figure~\ref{fig:engineselect}a) uses a measured cost model. A fused density-matrix step costs about $4^n$ operations, and a batched trajectory step costs about $T\cdot2^n$ operations for $T$ trajectories. Therefore, the density matrix is used if $2^n\le4T$, if it fits in memory and if $n\le12$; otherwise, trajectories are used. Circuits that measure only at the end are simulated once and then sampled exactly by inverting their cumulative distribution function (CDF). Mid-circuit measurement, reset and feed-forward use binomial shot branching. A memory guard rejects any job that does not fit in memory and reports the largest width that would fit.

\vspace{-0.4cm}
\subsection{Gate fusion planner}
If gates are applied one at a time, the state is read and written several times for each gate, and the memory bandwidth limits the performance. Therefore, \qputwin{} fuses the native gate list before execution (Algorithm~\ref{alg:plan}). The planner keeps several open blocks on disjoint qubits, and these blocks commute. A gate is added to the blocks that it touches if their union does not exceed the width limit. Otherwise, the blocks that prevent this are emitted first. A block of diagonal gates is stored as its diagonal and can grow to twelve qubits, because a diagonal costs one multiplication per amplitude for any width. Adding a $g$-qubit gate to a $k$-qubit block contracts the gate into the rows of the block matrix in $O(2^{g}\cdot 4^{k})$ operations, instead of $O(8^k)$ operations for a full matrix product. The statevector engine uses dense blocks of up to five qubits. The density-matrix engine treats each gate, channel and reset as a superoperator on the row and column axes of its qubits, so a gate and the noise after it form one block.

\begin{algorithm}[t]
\caption{Greedy DAG-aware fusion planner}
\label{alg:plan}
\scriptsize
\begin{qputalgorithmic}[1]
\Require native gates $(A_i, M_i)$ in program order; dense limit $K$; diagonal limit $K_d\ge K$
\State $\mathcal{O}\gets\emptyset$ \Comment{open blocks, pairwise disjoint}
\For{each gate $(A, M)$}
  \State $T\gets\{B\in\mathcal{O}: B.\mathit{axes}\cap A\neq\emptyset\}$
  \State $\lambda(S)\gets K_d$ if $M$ and all blocks in $S$ are diagonal, else $K$
  \If{$|A\cup\bigcup_{B\in T}B.\mathit{axes}|>\lambda(T)$}
    \State sort $T$ by (dense first if $M$ is diagonal, width)
    \While{$T\neq\emptyset$ \textbf{and} $|A\cup\bigcup_{B\in T}B.\mathit{axes}|>\lambda(T)$}
      \State emit $\mathrm{pop}(T)$; remove it from $\mathcal{O}$
    \EndWhile
  \EndIf
  \If{$T\neq\emptyset$}
    \State merge $T$ by tensor product into one block; absorb $(A,M)$ by row contraction
  \Else
    \State open a new block for $(A,M)$
  \EndIf
\EndFor
\State emit the remaining open blocks in creation order; merge consecutive diagonal blocks up to $K_d$
\State set fused entries with $|m_{ij}|<10^{-15}$ to zero
\end{qputalgorithmic}
\end{algorithm}

\vspace{-0.4cm}
\subsection{Lazily activated, lazily permuted executor}
\begin{figure}[t]
\centering
\includegraphics[width=\columnwidth]{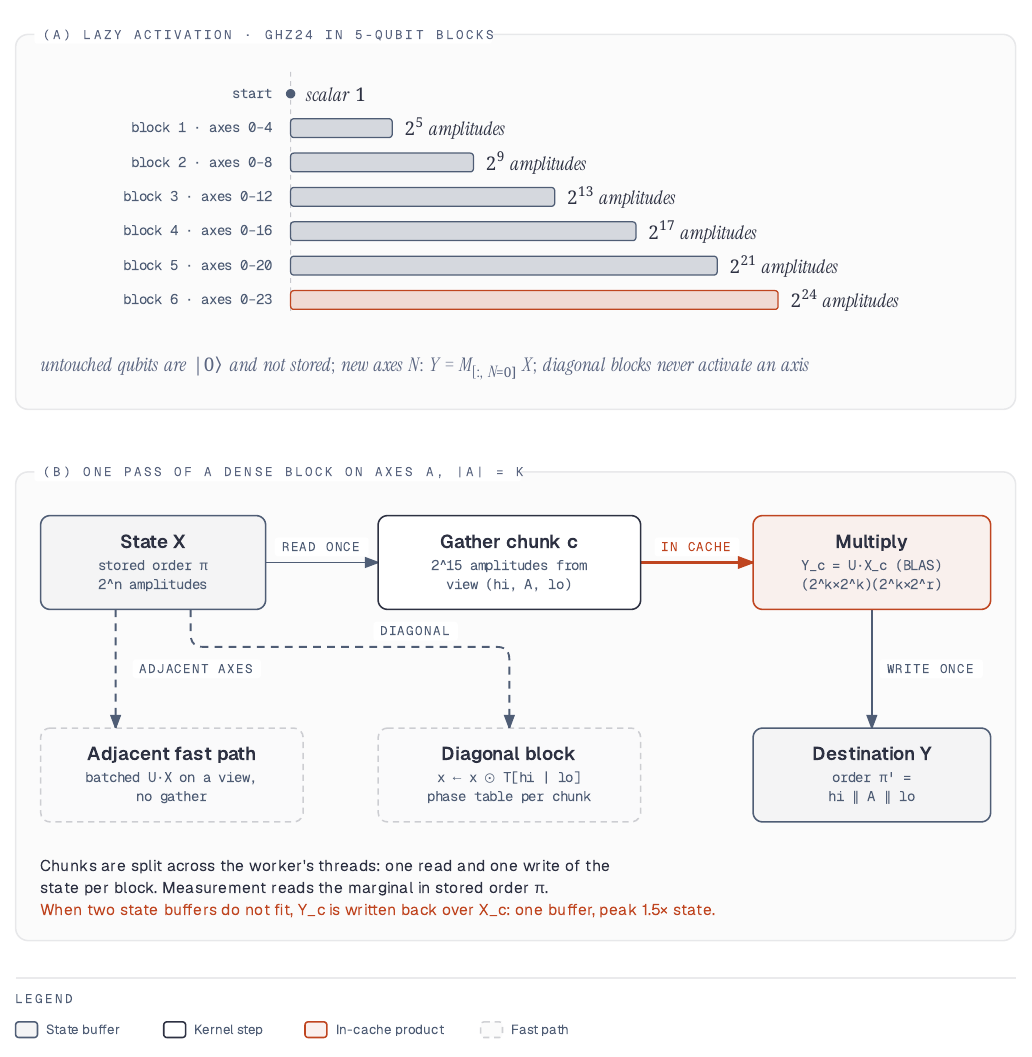}
\caption{Fused executor: (a) lazy activation of qubits; (b) one gather-multiply pass of a dense block.}
\label{fig:executor}
\end{figure}

The executor manages the stored tensor in two lazy ways (Figure~\ref{fig:executor}). (1) \emph{Lazy activation}: a qubit that no block has touched is in the state $\ket{0}$ and is not stored, so the state starts as a scalar. If a dense block $M$ reaches new axes $N$, only the columns of $M$ whose bits on $N$ are zero are used, and the tensor grows by a factor of $2^{|N|}$. For this reason, a GHZ chain reaches its full size only in its last block. (2) \emph{Lazy permutation}: the executor keeps a map from tensor positions to logical axes and changes it only when necessary. A block on adjacent axes is one batched product and needs no data movement. For other blocks, the axes are gathered chunk by chunk into a buffer of $2^{15}$ amplitudes that fits in the cache, and the multiplication is done in this buffer. Thus, the state is read and written once per block. Large products are divided among a thread pool whose size is the CPU quota of the worker.
Normally, the executor writes each block into a second buffer. If two buffers do not fit in memory but one buffer does, the memory guard switches to a \emph{single-buffer mode}. In this mode, blocks are applied in place, and only a full reordering of the axes needs a new buffer. The peak memory is reduced from $2\times$ to $1.5\times$ the size of the state, and the speed is 5-17\% lower. Two numerical details affect the speed. (1) Fused matrices contain rounding residues such as $\cos(\pi/2)\approx6\times10^{-17}$. Over many blocks, these residues become denormal numbers, which processors handle about two orders of magnitude more slowly. Therefore, entries below $10^{-15}$ are set to zero. (2) Measurement does not use the standard qubit order. The marginal distribution is computed in the stored order and sampled with a two-level inverse CDF, and only the sampled outcomes are relabelled.

\vspace{-0.4cm}
\subsection{Batched trajectory executor}
\label{sec:trajectories}
\begin{figure}[t]
\centering
\includegraphics[width=\columnwidth]{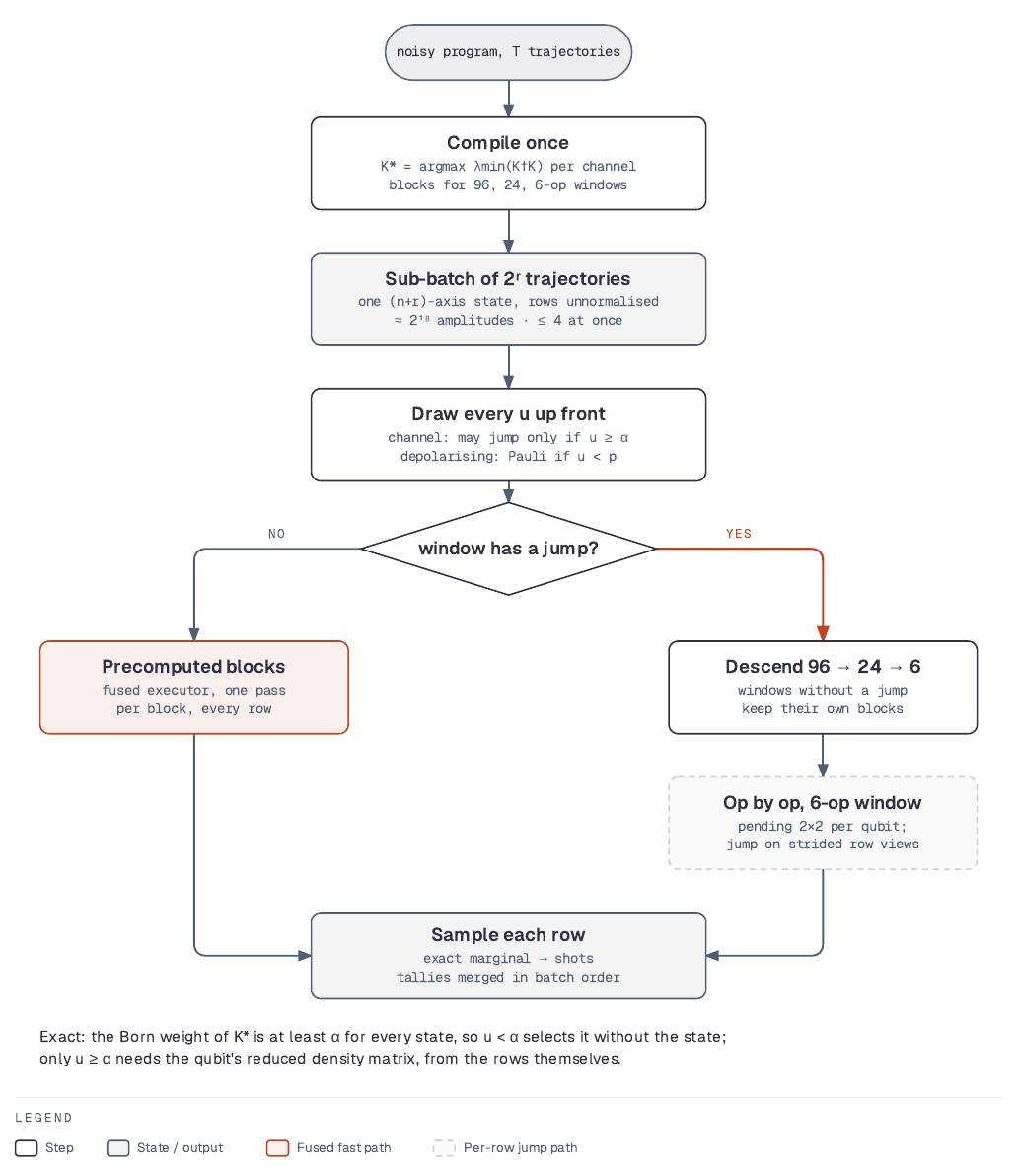}
\caption{The batched trajectory executor: every random number of a sub-batch is drawn first, windows without a jump run as precomputed fused blocks, and only the smallest window around a jump runs operation by operation.}
\label{fig:trajexec}
\end{figure}

A trajectory replaces each noise channel by a random choice of one of its Kraus operators. If $T$ trajectories are run one at a time, they cost $T$ unfused simulations and one reduced density matrix per channel to obtain the branch probabilities. \qputwin{} runs a program without branches (that is, without leakage, resets or quasi-static detuning) on a batched executor that uses the fused executor. The method uses the following property. For a Kraus channel $\{K_k\}$, let $K^\star$ be the operator for which $E^\star=K^{\star\dagger}K^\star$ has the largest smallest eigenvalue $\alpha=\lambda_{\min}(E^\star)$. For every state $\rho$, the branch probability of $K^\star$ is $\mathrm{Tr}(E^\star\rho)/\mathrm{Tr}\,\rho\ge\alpha$. Therefore, a uniform random number $u<\alpha$ selects $K^\star$ for any state, and only $u\ge\alpha$ requires the reduced density matrix of the qubit. For a relaxation channel, $1-\alpha$ is of the order of $10^{-4}$ to $10^{-3}$ per gate. The executor uses this property in four steps (Figure~\ref{fig:trajexec}). (1) A sub-batch draws all its random numbers first, so it knows in advance which operations can jump. (2) The $2^r$ trajectories of a sub-batch share one $(n+r)$-axis state of about $2^{18}$ amplitudes, in which the $r$ extra axes index the trajectory. (3) The gates and the no-jump operators $K^\star$ are fused once per job into blocks for aligned windows of 96, 24 and 6 operations. A window without a jump runs its precomputed blocks, and only the smallest window that contains a jump runs operation by operation. (4) A jump changes only its own rows through strided views, so the batch is never reordered. Each sub-batch has its own random stream, so the results do not depend on the number of threads. At most four sub-batches run at the same time, because more threads made the execution slower on the 16-core host owing to the Python interpreter lock.
At 500{,}000 trajectories on calibrated twins with five-fold noise, $\chi^2$ tests against $5\times10^{6}$ density-matrix shots give $p=0.17$-0.66, and the number of jumps equals that of the sequential method within one standard deviation. The fused statevector and density-matrix engines agree with the per-gate reference kernels to below $10^{-12}$ on random circuits for all seven devices.

\vspace{-0.5cm}
\section{Exact-Layout-First, Calibration-Aware Routing}
\label{sec:routing}
\vspace{-0.3cm}

Routing is optional, so that the cost of connectivity can be compared with rejection (Figure~\ref{fig:engineselect}b). The router first searches for an exact layout, that is, a subgraph monomorphism of the interaction graph of the circuit into the coupling graph. It uses a VF2-style backtracking search~\cite{cordella2004vf2} with a limit on the number of steps. Circuits whose interaction graphs are chains, ladders or small stars, such as GHZ and Bernstein-Vazirani circuits, are placed without SWAP gates. If no exact layout exists, a SABRE router~\cite{li2019sabre} refines several initial layouts. Each trial routes the whole circuit, produces the native circuit and applies an exact cancellation pass that uses gate commutation. The trial with the fewest two-qubit gates is selected. The number of trials depends on the circuit size (16, 8, 4 or 2). We check that the routed state equals the source state, relabelled by the final layout, to $10^{-9}$.

SABRE minimises the number of SWAPs but does not use calibration data. On the IBM Heron snapshot, routing without calibration places a seven-qubit GHZ chain on qubit 46, which had a $T_1$ of 8\,\textmu s and a readout error of 8\%. Therefore, after routing, \qputwin{} searches for another placement of the routed circuit in which each used coupler is still a coupler, in the same way as the VF2PostLayout pass of Qiskit~\cite{javadiabhari2024qiskit}. It scores each candidate with the calibration of the twin:
\begin{equation}
C=\sum_{e\in\mathcal{E}}-\ln F_{2q}(e)+\sum_{q\in\mathcal{Q}}-\ln F_{1q}(q)+\sum_{q\in\mathcal{M}}-\ln\bigl(1-\bar\epsilon_{\mathrm{ro}}(q)\bigr),
\end{equation}
where $\mathcal{E}$, $\mathcal{Q}$ and $\mathcal{M}$ are the used couplers, the used qubits and the measured qubits, $F_{2q}$ is the entangler fidelity, $F_{1q}$ is the single-qubit fidelity and $\bar\epsilon_{\mathrm{ro}}$ is the mean readout error. A branch-and-bound search of up to 50{,}000 steps moves the circuit only to a placement with a lower cost. The SWAP count, the gate list and the ideal output do not change. The re-layout is used only for twins with per-qubit calibration.

\vspace{-0.5cm}
\section{Fault-Tolerant, Fair and Scalable Service}
\label{sec:service}
\vspace{-0.3cm}

A scheduler, a workflow engine or a load test can use a twin only if the twin behaves like a cloud service. Asynchronous jobs (Appendix Figure~\ref{fig:async}) are stored in a SQLite database that all orchestrator instances on a host share. A claim is atomic and enforces a capacity for each backend, so $N$ orchestrators never overload a worker. A claimed job has a lease that its owner renews. If an instance fails, its leases expire, and another instance puts the job back in the queue. A job that reaches its maximum number of attempts (three by default) is marked as failed. Each job has a seed, so a repeated execution returns the same counts, and at-least-once delivery is therefore safe. Within a backend, jobs are ordered by priority, then by the number of jobs of the client that are already running, then by the time at which the client was last served, and then by submission order (Algorithm~\ref{alg:claim}). The key of the last service time is needed when a processor has a single dispatch slot. In this case, the running count is zero for every client whenever the slot becomes free. Without this key, the order becomes first-come-first-served, and one client that submits many jobs can delay all other clients.
\begin{algorithm}[t]
\caption{Atomic claim with priority and least-recently-served fair share}
\label{alg:claim}
\scriptsize
\begin{qputalgorithmic}[1]
\Require backend $b$, capacity $c_b$, owner $o$, lease $\ell$
\State \textbf{begin transaction}
\If{$|\{\text{jobs of } b \text{ in state RUNNING}\}|\ge c_b$}
  \State \textbf{commit}; \Return none
\EndIf
\State $j\gets\arg\min$ over queued jobs of $b$ of $\bigl(-\mathit{priority},\ \mathit{running}(\mathit{client}),\ \mathit{served}(b,\mathit{client}),\ \mathit{seq}\bigr)$
\State mark $j$ RUNNING with owner $o$, lease $\mathit{now}+\ell$, attempts $+1$
\State $\mathit{served}(b, j.\mathit{client})\gets 1+\max_{x}\mathit{served}(b,x)$
\State \textbf{commit}; \Return $j$
\end{qputalgorithmic}
\end{algorithm}
Worker replicas are found through DNS. Orchestrator replicas share the job store behind an nginx gateway (Appendix Figure~\ref{fig:ha}). Application programming interface (API) keys separate clients and limit their priorities, and Prometheus metrics and readiness probes support operation. When one of two orchestrators was stopped normally, no jobs were lost. When an orchestrator received \texttt{SIGKILL} during a job, the lease expired, the job was executed again and it returned the same counts.

\vspace{-0.5cm}
\section{Additive Latency Telemetry}
\label{sec:telemetry}
\vspace{-0.3cm}

Each response contains a telemetry record of durations that are measured with \texttt{perf\_\allowbreak counter\_\allowbreak ns} inside a single process. Workers report durations and not timestamps, so the clock difference between containers does not affect the measurement. The record satisfies three identities, which the test suites check on each response:
\begin{equation}
\begin{aligned}
t_{\mathrm{total}}    &= t_{\mathrm{orch}} + t_{\mathrm{worker}},\\
t_{\mathrm{dispatch}} &= t_{\mathrm{net}}  + t_{\mathrm{worker}},\\
t_{\mathrm{QPU}}      &= t_{\mathrm{sim}}  + t_{\mathrm{sample}}.
\end{aligned}
\end{equation}
where $t_{\mathrm{orch}}$ includes ingress, validation, routing, queueing, network transfer and response assembly, and $t_{\mathrm{worker}}$ includes parsing, routing, native compilation, the engine and a remainder that is reported explicitly (Appendix Figures~\ref{fig:wbs} and~\ref{fig:syncseq}). A World Wide Web Consortium (W3C) \texttt{Server-Timing} header repeats the main spans, and each record is added to a JavaScript Object Notation Lines (JSONL) dataset for offline analysis.

\vspace{-0.5cm}
\section{Performance Evaluation}
\label{sec:evaluation}
\vspace{-0.3cm}

We evaluate \qputwin{} with seven research questions (RQs). \textbf{RQ1}: Are the results correct? \textbf{RQ2}: What do the twins predict for the seven devices? \textbf{RQ3}: How fast are the engines compared with other simulators, and what is the largest job that they can run? \textbf{RQ4}: How good are the compiler and the router? \textbf{RQ5}: How does the service perform under load? \textbf{RQ6}: Do an independent noise model and the noise models of the vendors give the same noisy results as the twins? \textbf{RQ7}: How does a twin compare with the emulation workflows of the vendors?

\begin{figure}[ht]
    \centering
    \includegraphics[width=0.8\columnwidth]{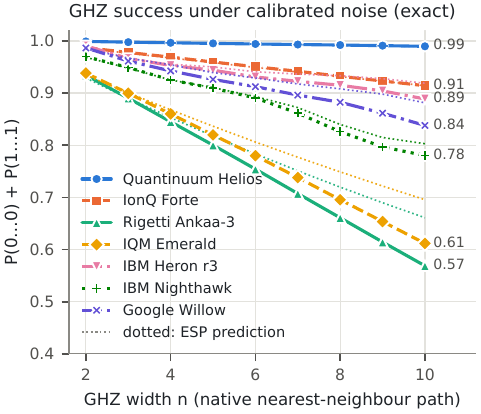}

    \vspace{0.3cm}

    \includegraphics[width=\columnwidth]{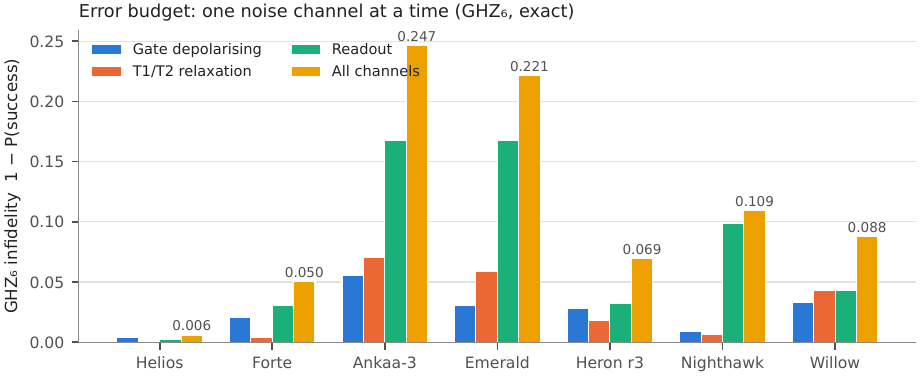}

    \caption{Top: GHZ success under calibrated noise and the product-of-fidelities estimate; bottom: GHZ$_6$ error budget by channel.}
    \label{fig:fidelity}
\end{figure}

\vspace{-0.4cm}
\subsection{Experimental setup}
All experiments ran on a virtual machine (from Melbourne Cloud) with 16 virtual CPUs (vCPUs) of an AMD EPYC 9474F and 62\,GB of memory, with Docker~29.9, Python~3.13 and numpy~2.5. The clients, the seven workers and the orchestrator ran on the same machine. Unless stated otherwise, each worker was limited to 4 CPUs and 12\,GiB, and threading in the Basic Linear Algebra Subprograms (BLAS) was disabled so that the number of threads was controlled explicitly. The capacity test, the throughput comparison and the saturation test use other configurations, which we describe with each test. We compared Qiskit~2.6.1~\cite{javadiabhari2024qiskit} with Aer~0.18.2~\cite{qiskitaer2026}, the Amazon Braket SDK~1.127.6 with its default simulator~1.42.0~\cite{braketsdk2026}, Cirq~1.7.0~\cite{cirq2026}, qsimcirq~0.22.1~\cite{qsim2026} and Qulacs~0.6.14~\cite{suzuki2021qulacs}. The workloads are nine circuit families generated with a fixed seed: GHZ, Bernstein-Vazirani~\cite{bernstein1997quantum}, a hardware-efficient ansatz (HEA) for the variational quantum eigensolver (VQE)~\cite{kandala2017hardware}, Trotterised Ising, the quantum approximate optimisation algorithm (QAOA) with $p=2$~\cite{farhi2014qaoa}, the Cuccaro adder~\cite{cuccaro2004new}, mirror circuits~\cite{proctor2022measuring}, a quantum Fourier transform (QFT) adder~\cite{draper2000addition} and quantum-volume-style (QV-style) random circuits~\cite{cross2019qv}. The simulator comparison used four rules. (1) All other simulators received the same $\{U,\mathrm{CX}\}$ gate list, which the Qiskit parser produced once, while \qputwin{} compiled the source program to Helios-native gates itself. (2) Each point is the best of three repetitions of simulation plus 1024 shots. (3) The time of \qputwin{} is its engine time (simulation plus sampling). It does not include parsing and compilation, because the other simulators also receive a parsed gate list. (4) \qputwin{} reports results in complex128 and in complex64, because qsim runs only in single precision. The one-thread and 16-thread runs are in-process; the four-thread runs time the running \qputwin{} service with its telemetry against Aer, qsim and Qulacs (Braket and Cirq use a single thread).

\vspace{-0.4cm}
\subsection{RQ1: Correctness}
For all nine families at 4, 8, 12 and 16 qubits (up to 65\,536 outcomes), the ideal output distributions of \qputwin{}, Aer, Braket, Cirq and Qulacs agree to $1.2\times10^{-14}$, and those of qsim, which uses single precision, agree to $1.2\times10^{-7}$ (Appendix Figure~\ref{fig:correctness}). In addition, 616 unit and integration tests and 47 tests against the running system pass. These tests check, among other properties, that each closed-form gate equals the matrix exponential of its generator, that native compilation is exact on random circuits, that trajectories converge to the exact density matrix with all Markovian terms enabled, and that the telemetry identities hold on each response. The error of the trajectory engine decreases from 0.066 at $T=10$ to 0.014 at $T=1000$, approximately as $T^{-1/2}$, and both dephasing models give their analytic Ramsey curves (Appendix Figure~\ref{fig:trajectory}).
\begin{table*}[ht]
\caption{Ideal statevector time at 24 qubits (bold: fastest).}
\label{tab:sv}
\centering
\scriptsize
\rowcolors{2}{QPUTwinStripe}{white}
\begin{tabular}{@{}llrrrrrrr@{}}
\toprule
\rowcolor{QPUTwinHeader}
\textbf{Circuit} & \textbf{Threads} & \textbf{\qputwin{}} & \textbf{\qputwin{} c64} & \textbf{Aer~\cAer} & \textbf{qsim~\cQsim{} (c64)} & \textbf{Qulacs~\cQulacs} & \textbf{Braket~\cBraket} & \textbf{Cirq~\cCirq} \\
\midrule
GHZ & 1 & 70\,ms & \textbf{58\,ms} & 2.09\,s & 273\,ms & 395\,ms & 396\,ms & 487\,ms \\
QV-style & 1 & 8.72\,s & 5.26\,s & 24.8\,s & \textbf{2.48\,s} & 86.6\,s & 23.1\,s & 249\,s \\
QFT adder & 1 & 16.2\,s & 9.38\,s & 23.3\,s & \textbf{4.81\,s} & 69.2\,s & 18.9\,s & 161\,s \\
GHZ & 4 & \textbf{92\,ms} & 102\,ms & 633\,ms & 133\,ms & 174\,ms & - & - \\
QV-style & 4 & 2.84\,s & 2.01\,s & 7.12\,s & \textbf{0.74\,s} & 22.6\,s & - & - \\
QFT adder & 4 & 4.82\,s & 3.39\,s & 6.24\,s & \textbf{1.30\,s} & 18.4\,s & - & - \\
\bottomrule
\end{tabular}
\end{table*}
\begin{figure*}[t]
\centering
\includegraphics[width=0.9\textwidth]{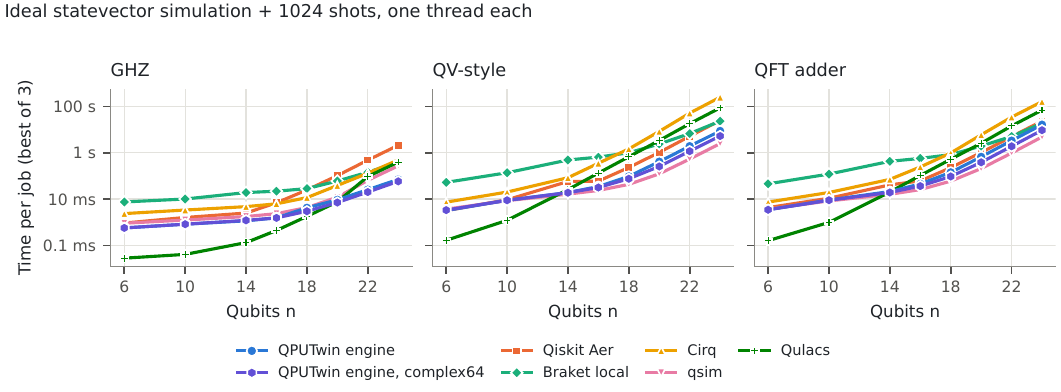}
\caption{Ideal statevector time with one thread per simulator.}
\label{fig:sv}
\end{figure*}

\vspace{-0.4cm}
\subsection{RQ2: What the twins predict}
At ten qubits, the exact GHZ success probability is 0.990 on Helios, 0.914 on Forte, 0.889 on Heron~r3, 0.838 on Willow, 0.780 on Nighthawk, 0.612 on Emerald and 0.569 on Ankaa-3 (Figure~\ref{fig:fidelity}). The product of the gate and readout fidelities is accurate for the trapped-ion twins but is too high for all superconducting twins (for example, 0.696 against 0.612 on Emerald and 0.919 against 0.889 on Heron). The reason is that the product does not include idle decoherence or the $T_1$ decay of the $\ket{1\cdots1}$ branch during readout. In the GHZ$_6$ error budget, readout errors dominate on Ankaa-3 and Emerald (0.168, against 0.059-0.070 from relaxation and 0.030-0.055 from gates) and on Nighthawk (0.098 of 0.109). The total error of Heron is 0.069 and is divided among gates, relaxation and readout. The total error of Willow is 0.088, and its relaxation error is as large as its readout error (0.043 each), because its $T_1$ of 70\,$\mu$s is a quarter of the 290-330\,$\mu$s of the IBM chips. The error of Forte comes mainly from state preparation and measurement (SPAM, 0.030) and gates (0.021), and the total error of Helios is 0.006. Appendix Figure~\ref{fig:sweep} gives the estimated shot times, which differ by three orders of magnitude between the superconducting and trapped-ion twins. For the nine circuit families at eight qubits (Appendix Figures~\ref{fig:families} and~\ref{fig:width}), the Hellinger fidelity on Helios is at least 0.89, while deep circuits lose fidelity on the lattices. For example, the QFT adder reaches 0.026 on Ankaa-3, 0.11 on Emerald, 0.46 on Nighthawk and Willow, and 0.62 on Heron. With the calibration-aware re-layout, Heron is second after Helios on GHZ and on the QFT adder at all widths. A QV-style heavy-output test with 12 circuits per width passes all tested widths up to eight on the trapped-ion and snapshot twins, up to five on Emerald and up to four on Ankaa-3 (Appendix Table~\ref{tab:qv}). This test compares noise models; it is not a certified quantum volume. Routing also increases the number of simulated qubits. A 20-qubit QFT adder requires the simulation of 22 qubits on Emerald and Willow, 24 on Ankaa-3 and Heron, and 25 on Nighthawk, and the routed families take 5.7-$12\times$ longer on Emerald than on Helios (Appendix Table~\ref{tab:register}).

\vspace{-0.4cm}
\subsection{RQ3: Engine performance against other simulators}
\label{sec:rq3}

\begin{figure}[ht]
\centering
\includegraphics[width=\columnwidth]{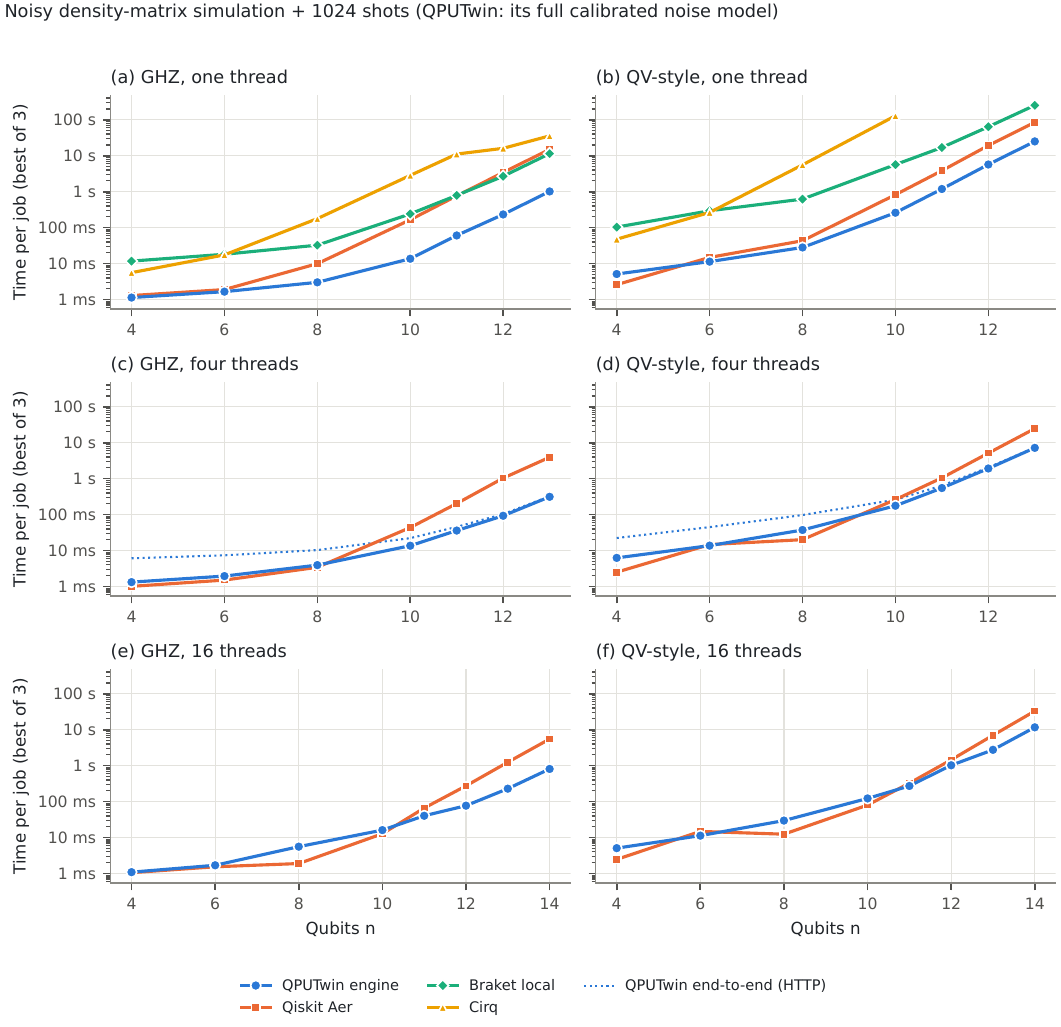}
\caption{Noisy density-matrix time at one and four threads.}
\label{fig:dm}
\end{figure}

\begin{figure*}[t]
\centering
\includegraphics[width=0.9\textwidth]{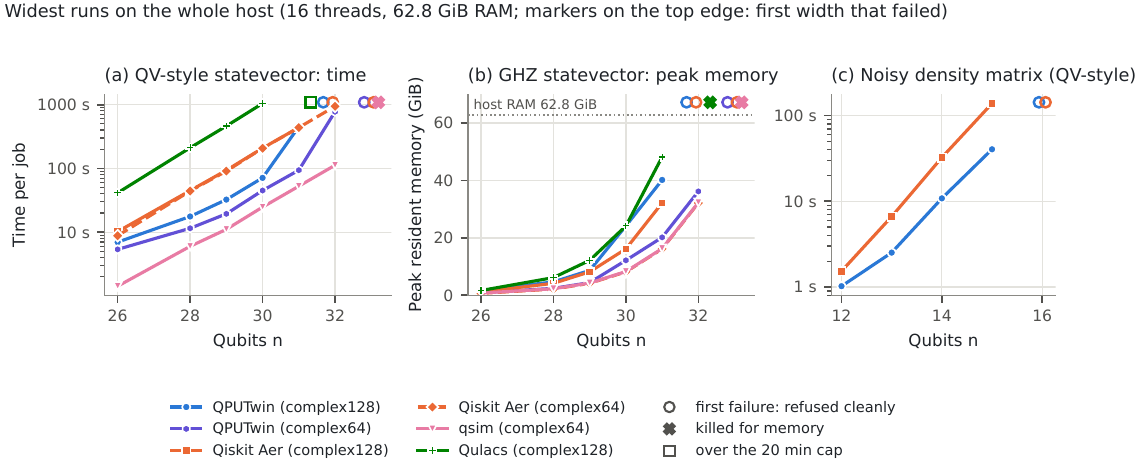}
\caption{The widest runs on the whole host: (a) QV-style statevector time; (b) GHZ statevector peak memory; (c) noisy density-matrix time. Markers on the top edge give the first width that failed and how: refused cleanly, killed by the operating system for memory, or over the 20-minute cap.}
\label{fig:capacity}
\end{figure*}

Table~\ref{tab:sv} and Figure~\ref{fig:sv} show three cases for ideal circuits.\footnote{c64: complex64 (single) precision; the other \qputwin{} column uses complex128. qsim runs only in complex64, so the c64 column is the comparison at equal precision.} (1) Shallow wide circuits: \qputwin{} is the fastest of the six simulators from 22 qubits on one thread and at 24 qubits on four threads. At 24 qubits on one thread, it is $3.9\times$ faster than qsim, $5.6\times$ faster than Qulacs and Braket, $6.9\times$ faster than Cirq and $30\times$ faster than Aer. The reason is that lazy activation lets a GHZ chain touch a full-size state only once. (2) Deep random circuits: \qputwin{} is second after qsim. At 20-24 qubits on one thread, qsim is 3.2-$3.6\times$ faster than \qputwin{} in double precision and 1.9-$2.2\times$ faster in single precision, while \qputwin{} is 1.4-$2.8\times$ faster than Aer, 1.2-$5.8\times$ faster than Braket, 3.9-$9.9\times$ faster than Qulacs and 9-$29\times$ faster than Cirq. (3) Circuits below about 20 qubits: Qulacs and qsim are faster, because their per-gate C++ calls take microseconds while \qputwin{} plans its fused blocks in Python. The difference is a few milliseconds. On four threads, \qputwin{} is again the fastest on GHZ at 24 qubits and second after qsim on deep circuits (qsim is 2.6-$2.7\times$ faster in single precision; Appendix Figure~\ref{fig:sv4}). For noisy circuits (Figure~\ref{fig:dm}), \qputwin{} is the fastest of the four density-matrix simulators from ten qubits. On one thread, it is 3.2-$15\times$ faster than Aer, 10-$22\times$ faster than Braket and 35-$500\times$ faster than Cirq, and on four threads it is 1.5-$13\times$ faster than Aer. \qputwin{} applies a full calibrated channel after each native gate, while the other simulators apply one depolarising channel after each $U$ or CX gate. At 13 qubits on one thread, a noisy GHZ circuit takes 1.02\,s, compared with 15.0\,s for Aer, and a QV-style circuit takes 25.0\,s, compared with 84.7\,s. At four to eight qubits, where each job takes milliseconds, Aer is equal or faster by up to $2.0\times$ on one thread and $2.5\times$ on four threads. Appendix Figure~\ref{fig:sv16} gives the results with all 16 threads.
In a capacity test, each simulator used the whole host (16 threads and 62.8\,GiB, with the \qputwin{} service stopped) in a new process for each point, and the width was increased until the first failure (Figure~\ref{fig:capacity}). In complex128, \qputwin{}, Aer and Qulacs reach 31 qubits, which is a 32\,GiB state. At this width, the single-buffer mode of \qputwin{} needs a peak of 40-48\,GiB. In complex64, \qputwin{}, Aer and qsim reach 32 qubits. The simulators fail in different ways. \qputwin{} and Aer refuse the first width that does not fit before they allocate memory. qsim (at 33 qubits) and Qulacs (at 32 qubits) are killed by the operating system because of insufficient memory. In a shared service, this would also stop all jobs in the queue of that worker. At the largest common width, \qputwin{} is the fastest on GHZ (31 qubits in complex128: 15.4\,s, compared with 17.4\,s for Qulacs and 37.2\,s for Aer), and qsim is the fastest on QV-style circuits (31 qubits in complex64: 53\,s, compared with 94\,s for \qputwin{} and 437\,s for Aer). Noisy density matrices reach 15 qubits on both \qputwin{} and Aer, and at this width \qputwin{} is $5.6\times$ (GHZ) and $3.4\times$ (QV-style) faster.

\vspace{-0.4cm}
\subsection{RQ4: Compilation and routing}
\label{sec:rq4}
\begin{figure*}[ht]
\centering
\includegraphics[width=0.7\textwidth]{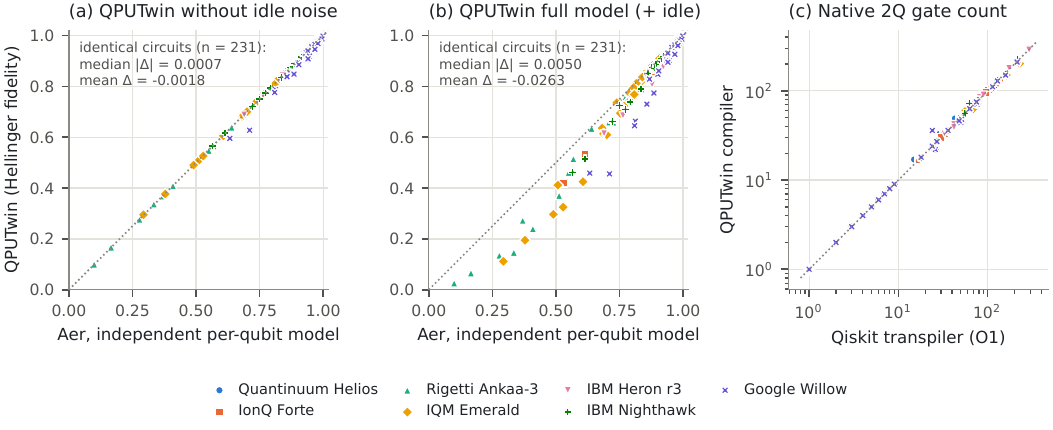}
\caption{\qputwin{} versus an independent, per-qubit Qiskit Aer~\cAer{} noise model on identical compiled circuits (231 cases, seven twins), and (c) native two-qubit counts of \qputwin{}'s compiler against the Qiskit transpiler.}
\label{fig:xval}
\end{figure*}

We compared the compiler of \qputwin{} with the Qiskit transpiler at optimisation level~1 on 231 cases (six families, three to eight qubits, seven devices). \qputwin{} produces fewer native two-qubit gates in 48 cases, the same number in 172 cases and more in 11 cases, with a total of 8\,433 against 8\,652 ($-2.5\%$) (Figure~\ref{fig:xval}c). Three of the 11 cases are on Helios, where Qiskit resynthesises two-qubit blocks around decomposed Toffoli gates. In the other eight cases, the SABRE run of Qiskit found a shorter route on a lattice, by 1-9 gates, or by 12 gates for a seven-qubit mirror circuit on Willow. A 16-qubit star GHZ circuit, which cannot be embedded, needs 26-32 entanglers on the square lattices and 42 on the heavy-hex lattice of Heron, compared with 15 on the all-to-all twins. Its estimated success probability decreases from 0.86-0.98 to 0.44-0.87 (Appendix Figure~\ref{fig:routing}). Relative to Helios, routing increases the two-qubit gate count by $1.0\times$ for GHZ and HEA circuits, which embed without SWAPs, by 2.0-$2.2\times$ for the QFT adder, QV-style and Bernstein-Vazirani circuits, by 3.3-$3.6\times$ for QAOA and by 3.6-$3.7\times$ for mirror circuits on the square lattices, and by up to $5.9\times$ on Heron (Appendix Figure~\ref{fig:overhead}). On the Emerald twin, the rejection of a circuit takes 2.5-3.1\,ms of round-trip time, while routing takes 0.5-34.5\,ms of router time (Appendix Figures~\ref{fig:routelat} and~\ref{fig:gatescaling}).

\vspace{-0.4cm}
\subsection{RQ5: service performance and scalability}
\begin{figure}[t]
\centering
\includegraphics[width=\columnwidth]{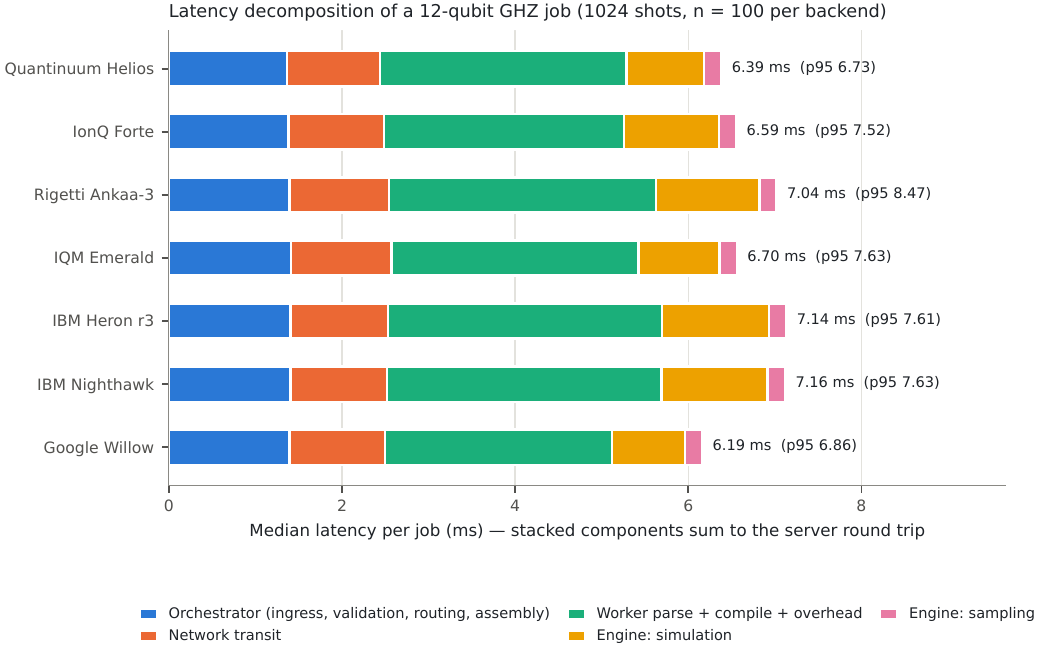}
\caption{Median server round trip of a 12-qubit GHZ job (1024 shots, 100 jobs per twin), decomposed into additive telemetry spans.}
\label{fig:latency}
\end{figure}
\begin{figure}[t]
\centering
\includegraphics[width=\columnwidth]{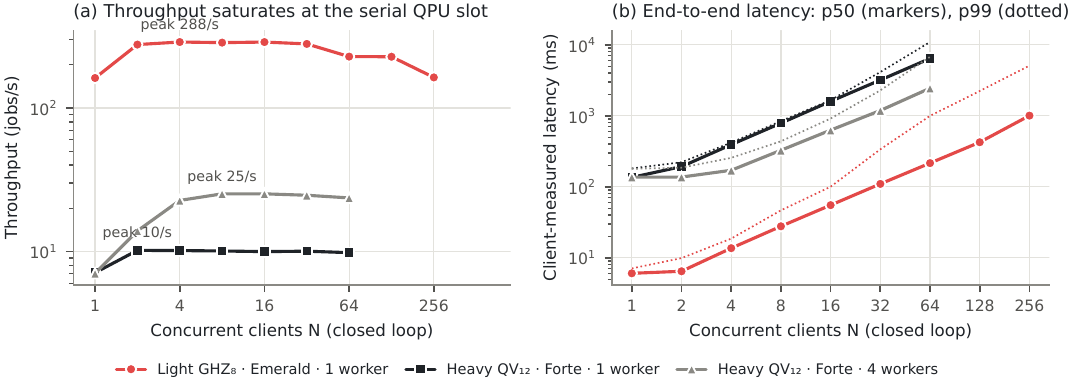}\hfill
\includegraphics[width=\columnwidth]{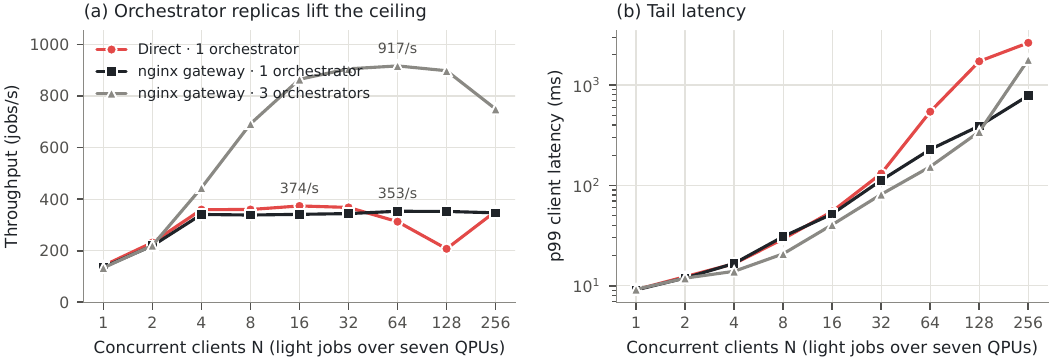}
\caption{Left: closed-loop throughput and latency; right: orchestrator scale-out.}
\label{fig:load}
\end{figure}

A 12-qubit GHZ job completes in a median of 6.2-7.2\,ms (95th percentile 6.7-8.5\,ms) on the seven twins (Figure~\ref{fig:latency}). The engine takes 17-20\% of this time, the parsing, compilation and overhead of the worker take 42-45\%, and the orchestration path (validation, routing and network) takes 35-41\%. Thus, for small circuits, most of the latency comes from the emulation layer and not from the simulation. A single worker reaches a maximum of 289 light jobs/s, and one orchestrator that distributes light jobs over the seven twins reaches 374-378 jobs/s. Three orchestrators behind the gateway reach 917 jobs/s at 64 clients, which is $2.5\times$ the throughput of one orchestrator that the clients address directly (Figure~\ref{fig:load}). Four worker replicas increase the throughput of heavy jobs from 10.2 to 25.2 jobs/s ($2.5\times$). The increase is less than $4\times$, because four replicas with four engine threads each use all 16 vCPUs, which the orchestrator and the clients also use. Table~\ref{tab:load} summarises the load tests, including the checks against Little's law and the M/G/1 queue, and Appendix~\ref{sec:s-rq5} gives the details. No request failed in any of these tests.
\begin{figure*}[t]
\centering
\includegraphics[width=0.7\textwidth]{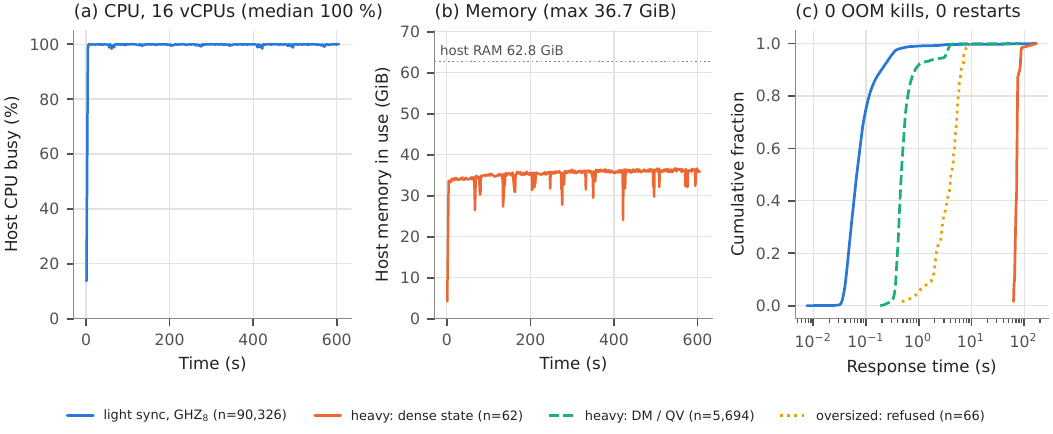}
\caption{The whole host under mixed load for ten minutes: (a) CPU, (b) memory, (c) response-time distribution per job class.}
\label{fig:saturation}
\end{figure*}
\begin{table}[ht]
\caption{Summary of the load and stress experiments (all against the running stack).}
\label{tab:load}
\centering
\scriptsize
\setlength{\tabcolsep}{4pt}
\rowcolors{2}{QPUTwinStripe}{white}
\begin{tabular}{@{}p{0.42\columnwidth}p{0.54\columnwidth}@{}}
\toprule
\rowcolor{QPUTwinHeader}
\textbf{Experiment} & \textbf{Result} \\
\midrule
Closed loop, one worker, light jobs & 289 jobs/s at 4-16 clients (client p50 14\,ms at 4) \\
Closed loop, seven twins, one orchestrator & 374-378 jobs/s; the orchestrator is the bottleneck \\
Three orchestrators behind nginx & 917 jobs/s ($2.6\times$ one orchestrator behind nginx) \\
Heavy jobs, 1 $\rightarrow$ 4 worker replicas & 10.2 $\rightarrow$ 25.2 jobs/s ($2.5\times$) \\
Asynchronous scaling, 20-qubit jobs, 1 $\rightarrow$ 3 replicas & 15.7 $\rightarrow$ 48.5 jobs/s ($3.1\times$) \\
Open loop vs.\ M/G/1~\cite{kleinrock1975queueing} & within 0.1-1.7\% at $\rho = 0.1, 0.3, 0.6, 0.7, 0.9$ \\
Little's law $N=XR$~\cite{little1961proof} & median deviation 0.25\%, worst 14.8\% (59 load levels) \\
Five-minute soak, 120 jobs/s & 36\,155 jobs, 0 errors, memory plateau \\
Asynchronous burst, 3\,500 jobs & accepted in 9.7\,s (362 jobs/s), all completed in 16.8\,s \\
Fair share vs.\ a flooding client & light client's median wait 1\,519\,ms $\rightarrow$ 3.6\,ms \\
Whole host saturated, 10 minutes & 16 vCPUs at 100\%; 90\,326 light and 5\,756 heavy jobs, all completed; 66 oversized jobs refused; 0 out-of-memory (OOM) kills \\
Errors across all load tests & 0 \\
\bottomrule
\end{tabular}
\end{table}
The last test loads the whole host for ten minutes (Figure~\ref{fig:saturation}). Three replicas of each twin (21 workers, each limited to 7\,GiB and allowed to use all 16 vCPUs) and one orchestrator received four job streams at the same time: light GHZ$_8$ jobs at 150 jobs/s, two asynchronous streams per twin of 28-qubit circuits (a 4\,GiB statevector), two streams per twin of 11-qubit noisy density matrices or 22-qubit QV-style circuits, and one 30-qubit job every 5\,s, which no worker can hold. The CPUs were 100\% busy, and the memory use stayed at 32-37\,GiB. All jobs completed (Table~\ref{tab:load}), all 28-qubit jobs ran in the single-buffer mode, and no container was killed or restarted. The server-side median of the light jobs stayed at 56-85\,ms in every minute, so no backlog formed.

\vspace{-0.4cm}
\subsection{RQ6: Noise cross-validation}
Both comparisons in this section run the compiled circuit of \qputwin{} on the same physical qubits with another noise model, so the differences come only from the noise models. The \emph{independent model} is a Qiskit Aer noise model that we wrote from the calibration data of the twins, including the values of each qubit and coupler for the IBM and Google twins. It applies thermal relaxation during each gate, depolarising noise computed to reach each published fidelity, and readout errors for each qubit. On 231 cases (six families, three to eight qubits, seven twins), \qputwin{} without idle noise and this model agree to a median absolute fidelity difference of 0.0007 (Figure~\ref{fig:xval}a). The largest differences (mean 0.014) are on Willow, where \qputwin{} also applies the coherent CZ errors that Google publishes for each coupler. The full model of \qputwin{} adds relaxation while qubits wait in the schedule. This reduces the fidelity by up to 0.20 on Ankaa-3 and Emerald, by up to 0.11 on Forte, which executes one entangling gate at a time, and by up to 0.08-0.17 on the IBM and Google twins.
\begin{figure*}[ht]
\centering
\includegraphics[width=0.7\textwidth]{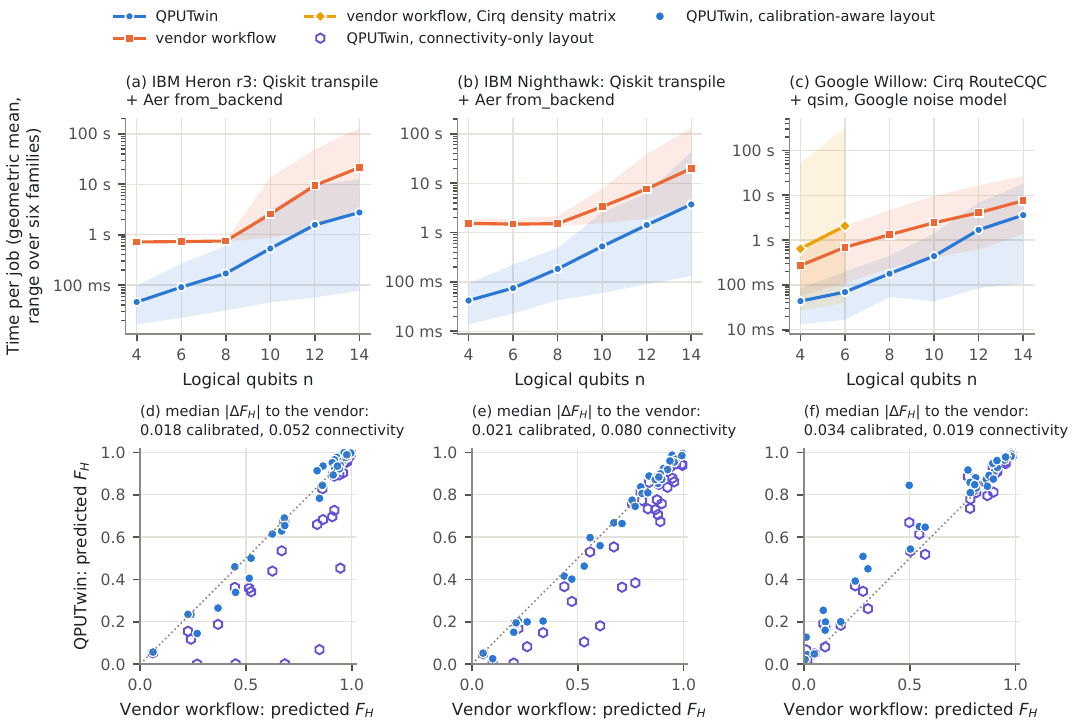}
\caption{Device emulation end to end, \qputwin{} against each vendor's own workflow on four threads: (a-c) time per job (geometric mean and range over six families); (d-f) predicted Hellinger fidelity of \qputwin{}, with calibration-aware and connectivity-only placement, against the vendor workflow's.}
\label{fig:workflow}
\end{figure*}
\begin{figure}[ht]
\centering
\includegraphics[width=0.7\columnwidth]{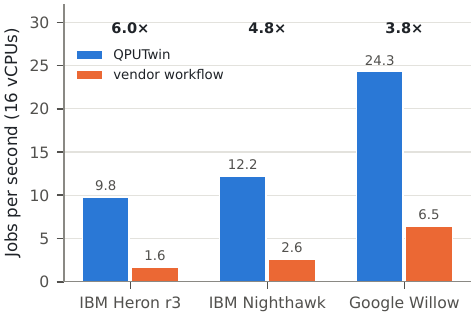}
\caption{Throughput of 96 device-emulation jobs on the whole 16-vCPU host: 16 single-CPU \qputwin{} worker replicas against 16 processes of the vendor workflow.}
\label{fig:throughput}
\end{figure}
\begin{figure*}[ht]
\centering
\includegraphics[width=0.7\textwidth]{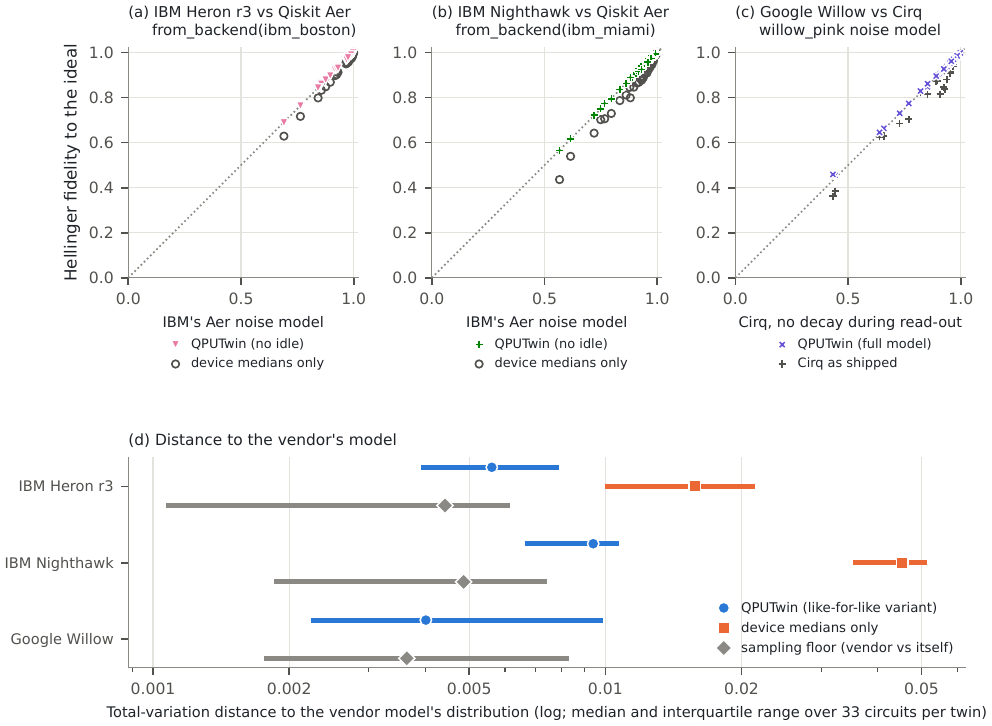}
\caption{The IBM and Google twins against the vendors' own noise models of the same snapshots on identical compiled circuits: (a, b) Qiskit Aer's \texttt{from\_backend} model of \texttt{ibm\_boston} and \texttt{ibm\_miami}; (c) Cirq's noise model of Willow; (d) total-variation distance to the vendor model for \qputwin{}, for a twin built from device medians only, and for the vendor model against itself with another seed.}
\label{fig:vendor}
\end{figure*}
The \emph{noise models of the vendors} are \texttt{NoiseModel.from\_backend} of Aer, which IBM provides with Qiskit, and the noise model of Willow that Google provides with Cirq~\cite{javadiabhari2024qiskit,cirq2026}. These models are not hardware measurements, but each of them is the interpretation of the same data by the vendor. On 33 circuits per twin (Figure~\ref{fig:vendor}), \qputwin{} agrees with the IBM model to a median absolute Hellinger-fidelity difference of 0.0014 on Heron and 0.0011 on Nighthawk, and with the Google model of Willow to 0.0014 (maximum 0.026). The median total-variation distances between the output distributions are 0.0056, 0.0094 and 0.0040. For comparison, the vendor model run against itself with another seed gives 0.0044, 0.0049 and 0.0036. A twin built from the device medians of the same snapshots differs from the vendor models by up to 0.06 in fidelity on Heron, 0.13 on Nighthawk and 0.16 on Willow, which shows that the per-qubit data are needed. The thermal model of Cirq also applies decay during the 600\,ns of each measurement, although the measured readout error already includes this decay. When this decay is removed, which is the only change that we made to the Cirq model, the model agrees with the twin. Without this change, it predicts a fidelity that is 0.027 lower on average.

\vspace{-0.4cm}
\subsection{RQ7: Comparison with the emulation workflows of the vendors}
\label{sec:rq7}
To predict the behaviour of a circuit on a specific IBM or Google processor, a user runs a complete workflow: the compiler of the vendor for that device, and then a noisy simulation with the noise model of the vendor. For Heron~r3 and Nighthawk, this workflow is \texttt{qiskit.transpile} at optimisation level~1 followed by \texttt{AerSimulator.from\_backend}. For Willow, it is the \texttt{RouteCQC} router and CZ gate set of Cirq followed by qsim with the Google noise model, or by the density-matrix simulator of Cirq. We measured the time of each workflow and the time of one \qputwin{} job for the same OpenQASM program, with four threads for each tool, six families at 4-14 qubits and the best of three runs (Figure~\ref{fig:workflow}). \qputwin{} was faster in 107 of the 108 cases, with a geometric-mean speed-up of $7.1\times$ on Heron, $10.2\times$ on Nighthawk and $4.8\times$ on Willow, and a maximum of $134\times$. At small widths, the difference comes from the fixed cost per job in the simulators of the vendors and not from compilation, because Qiskit transpiles these circuits in 5-12\,ms. Aer needs 0.7\,s per job on Heron and 1.4-1.9\,s on Nighthawk even at four qubits, while a complete small \qputwin{} job takes 13-270\,ms. At 12-14 qubits, the difference comes from the batched trajectory executor: a 14-qubit QAOA job on Heron takes 4.0\,s with \qputwin{} and 42\,s with the vendor workflow. The only exception is a ten-qubit mirror circuit on Heron (2.8\,s against 2.5\,s), which the router of \qputwin{} placed on 15 physical qubits while Qiskit used ten. In a throughput test that used the whole host, a batch of 96 jobs ran 16 at a time, as 16 single-threaded vendor processes or as 16 single-CPU \qputwin{} worker replicas. \qputwin{} completed 9.8, 12.2 and 24.3 jobs/s on Heron, Nighthawk and Willow, compared with 1.6, 2.6 and 6.5 jobs/s for the vendor workflows, that is, a $6.0\times$, $4.8\times$ and $3.8\times$ higher throughput (Figure~\ref{fig:throughput}). The two pipelines compile, place and model noise in different ways, so their predictions can differ. With the calibration-aware re-layout, the predicted fidelities of \qputwin{} are close to those of IBM, with a median absolute difference of 0.018 on Heron and 0.021 on Nighthawk. With placement by connectivity only, the differences are 0.052 and 0.080. The reason is that the Qiskit pipeline also places circuits by calibration. On Willow, the re-layout increases the difference from the Google workflow (0.034 against 0.019), because the Cirq router places qubits by connectivity only. When \qputwin{} places a circuit on better-calibrated qubits, it predicts a higher fidelity, for example 0.25 against 0.09 for a 12-qubit mirror circuit.

\vspace{-0.5cm}
\section{Discussion and Threats to Validity}
\label{sec:threats}
\vspace{-0.3cm}

\noindent\emph{1. Fidelity to hardware:} The ideal outputs of the twins agree with five widely used simulators to $1.2\times10^{-14}$ (RQ1). Their noise agrees with an independent per-qubit model to a median of 0.0007, and with the IBM and Google noise models to at most 0.0014 (RQ6). This shows that the twins interpret the calibration data as the vendors do, but not yet that they reproduce the hardware. Each twin uses one dated snapshot, so every result can be repeated exactly. Every parameter carries a provenance tag (Table~\ref{tab:provenance}), and assumed values affect only the absolute hardware times and idle-decoherence penalties of the median-based twins. A comparison with device benchmarks, such as the 30-qubit randomized benchmarking of IonQ Forte~\cite{chen2024forte}, is the natural next step.

\noindent\emph{2. Topology and placement:} The IBM and Google twins use the vendors' published coupling maps, and the Ankaa-3 and Emerald twins use synthetic lattices that are labelled as such. The calibration-aware re-layout brings the predicted fidelities on Heron and Nighthawk within 0.018 and 0.021 of IBM's workflow (RQ7). It keeps the SWAPs fixed and does not yet include crosstalk or idle time in its cost, although the noise model applies both during execution.

\noindent\emph{3. Service scope:} No request failed in any load test, and a killed orchestrator lost no jobs. The job store currently coordinates replicas on a single host, and a networked store is our next step. The load tests also record client-side latency, because server-side telemetry cannot see the kernel's accept queue. Large circuits are parsed twice, which a shared parsed form would avoid.

\vspace{-0.5cm}
\section{Conclusions and Future Work}
\label{sec:conclusion}
\vspace{-0.3cm}

We proposed \qputwin{}, a system that provides calibration-faithful digital twins of seven commercial quantum processors. Three of the twins are built from per-qubit vendor snapshots. The twins compile exactly to native gates, enforce or route around the device connectivity, reproduce the published fidelities with provenance tags, and schedule gates in time. Their noise agrees with independent and vendor models. The engines are the fastest of the compared simulators for noisy density matrices and shallow wide circuits, and they refuse jobs that do not fit in memory instead of failing. The service is fault tolerant and scalable, and it completed every job on a saturated host. The twins also reveal effects that simulators and resource models miss: routing enlarges the simulated register, serialised gates add idle decoherence, and most small-job latency is spent outside the simulation.

In future work, we add a networked job store, so that \qputwin{} can serve as a multi-host execution environment for frameworks such as QFaaS and iQuantum.

\vspace{-0.5cm}
\section*{Code and Data Availability}
\vspace{-0.3cm}
The \qputwin{} source code, calibration files, benchmark scripts and raw results are available under the Apache-2.0 licence at \url{https://github.com/Cloudslab/QPUTwin}, the documentation at \url{https://koustavmondal.com/qputwin-docs/}, and a video overview at \url{https://youtu.be/Gcb2OVOX6tg}.

\bibliographystyle{elsarticle-num}
\bibliography{mybib}

@article{bisicchia2026cutshoot,
  title={Cut\&Shoot: Distributed Execution of Quantum Circuit Fragments},
  author={Bisicchia, Giuseppe and Bocci, Alessandro and Garcia-Alonso, Jose and Murillo, Juan M and Brogi, Antonio},
  journal={IEEE Transactions on Quantum Engineering},
  volume={7},
  pages={1--14},
  year={2026},
  publisher={IEEE}
}

@article{bisicchia2026shots,
  title={How Many Shots Are Enough for a Quantum Circuit?},
  author={Bisicchia, Giuseppe and Bocci, Alessandro and Pimentel, Ernesto and Brogi, Antonio},
  journal={ACM Transactions on Quantum Computing},
  volume={8},
  number={1},
  pages={1--54},
  year={2026},
  publisher={ACM, New York, NY}
}

@article{chang2025drivethrough,
  title={Quantum circuit compilation for trapped-ion processors with the drive-through architecture},
  author={Chang, Che-Ming and Jiang, Jie-Hong Roland and Chiou, Dah-Wei and Hsu, Ting and Lin, Guin-Dar},
  journal={IEEE Transactions on Quantum Engineering},
  volume={6},
  pages={1--14},
  year={2025},
  publisher={IEEE}
}

@article{cicconetti2025serverless,
  title={Modeling and performance evaluation of hybrid classical--quantum serverless computing platforms},
  author={Cicconetti, Claudio},
  journal={IEEE Transactions on Quantum Engineering},
  volume={6},
  pages={1--13},
  year={2025},
  publisher={IEEE}
}

@article{cicero2025simulation,
  title={Simulation of quantum computers: Review and acceleration opportunities},
  author={Cicero, Alessio and Maleki, Mohammad Ali and Azhar, Muhammad Waqar and Kockum, Anton Frisk and Trancoso, Pedro},
  journal={ACM Transactions on Quantum Computing},
  volume={7},
  number={1},
  pages={1--35},
  year={2025},
  publisher={ACM, New York, NY}
}

@article{diadamo2021qunetsim,
  title={Qunetsim: A software framework for quantum networks},
  author={DiAdamo, Stephen and N{\"o}tzel, Janis and Zanger, Benjamin and Be{\c{s}}e, Mehmet Mert},
  journal={IEEE Transactions on Quantum Engineering},
  volume={2},
  pages={1--12},
  year={2021},
  publisher={IEEE}
}

@article{ferrari2023modular,
  title={A modular quantum compilation framework for distributed quantum computing},
  author={Ferrari, Davide and Carretta, Stefano and Amoretti, Michele},
  journal={IEEE Transactions on Quantum Engineering},
  volume={4},
  pages={1--13},
  year={2023},
  publisher={IEEE}
}

@article{hillmich2022approximating,
  title={Approximating decision diagrams for quantum circuit simulation},
  author={Hillmich, Stefan and Zulehner, Alwin and Kueng, Richard and Markov, Igor L and Wille, Robert},
  journal={ACM Transactions on Quantum Computing},
  volume={3},
  number={4},
  pages={1--21},
  year={2022},
  publisher={ACM, New York, NY}
}

@article{jiao2026communication,
  title={Communication-Partition Co-Optimization for Quantum Circuit Simulation on CPU+ GPU Clusters},
  author={Jiao, Chenyang and Zhang, Weihua and Shen, Li},
  journal={IEEE Transactions on Parallel and Distributed Systems},
  volume={37},
  number={6},
  pages={1280--1294},
  year={2026},
  publisher={IEEE}
}

@article{kusyk2021survey,
  title={Survey on quantum circuit compilation for noisy intermediate-scale quantum computers: Artificial intelligence to heuristics},
  author={Kusyk, Janusz and Saeed, Samah M and Uyar, Muharrem Umit},
  journal={IEEE Transactions on Quantum Engineering},
  volume={2},
  pages={1--16},
  year={2021},
  publisher={IEEE}
}

@article{leonteva2026benchmarking,
  title={Comparative benchmarking of utility-scale quantum emulators},
  author={Leonteva, Anna and Masella, Guido and Outteryck, Maxime and Peiro Orioli, Asier and Whitlock, Shannon},
  journal={ACM Transactions on Quantum Computing},
  volume={7},
  number={2},
  pages={1--29},
  year={2026},
  publisher={ACM, New York, NY}
}

@article{li2025qknob,
  title={Benchmarking quantum circuit transformation with QKNOB circuits},
  author={Li, Sanjiang and Zhou, Xiangzhen and Feng, Yuan},
  journal={IEEE Transactions on Quantum Engineering},
  volume={6},
  pages={1--15},
  year={2025},
  publisher={IEEE}
}

@article{li2026dagfusion,
  title={DAG-Aware Gate Fusion for Efficient State-Vector Quantum Circuit Simulation},
  author={Li, Shangshu and Wang, Zheng-An and Fan, Heng},
  journal={IEEE Transactions on Quantum Engineering},
  year={2026},
  publisher={IEEE}
}

@article{muqeet2024mitigating,
  title={Mitigating noise in quantum software testing using machine learning},
  author={Muqeet, Asmar and Yue, Tao and Ali, Shaukat and Arcaini, Paolo},
  journal={IEEE Transactions on Software Engineering},
  volume={50},
  number={11},
  pages={2947--2961},
  year={2024},
  publisher={IEEE}
}

@article{nannicini2022optimal,
  title={Optimal qubit assignment and routing via integer programming},
  author={Nannicini, Giacomo and Bishop, Lev S and G{\"u}nl{\"u}k, Oktay and Jurcevic, Petar},
  journal={ACM Transactions on Quantum Computing},
  volume={4},
  number={1},
  pages={1--31},
  year={2022},
  publisher={ACM, New York, NY}
}

@article{nguyen2024iquantum,
  title={iQuantum: A toolkit for modeling and simulation of quantum computing environments},
  author={Nguyen, Hoa T and Usman, Muhammad and Buyya, Rajkumar},
  journal={Software: Practice and Experience},
  volume={54},
  number={6},
  pages={1141--1171},
  year={2024},
  publisher={Wiley Online Library}
}

@article{nguyen2024qfaas,
  title={Qfaas: A serverless function-as-a-service framework for quantum computing},
  author={Nguyen, Hoa T and Usman, Muhammad and Buyya, Rajkumar},
  journal={Future Generation Computer Systems},
  volume={154},
  pages={281--300},
  year={2024},
  publisher={Elsevier}
}

@article{pan2024tensor,
  title={Efficient quantum circuit simulation by tensor network methods on modern GPUs},
  author={Pan, Feng and Gu, Hanfeng and Kuang, Lvlin and Liu, Bing and Zhang, Pan},
  journal={ACM Transactions on Quantum Computing},
  volume={5},
  number={4},
  pages={1--26},
  year={2024},
  publisher={ACM, New York, NY}
}

@article{peham2023optimal,
  title={On optimal subarchitectures for quantum circuit mapping},
  author={Peham, Tom and Burgholzer, Lukas and Wille, Robert},
  journal={ACM Transactions on Quantum Computing},
  volume={4},
  number={4},
  pages={1--20},
  year={2023},
  publisher={ACM, New York, NY}
}

@article{pelofske2024increasing,
  title={Increasing the measured effective quantum volume with zero noise extrapolation},
  author={Pelofske, Elijah and Russo, Vincent and Larose, Ryan and Mari, Andrea and Strano, Dan and B{\"a}rtschi, Andreas and Eidenbenz, Stephan and Zeng, William},
  journal={ACM Transactions on Quantum Computing},
  volume={5},
  number={3},
  pages={1--18},
  year={2024},
  publisher={ACM, New York, NY}
}

@article{ramalho2025testing,
  title={Testing and debugging quantum programs: The road to 2030},
  author={Leite Ramalho, Neilson Carlos and Amario de Souza, Higor and Lordello Chaim, Marcos},
  journal={ACM Transactions on Software Engineering and Methodology},
  volume={34},
  number={5},
  pages={1--46},
  year={2025},
  publisher={ACM, New York, NY}
}

@article{russo2023testing,
  title={Testing platform-independent quantum error mitigation on noisy quantum computers},
  author={Russo, Vincent and Mari, Andrea and Shammah, Nathan and LaRose, Ryan and Zeng, William J},
  journal={IEEE Transactions on Quantum Engineering},
  volume={4},
  pages={1--18},
  year={2023},
  publisher={IEEE}
}

@article{saravanan2022pauli,
  title={Pauli error propagation-based gate rescheduling for quantum circuit error mitigation},
  author={Saravanan, Vedika and Saeed, Samah M},
  journal={IEEE Transactions on Quantum Engineering},
  volume={3},
  pages={1--11},
  year={2022},
  publisher={IEEE}
}

@article{steinberg2022topological,
  title={Topological-graph dependencies and scaling properties of a heuristic qubit-assignment algorithm},
  author={Steinberg, Matthew A and Feld, Sebastian and Almudever, Carmen G and Marthaler, Michael and Reiner, Jan-Michael},
  journal={IEEE Transactions on Quantum Engineering},
  volume={3},
  pages={1--14},
  year={2022},
  publisher={IEEE}
}

@article{teranishi2025lazy,
  title={Lazy qubit reordering for accelerating parallel state-vector-based quantum circuit simulation},
  author={Teranishi, Yusuke and Hiraoka, Shoma and Mizukami, Wataru and Okita, Masao and Ino, Fumihiko},
  journal={ACM Transactions on Quantum Computing},
  volume={6},
  number={4},
  pages={1--33},
  year={2025},
  publisher={ACM, New York, NY}
}

@article{wei2025qutrefoil,
  title={Qu-trefoil: Large-scale quantum circuit simulator working on fpga with sata storages},
  author={Wei, Kaijie and Amano, Hideharu and Niwase, Ryohei and Yamaguchi, Yoshiki and Miyoshi, Takefumi},
  journal={IEEE Transactions on Computers},
  volume={74},
  number={4},
  pages={1306--1321},
  year={2024},
  publisher={IEEE}
}

@article{wu2024parallel,
  title={Parallel simulation of quantum networks with distributed quantum state management},
  author={Wu, Xiaoliang and Kolar, Alexander and Chung, Joaquin and Jin, Dong and Suchara, Martin and Kettimuthu, Rajkumar},
  journal={ACM Transactions on Modeling and Computer Simulation},
  volume={34},
  number={2},
  pages={1--28},
  year={2024},
  publisher={ACM, New York, NY}
}

@article{yale2025realization,
  title={Realization and calibration of continuously parameterized two-qubit gates on a trapped-ion quantum processor},
  author={Yale, Christopher G and Burch, Ashlyn D and Chow, Matthew NH and Ruzic, Brandon P and Lobser, Daniel S and McFarland, Brian K and Revelle, Melissa C and Clark, Susan M},
  journal={IEEE Transactions on Quantum Engineering},
  year={2025},
  publisher={IEEE}
}

@article{ye2024mutual,
  title={A mutual-influence-aware heuristic method for quantum circuit mapping},
  author={Ye, Kui and Dai, Shengxin and Guo, Bing and Shen, Yan and Liu, Chuanjie and Bi, Kejun and Chen, Fei and Hu, Yuchuan and Zhao, Mingjie},
  journal={IEEE Transactions on Computers},
  volume={73},
  number={12},
  pages={2855--2867},
  year={2024},
  publisher={IEEE}
}

@inproceedings{li2019sabre,
  title={Tackling the qubit mapping problem for NISQ-era quantum devices},
  author={Li, Gushu and Ding, Yufei and Xie, Yuan},
  booktitle={Proceedings of the twenty-fourth international conference on architectural support for programming languages and operating systems},
  pages={1001--1014},
  year={2019}
}

@article{cordella2004vf2,
  title={A (sub) graph isomorphism algorithm for matching large graphs},
  author={Cordella, Luigi P and Foggia, Pasquale and Sansone, Carlo and Vento, Mario},
  journal={IEEE transactions on pattern analysis and machine intelligence},
  volume={26},
  number={10},
  pages={1367--1372},
  year={2004},
  publisher={IEEE}
}

@article{cross2019qv,
  title={Validating quantum computers using randomized model circuits},
  author={Cross, Andrew W and Bishop, Lev S and Sheldon, Sarah and Nation, Paul D and Gambetta, Jay M},
  journal={Physical Review A},
  volume={100},
  number={3},
  pages={032328},
  year={2019},
  publisher={APS}
}

@article{little1961proof,
  title={A proof for the queuing formula: L= $\lambda$ W},
  author={Little, John DC},
  journal={Operations research},
  volume={9},
  number={3},
  pages={383--387},
  year={1961},
  publisher={INFORMS}
}

@article{nielsen2002simple,
  title={A simple formula for the average gate fidelity of a quantum dynamical operation},
  author={Nielsen, Michael A},
  journal={Physics Letters A},
  volume={303},
  number={4},
  pages={249--252},
  year={2002},
  publisher={Elsevier}
}

@book{kleinrock1975queueing,
  author    = {Kleinrock, Leonard},
  title     = {Queueing Systems, Volume 1: Theory},
  publisher = {Wiley-Interscience},
  address   = {New York},
  year      = {1975}
}

@misc{quantinuum2025helios,
  author       = {{Quantinuum}},
  title        = {Introducing {Helios}: The Most Accurate Quantum Computer in the World},
  year         = {2025},
  howpublished = {\url{https://quantinuum.com/blog/introducing-helios-the-most-accurate-quantum-computer-in-the-world}},
  note         = {Published 5 November 2025.}
}

@misc{qcr2026helios,
  author       = {{Quantum Computing Report}},
  title        = {Sandia National Laboratories and {Quantinuum} Validate 98-Qubit {Helios} Trapped-Ion Framework},
  year         = {2026},
  howpublished = {\url{https://quantumcomputingreport.com/sandia-national-laboratories-and-quantinuum-validate-98-qubit-helios-trapped-ion-framework/}},
  note         = {Published 18 June 2026.}
}

@misc{ionq2026forte,
  author       = {{IonQ}},
  title        = {{IonQ Forte}: High-Performance Commercial Quantum Computer},
  year         = {2026},
  howpublished = {\url{https://ionq.com/quantum-systems/forte}},
  note         = {System specifications.}
}

@article{chen2024forte,
  title={Benchmarking a trapped-ion quantum computer with 30 qubits},
  author={Chen, Jwo-Sy and Nielsen, Erik and Ebert, Matthew and Inlek, Volkan and Wright, Kenneth and Chaplin, Vandiver and Maksymov, Andrii and P{\'a}ez, Eduardo and Poudel, Amrit and Maunz, Peter and others},
  journal={Quantum},
  volume={8},
  pages={1516},
  year={2024},
  publisher={Verein zur F{\"o}rderung des Open Access Publizierens in den Quantenwissenschaften}
}

@misc{microsoft2026ionq,
  author       = {{Microsoft}},
  title        = {{IonQ} Quantum Computing Provider -- {Azure Quantum}},
  year         = {2026},
  howpublished = {\url{https://learn.microsoft.com/en-us/azure/quantum/provider-ionq}},
  note         = {IonQ Aria system timing and fidelity tables.}
}

@misc{rigetti2024ankaa3,
  author       = {{Rigetti Computing}},
  title        = {Rigetti Computing Launches 84-Qubit {Ankaa}-3 System; Achieves 99.5\% Median Two-Qubit Gate Fidelity Milestone},
  year         = {2024},
  howpublished = {\url{https://www.rigetti.com/news/rigetti-computing-launches-84-qubit-ankaa-3-system-achieves-99-5-median-two-qubit-gate-fidelity-milestone}},
  note         = {Press release, 23 December 2024.}
}

@misc{iqm2025emerald,
  author       = {{IQM Quantum Computers}},
  title        = {New on {IQM Resonance}: {IQM Emerald} -- Almost 3x Qubits for the Same Reliable Quality},
  year         = {2025},
  howpublished = {\url{https://www.iqm.tech/?p=13583}},
  note         = {Published 5 August 2025.}
}

@misc{qcr2025emerald,
  author       = {{Quantum Computing Report}},
  title        = {{Amazon Braket} Launches {IQM Emerald} 54-Qubit Superconducting Quantum Processor},
  year         = {2025},
  howpublished = {\url{https://quantumcomputingreport.com/amazon-braket-launches-iqm-emerald-54-qubit-superconducting-quantum-processor/}},
  note         = {Published 22 July 2025.}
}

@misc{vu2026dicke,
      title={Data and code for collision-model Dicke-state preparation: depth-fidelity frontiers, circuit costs, and superconducting-processor measurements}, 
      author={Duc-Kha Vu and Minh Tam Nguyen and Şahin K. Özdemir and Özgür E. Müstecaplıoğlu and Fatih Ozaydin},
      year={2026},
      eprint={2608.30176},
      archivePrefix={arXiv},
      primaryClass={quant-ph},
      url={https://arxiv.org/abs/2608.30176}, 
}

@misc{javadiabhari2024qiskit,
      title={Quantum computing with Qiskit}, 
      author={Ali Javadi-Abhari and Matthew Treinish and Kevin Krsulich and Christopher J. Wood and Jake Lishman and Julien Gacon and Simon Martiel and Paul D. Nation and Lev S. Bishop and Andrew W. Cross and Blake R. Johnson and Jay M. Gambetta},
      year={2024},
      eprint={2405.08810},
      archivePrefix={arXiv},
      primaryClass={quant-ph},
      url={https://arxiv.org/abs/2405.08810}, 
}

@misc{qiskitaer2026,
  author    = {{Qiskit Aer Developers}},
  title     = {{Qiskit Aer}: High-Performance Simulators for {Qiskit}},
  version   = {0.18.2},
  year      = {2026},
  url       = {https://github.com/Qiskit/qiskit-aer}
}

@misc{qsim2026,
  author    = {{Quantum AI team and collaborators}},
  title     = {qsim},
  version   = {0.22.1},
  year      = {2026},
  doi       = {10.5281/zenodo.4023103}
}

@misc{cirq2026,
  author    = {{Cirq Developers}},
  title     = {Cirq},
  version   = {1.7.0},
  year      = {2026},
  doi       = {10.5281/zenodo.4062499}
}

@article{suzuki2021qulacs,
  title = {Qulacs: a fast and versatile quantum circuit simulator for research purpose},
  author = {Suzuki, Yasunari and Kawase, Yoshiaki and Masumura, Yuya and Hiraga, Yuria and Nakadai, Masahiro and Chen, Jiabao and Nakanishi, Ken M. and Mitarai, Kosuke and Imai, Ryosuke and Tamiya, Shiro and Yamamoto, Takahiro and Yan, Tennin and Kawakubo, Toru and Nakagawa, Yuya O. and Ibe, Yohei and Zhang, Youyuan and Yamashita, Hirotsugu and Yoshimura, Hikaru and Hayashi, Akihiro and Fujii, Keisuke},
  journal = {{Quantum}},
  issn = {2521-327X},
  publisher = {{Verein zur F{\"{o}}rderung des Open Access Publizierens in den Quantenwissenschaften}},
  volume = {5},
  pages = {559},
  year = {2021}
}

@misc{braketsdk2026,
  author    = {{Amazon Web Services}},
  title     = {{Amazon Braket} Python {SDK} and Local Simulators},
  version   = {1.127.6 (SDK), 1.42.0 (default simulator)},
  year      = {2026},
  url       = {https://github.com/amazon-braket/amazon-braket-sdk-python}
}

@misc{cross2017openqasm,
      title={Open Quantum Assembly Language}, 
      author={Andrew W. Cross and Lev S. Bishop and John A. Smolin and Jay M. Gambetta},
      year={2017},
      eprint={1707.03429},
      archivePrefix={arXiv},
      primaryClass={quant-ph},
      url={https://arxiv.org/abs/1707.03429}, 
}

@article{cross2022openqasm3,
  title={OpenQASM 3: A broader and deeper quantum assembly language},
  author={Cross, Andrew and Javadi-Abhari, Ali and Alexander, Thomas and De Beaudrap, Niel and Bishop, Lev S and Heidel, Steven and Ryan, Colm A and Sivarajah, Prasahnt and Smolin, John and Gambetta, Jay M and others},
  journal={ACM Transactions on Quantum Computing},
  volume={3},
  number={3},
  pages={1--50},
  year={2022},
  publisher={ACM, New York, NY}
}

@article{sorensen1999quantum,
  title={Quantum computation with ions in thermal motion},
  author={S{\o}rensen, Anders and M{\o}lmer, Klaus},
  journal={Physical review letters},
  volume={82},
  number={9},
  pages={1971},
  year={1999},
  publisher={APS}
}

@inproceedings{bernstein1997quantum,
  title={Quantum complexity theory},
  author={Bernstein, Ethan and Vazirani, Umesh},
  booktitle={Proceedings of the twenty-fifth annual ACM symposium on Theory of computing},
  pages={11--20},
  year={1993}
}

@article{kandala2017hardware,
  title={Hardware-efficient variational quantum eigensolver for small molecules and quantum magnets},
  author={Kandala, Abhinav and Mezzacapo, Antonio and Temme, Kristan and Takita, Maika and Brink, Markus and Chow, Jerry M and Gambetta, Jay M},
  journal={nature},
  volume={549},
  number={7671},
  pages={242--246},
  year={2017},
  publisher={Nature Publishing Group UK, London}
}

@article{farhi2014qaoa,
  title={A quantum approximate optimization algorithm},
  author={Farhi, Edward and Goldstone, Jeffrey and Gutmann, Sam},
  journal={arXiv preprint arXiv:1411.4028},
  year={2014}
}

@article{cuccaro2004new,
  title={A new quantum ripple-carry addition circuit},
  author={Cuccaro, Steven A and Draper, Thomas G and Kutin, Samuel A and Moulton, David Petrie},
  journal={arXiv preprint quant-ph/0410184},
  year={2004}
}

@article{draper2000addition,
  title={Addition on a quantum computer},
  author={Draper, Thomas G},
  journal={arXiv preprint quant-ph/0008033},
  year={2000}
}

@article{proctor2022measuring,
  title={Measuring the capabilities of quantum computers},
  author={Proctor, Timothy and Rudinger, Kenneth and Young, Kevin and Nielsen, Erik and Blume-Kohout, Robin},
  journal={Nature Physics},
  volume={18},
  number={1},
  pages={75--79},
  year={2022},
  publisher={Nature Publishing Group UK, London}
}

@article{shehata2026bridging,
  title={Bridging paradigms: Designing for HPC-Quantum convergence},
  author={Shehata, Amir and Groszkowski, Peter and Naughton, Thomas and Meena, Muralikrishnan Gopalakrishnan and Wong, Elaine and Claudino, Daniel and Da Silva, Rafael Ferreira and Beck, Thomas},
  journal={Future Generation Computer Systems},
  volume={174},
  pages={107980},
  year={2026},
  publisher={Elsevier}
}

@article{beck2024integrating,
  title={Integrating quantum computing resources into scientific hpc ecosystems},
  author={Beck, Thomas and Baroni, Alessandro and Bennink, Ryan and Buchs, Gilles and P{\'e}rez, Eduardo Antonio Coello and Eisenbach, Markus and da Silva, Rafael Ferreira and Meena, Muralikrishnan Gopalakrishnan and Gottiparthi, Kalyan and Groszkowski, Peter and others},
  journal={Future Generation Computer Systems},
  volume={161},
  pages={11--25},
  year={2024},
  publisher={Elsevier}
}

@article{cranganore2024paving,
  title={Paving the way to hybrid quantum--classical scientific workflows},
  author={Cranganore, Sandeep Suresh and De Maio, Vincenzo and Brandic, Ivona and Deelman, Ewa},
  journal={Future Generation Computer Systems},
  volume={158},
  pages={346--366},
  year={2024},
  publisher={Elsevier}
}

@article{raj2026quantum,
  title={Quantum Integrated High-Performance Computing: Envisioning a layered architecture for next-generation hybrid computing infrastructure},
  author={Raj, Suman and Sai, Siva and Simmhan, Yogesh and Chard, Kyle and Buyya, Rajkumar},
  journal={Future Generation Computer Systems},
  pages={108858},
  year={2026},
  publisher={Elsevier}
}

@article{nahar2026qiov,
  title={qIoV: A quantum-driven approach for environmental monitoring and rapid response systems using internet of vehicles},
  author={Nahar, Ankur and Mondal, Koustav Kumar and Das, Debasis and Buyya, Rajkumar},
  journal={Ad Hoc Networks},
  volume={185},
  pages={104158},
  year={2026},
  publisher={Elsevier}
}

\onecolumn
\appendix

\section{Research Landscape}
\label{sec:s-landscape}

\begin{figure}[ht]
\centering
\includegraphics[width=\textwidth,height=0.78\textheight,keepaspectratio]{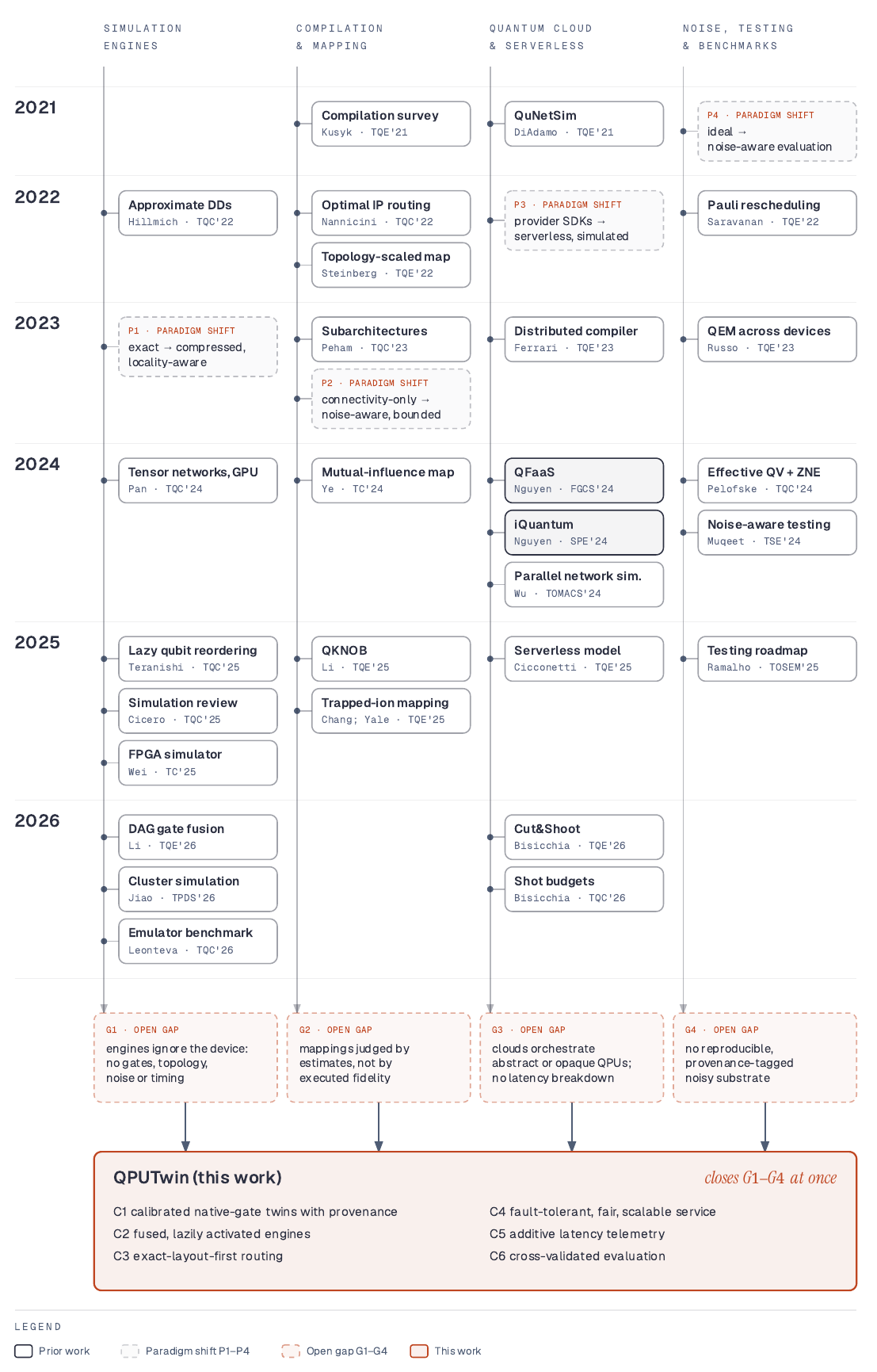}
\caption{Research landscape and system evolution: four research lines, the gaps G1-G4 that they leave, and the contributions C1-C6 of \qputwin{} that address them.}
\label{fig:landscape}
\end{figure}

Figure~\ref{fig:landscape} supports Section~\ref{sec:related}. It places the works of the four research lines on a timeline. The first line contains the simulation engines~\cite{hillmich2022approximating,pan2024tensor,teranishi2025lazy,cicero2025simulation,wei2025qutrefoil,li2026dagfusion,jiao2026communication,leonteva2026benchmarking}, the second line the work on compilation and mapping~\cite{kusyk2021survey,nannicini2022optimal,steinberg2022topological,peham2023optimal,ye2024mutual,li2025qknob,chang2025drivethrough,yale2025realization}, the third line the work on quantum cloud and serverless computing~\cite{diadamo2021qunetsim,ferrari2023modular,nguyen2024qfaas,nguyen2024iquantum,wu2024parallel,cicconetti2025serverless,bisicchia2026cutshoot,bisicchia2026shots}, and the fourth line the work on noise, testing and benchmarking~\cite{saravanan2022pauli,russo2023testing,pelofske2024increasing,muqeet2024mitigating,ramalho2025testing}. The figure marks the four changes (P1)-(P4) in the field and links the gaps G1-G4 that these lines leave to the contributions C1-C6 of \qputwin{} that address them. The figure uses the following venue abbreviations: TQC, ACM Transactions on Quantum Computing; TQE, IEEE Transactions on Quantum Engineering; TC, IEEE Transactions on Computers; TPDS, IEEE Transactions on Parallel and Distributed Systems; TOMACS, ACM Transactions on Modeling and Computer Simulation; TSE, IEEE Transactions on Software Engineering; TOSEM, ACM Transactions on Software Engineering and Methodology; FGCS, Future Generation Computer Systems; SPE, Software: Practice and Experience.

\section{Architecture Details}
\label{sec:s-architecture}

\begin{figure}[htbp]
\centering
\includegraphics[width=0.9\textwidth]{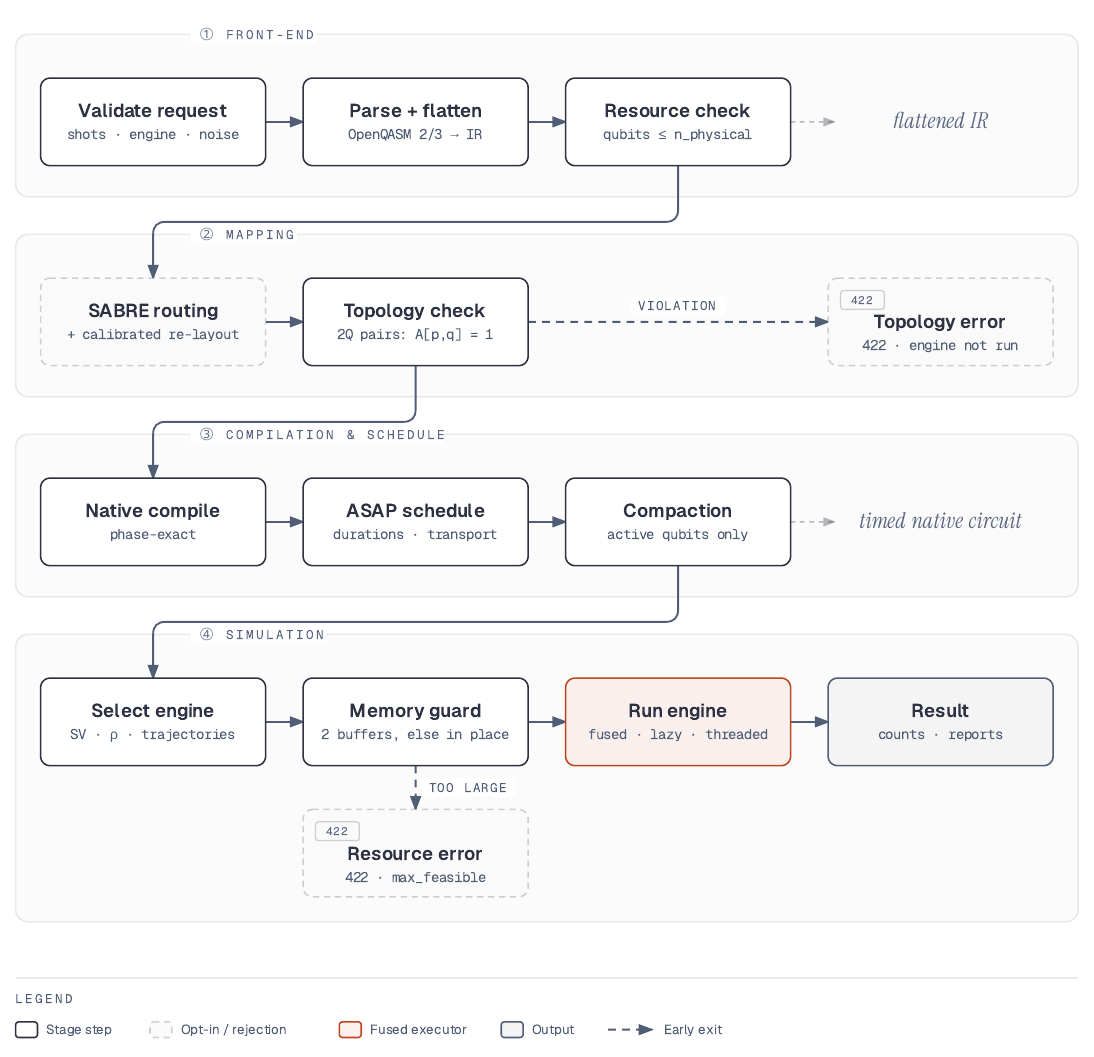}
\caption{Worker request pipeline in four stages; topology and memory violations exit early with Hypertext Transfer Protocol (HTTP) status 422.}
\label{fig:pipeline}
\end{figure}

\begin{figure}[htbp]
\centering
\includegraphics[width=\textwidth]{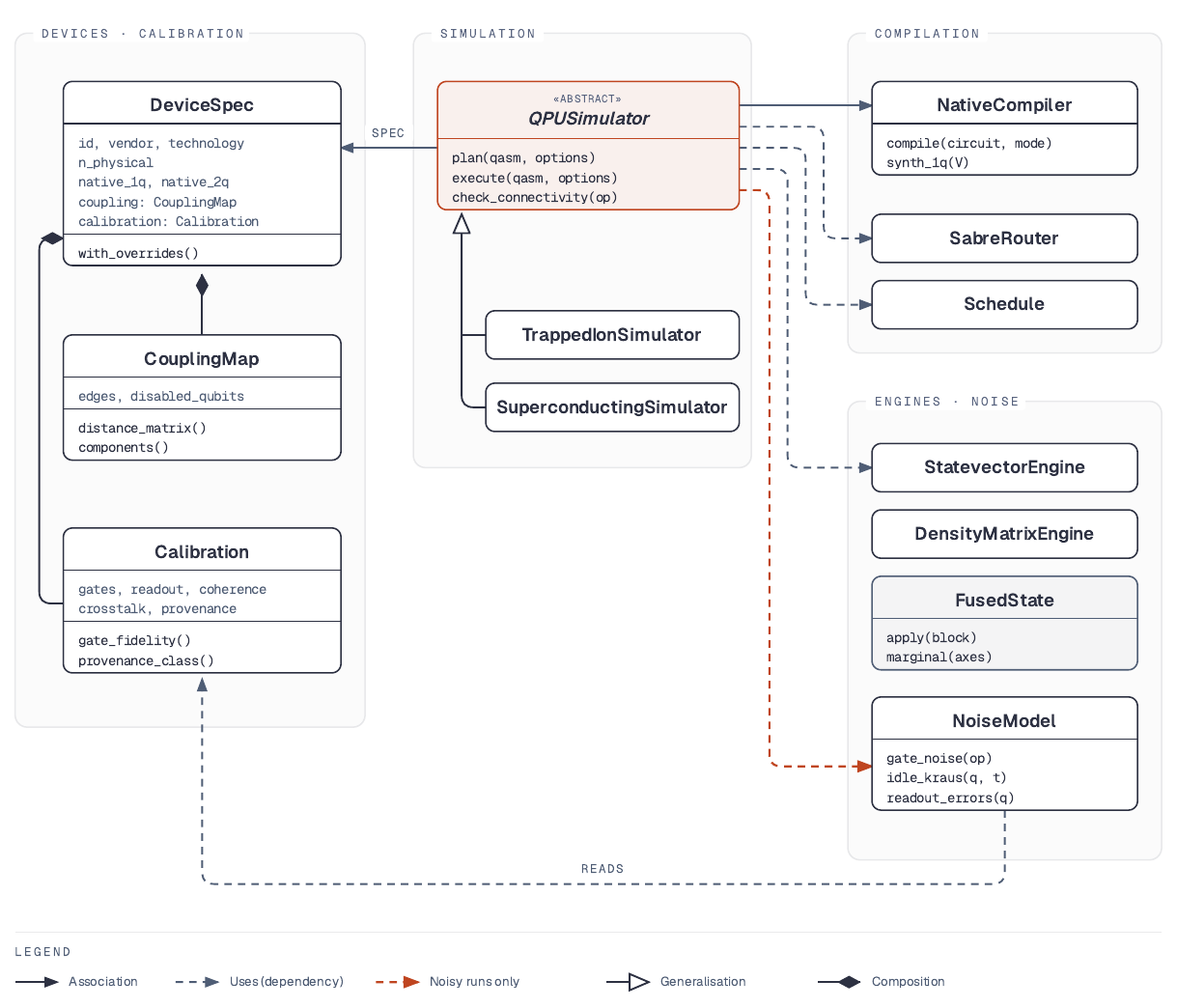}
\caption{Main classes of the \qputwin{} core library.}
\label{fig:classes}
\end{figure}

Figure~\ref{fig:pipeline} shows the four stages of the worker pipeline. A program that violates the topology or the memory budget leaves the pipeline with HTTP status 422 before it reaches an engine. Figure~\ref{fig:classes} shows the main classes of the shared core library, \texttt{qputwin\_core}. A \texttt{DeviceSpec} contains the coupling map and the calibration of one processor with provenance tags. The abstract class \texttt{QPUSimulator} has subclasses for trapped-ion and superconducting devices and implements the request pipeline. It uses the native compiler for each job, the SABRE router and the scheduler when they are requested or when timing is needed, the noise model for noisy runs, and the three engines of Section~\ref{sec:engines}. The orchestrator imports only the parts of the library that do not use numpy: the OpenQASM front end, the error types and the telemetry schema.

\section{Device Models}
\label{sec:s-devices}

\begin{figure}[htbp]
\centering
\includegraphics[width=0.84\textwidth,height=0.6\textheight,keepaspectratio]{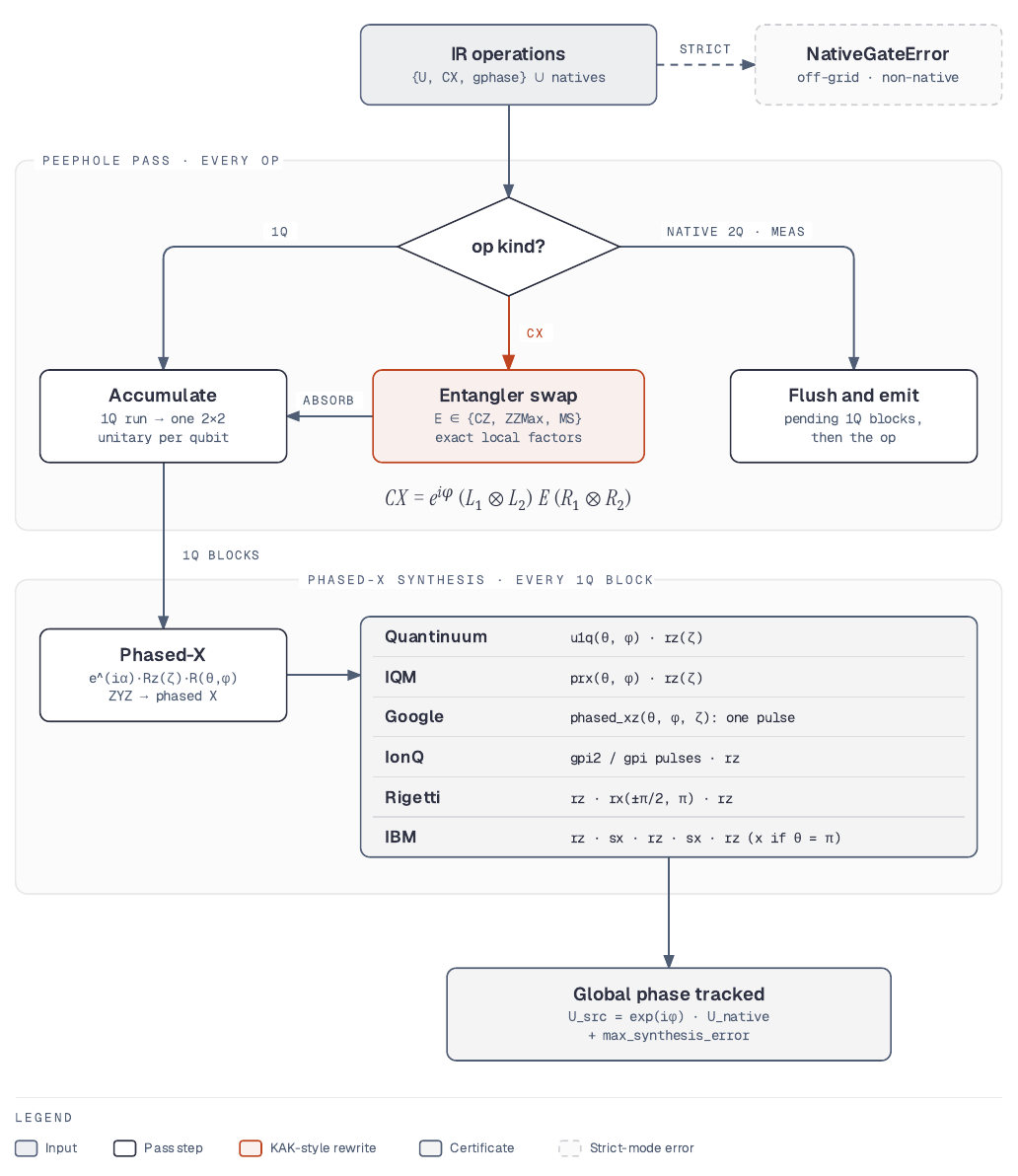}
\caption{Phase-exact native compiler: peephole entangler rewriting and phased-$X$ resynthesis with global-phase tracking.}
\label{fig:compiler}
\end{figure}

\paragraph{Native compilation.} Figure~\ref{fig:compiler} shows the native compiler of Section~\ref{sec:native}. On Willow, each single-qubit block is one \texttt{PhasedXZ} microwave pulse that includes the $Z$ rotation. On the IBM twins, each block has the form $R_z\,\sqrt{X}\,R_z\,\sqrt{X}\,R_z$ used by IBM, or is a single \texttt{x} or \texttt{sx} pulse when $\theta=\pi$ or $\pi/2$.

\begin{figure}[htbp]
\centering
\includegraphics[width=0.86\textwidth]{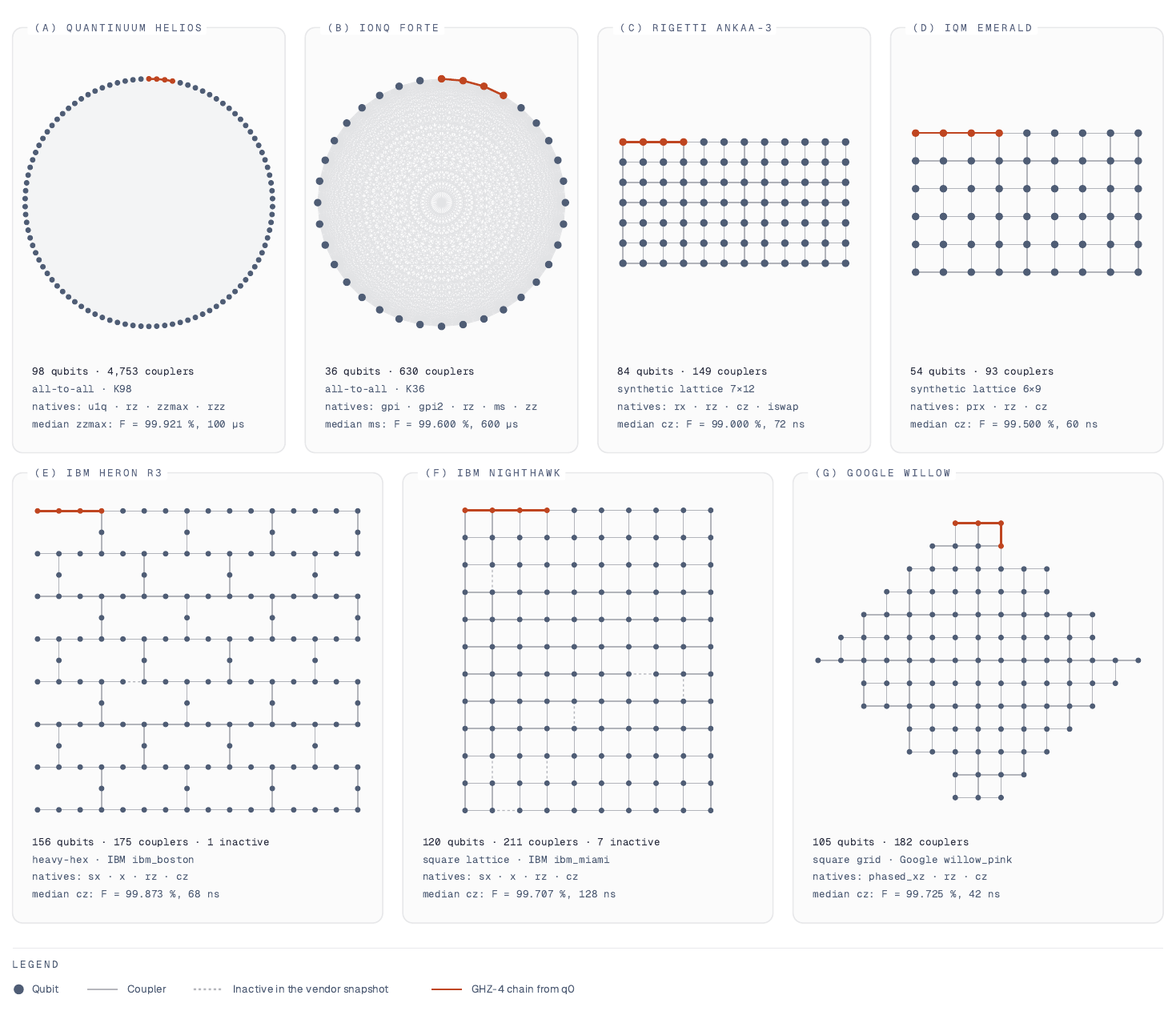}
\caption{Coupling graphs of the seven twins, with a four-qubit Greenberger-Horne-Zeilinger (GHZ) chain highlighted; dashed: couplers inactive in the IBM snapshot. Ankaa-3 and Emerald use synthetic lattices; Heron~r3, Nighthawk and Willow use the vendors' published maps.}
\label{fig:topologies}
\end{figure}

\paragraph{Coupling graphs.} Figure~\ref{fig:topologies} shows the seven coupling graphs: the complete graphs $K_{98}$ and $K_{36}$ (4\,753 and 630 couplers) of the trapped-ion twins; the synthetic $7\times12$ and $6\times9$ lattices (149 and 93 couplers) of Ankaa-3 and Emerald; the 156-qubit heavy-hex lattice of IBM for Heron~r3; the $12\times10$ lattice of IBM with 218 tunable couplers for Nighthawk; and the 105-qubit square grid of Google with 182 couplers (average degree 3.47, as on the specification sheet of Google\footnote{\url{https://quantumai.google/static/site-assets/downloads/willow-spec-sheet.pdf}}) for Willow. The IBM snapshots give an error of 1 to couplers that did not work at calibration time, and the twins remove these couplers.

\begin{figure}[htbp]
\centering
\includegraphics[width=0.86\textwidth,height=0.5\textheight,keepaspectratio]{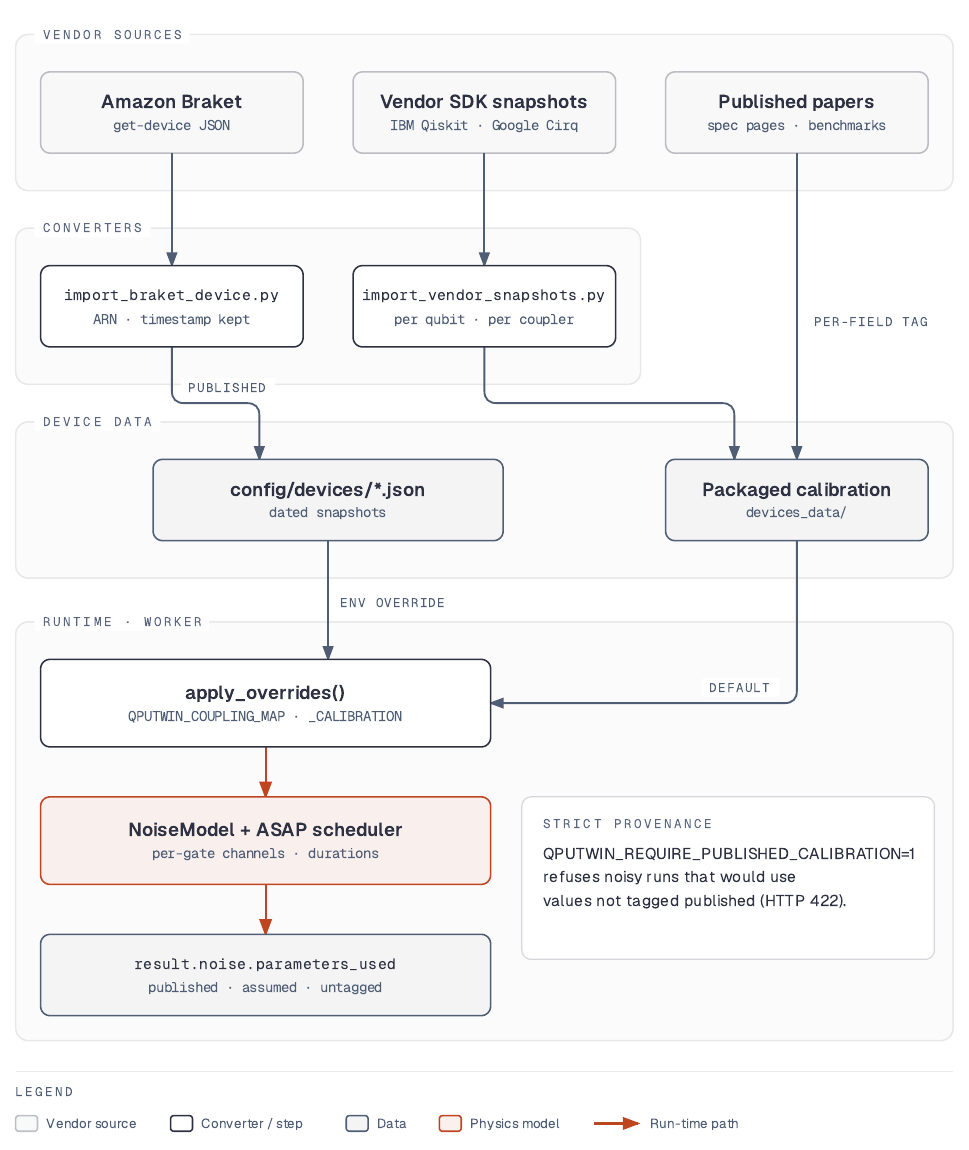}
\caption{Calibration data flow and provenance enforcement.}
\label{fig:calibration}
\end{figure}

\paragraph{Calibration data and noise channel.} Figure~\ref{fig:calibration} shows how vendor data are converted for the noise model. IBM provides the backend properties of its systems with Qiskit. Heron~r3 uses \texttt{ibm\_boston}, and Nighthawk uses \texttt{ibm\_miami}, the first Nighthawk system.\footnote{IBM describes \texttt{ibm\_boston} as its most performant Heron~r3 processor and \texttt{ibm\_miami} as the first Nighthawk, with 120 qubits and 218 tunable couplers: \url{https://newsroom.ibm.com/2025-11-12-ibm-delivers-new-quantum-processors,-software,-and-algorithm-breakthroughs-on-path-to-advantage-and-fault-tolerance}.} For each qubit and coupler, the IBM snapshots give $T_1$, $T_2$, asymmetric readout errors and lengths, single-qubit gate errors and all gate lengths. The Google snapshot gives idle $T_1$, readout errors, randomized-benchmarking errors, and CZ cross-entropy errors with the signed entangler angle errors of each coupler. The $T_2$ of Willow is derived from the incoherent part of the randomized-benchmarking error with the formula of the Cirq noise model. A converter produces the calibration files offline, so \qputwin{} does not use a vendor SDK at run time. If \texttt{QPUTWIN\_\allowbreak REQUIRE\_\allowbreak PUBLISHED\_\allowbreak CALIBRATION=1} is set, a worker refuses any noisy run that uses an assumed value. The feed-forward latency and, for Willow, the overhead per shot are not published and are not modelled.

\begin{figure}[htbp]
\centering
\includegraphics[width=\textwidth]{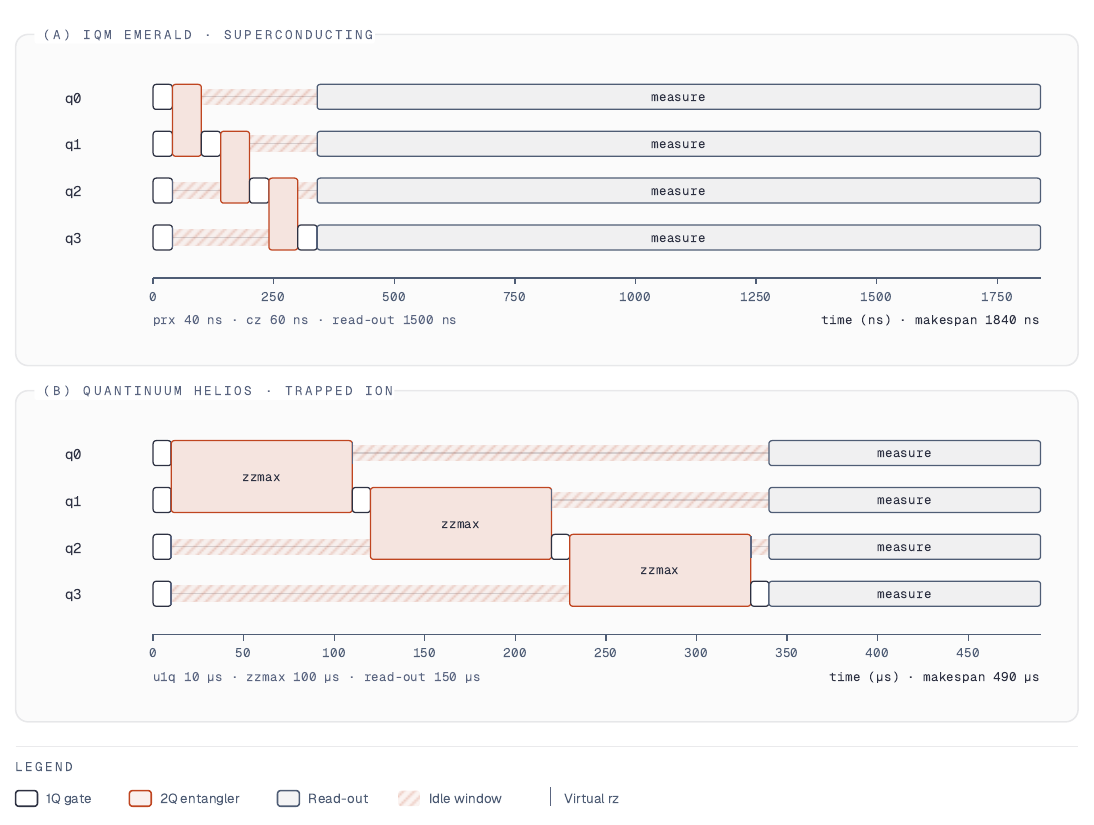}
\caption{As-soon-as-possible (ASAP) schedules of a four-qubit GHZ circuit on (a) IQM Emerald and (b) Quantinuum Helios; hatched spans are idle windows.}
\label{fig:schedule}
\end{figure}

\paragraph{Schedules.} Figure~\ref{fig:schedule} shows the schedules of the same four-qubit GHZ circuit on two twins. On Emerald, the gates finish after 340\,ns, and readout takes the other 1\,500\,ns of a 1.84\,$\mu$s shot. Therefore, each qubit spends more time idle or in readout than in gates. On Helios, each \texttt{zzmax} gate takes 100\,$\mu$s and the shot takes 490\,$\mu$s, without QCCD transport and cooling, whose durations are not published. The last qubit of the chain is idle for 220\,$\mu$s before its first entangling gate. The noise model applies relaxation in these idle windows and, in the trajectory engine, quasi-static detuning. Most durations of the four median-based twins are assumed, so their absolute times are only order-of-magnitude estimates. The difference of three orders of magnitude between superconducting shots (microseconds) and trapped-ion shots (milliseconds) does not depend on the assumed values.

\section{Engines and Routing}
\label{sec:s-engines}

This section gives further details of the engine selection in Figure~\ref{fig:engineselect}a and the routing method in Figure~\ref{fig:engineselect}b. The density matrix is also selected when the trajectories would not be one per shot, because the density matrix is exact for any number of shots. Binomial shot branching needs one simulation per reachable classical branch and not one simulation per shot. Before the memory guard rejects a job, it lets the fused executor use its single-buffer mode.

The exact-layout search places logical qubits in breadth-first order, starting from the qubit with the most interactions. It accepts a physical qubit only if this qubit is coupled to the images of all placed neighbours and has enough free couplers, and it tries start positions from the centre of the chip outwards. A degree test rejects impossible cases at once. For example, a star whose centre has more neighbours than any physical qubit cannot be embedded. The selection of SABRE trials by the size of the compiled circuit, and not by the SWAP count of a trial pass, reduces the entanglers of a 16-qubit star GHZ circuit on the two synthetic lattices from 36-42 to 26-29.

The following details concern the fused executor in Figure~\ref{fig:executor}. A diagonal block never activates an axis. On $\ket{0}$ it only adds a phase, so the executor keeps only the entries whose bits on the inactive axes are zero. A dense block whose axes are adjacent in the stored order, and lie above a contiguous group of lower axes, is applied as one batched product on a view of shape $(2^{p_0}, 2^{k}, 2^{r})$. Diagonal blocks multiply each chunk by a phase table indexed by the bits of the axes of the block. In single-buffer mode, a block on non-adjacent axes gathers its chunk, multiplies it and writes the result back to the same memory. Before the denormal residues of Section~\ref{sec:engines} were set to zero, they had filled a 24-qubit GHZ state with $1.68\times10^{7}$ amplitudes close to zero. The executor never transposes a 256\,MiB state back to the standard order.

In the batched trajectory executor, the rows are not normalised. Each branch probability is computed relative to the norm of its row, and a row is rescaled only before its norm could underflow. In a window that contains a jump, one-qubit operators are kept as $2\times2$ matrices until a two-qubit gate absorbs them. On the IBM Heron twin, a noisy 12-qubit QAOA job, which routing spreads over 15 qubits, takes 3.3-3.4\,s on four threads, and a 12-qubit QFT adder takes 9.5-9.9\,s (three repetitions each, in the test of Section~\ref{sec:rq7}).

\section{Service and Telemetry}
\label{sec:s-service}

\begin{figure}[htbp]
\centering
\begin{subfigure}[b]{0.4\textwidth}
\centering
\includegraphics[width=\linewidth]{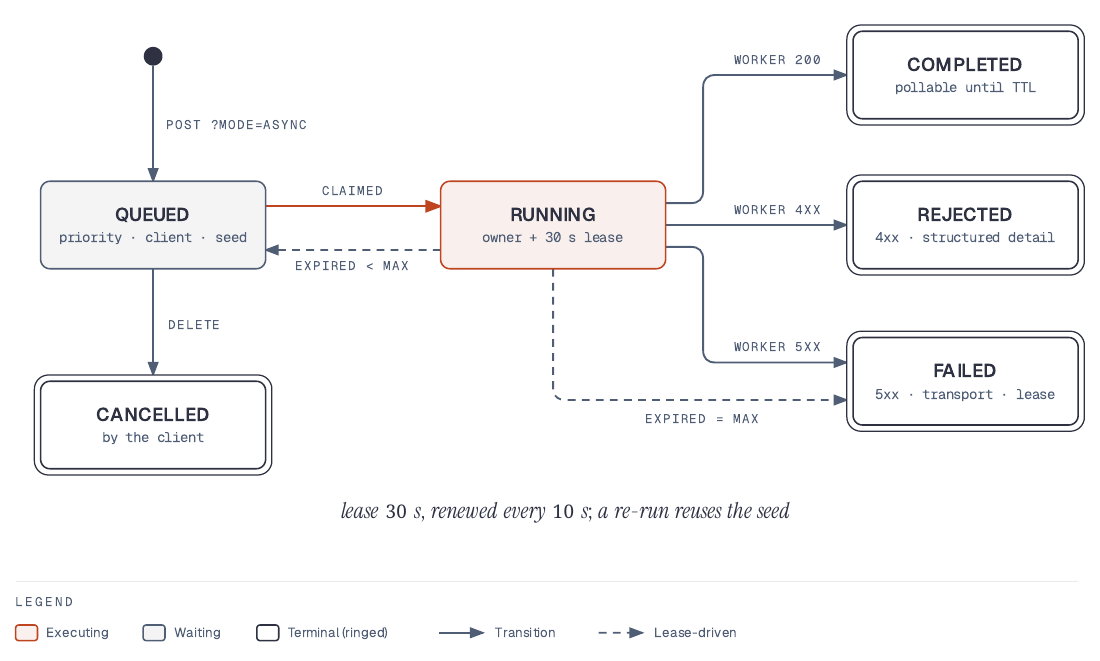}
\caption{Job life cycle}
\end{subfigure}\hfill
\begin{subfigure}[b]{0.57\textwidth}
\centering
\includegraphics[width=\linewidth]{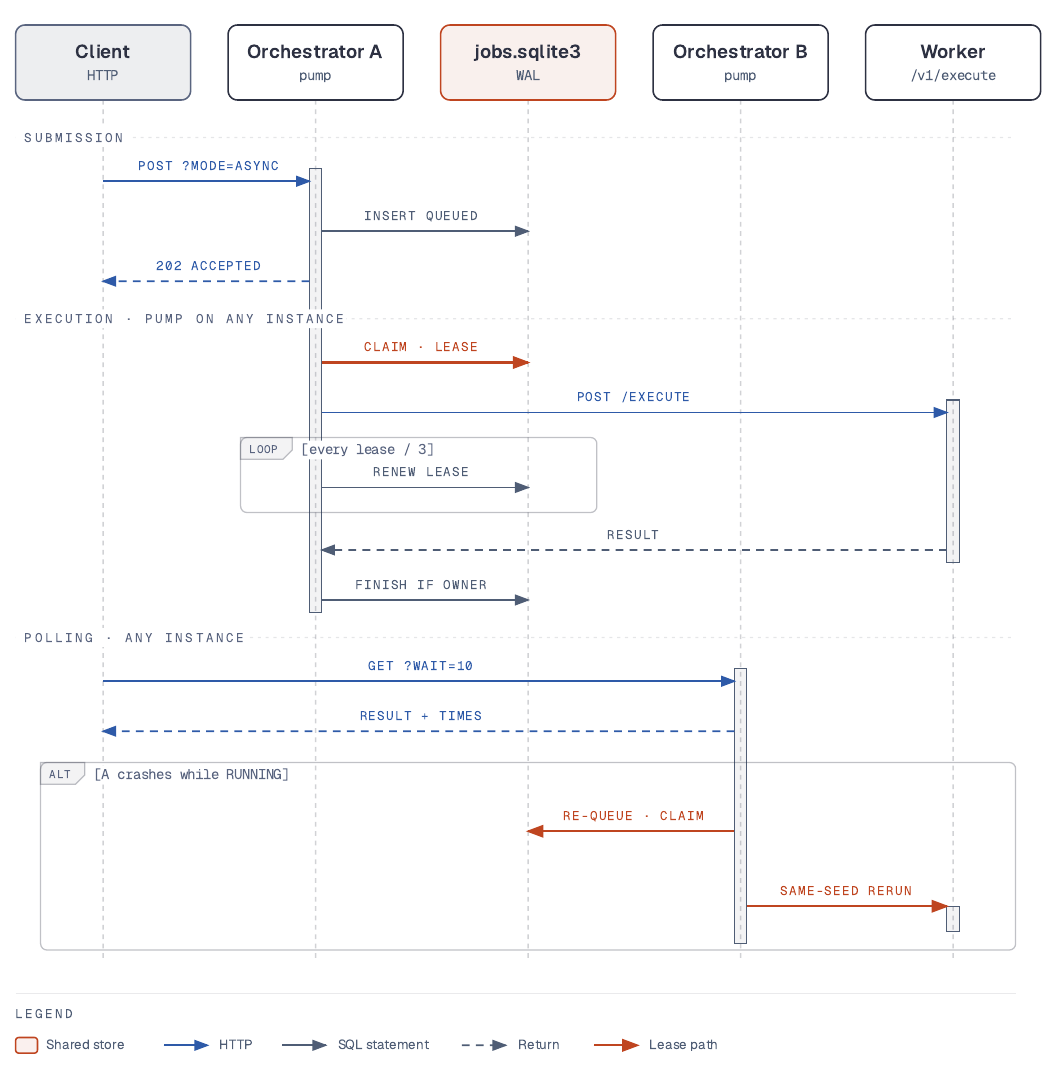}
\caption{Submission, execution and lease recovery}
\end{subfigure}
\caption{Asynchronous jobs: (a) life cycle; (b) submission, execution and lease recovery.}
\label{fig:async}
\end{figure}

\begin{figure}[htbp]
\centering
\includegraphics[width=0.92\textwidth]{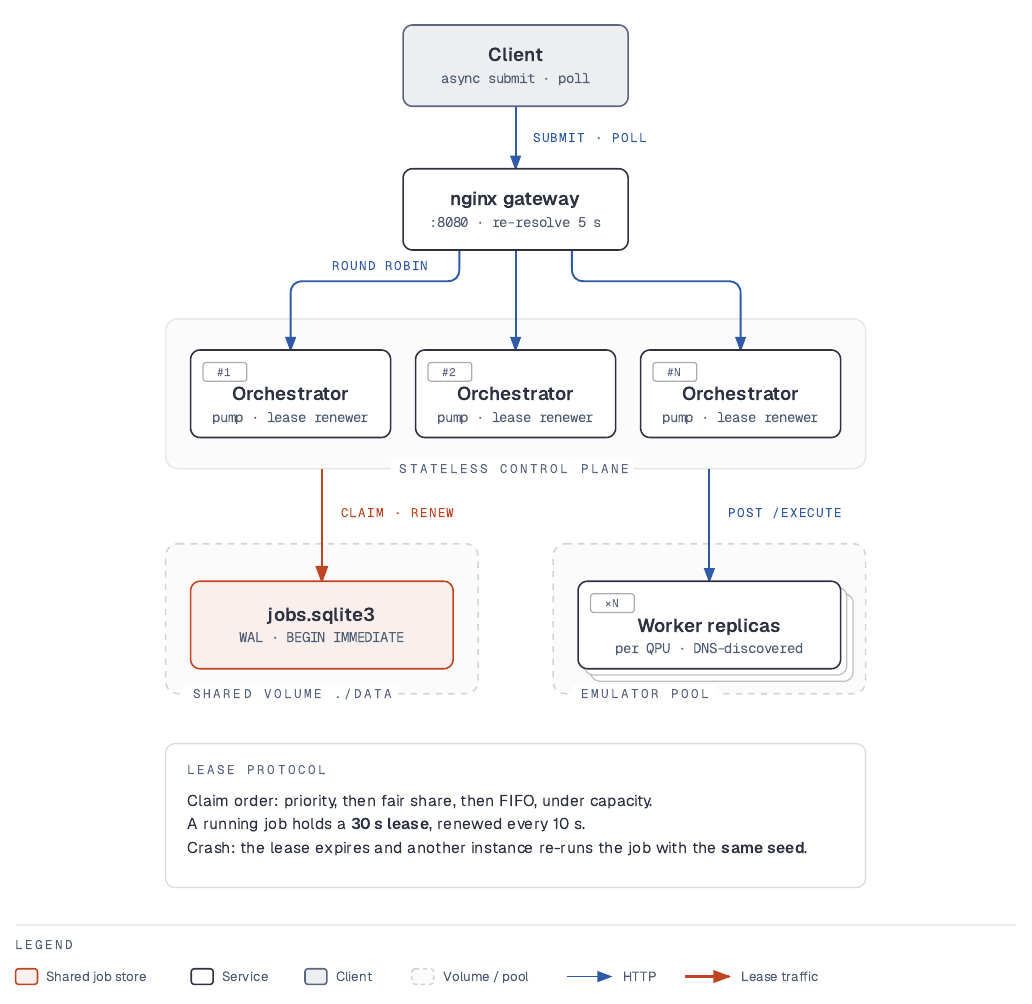}
\caption{High-availability deployment with a shared, lease-based job store.}
\label{fig:ha}
\end{figure}

\paragraph{Asynchronous jobs and deployment.} Figure~\ref{fig:async} shows the life cycle of an asynchronous job and the sequence of submission, execution and lease recovery. The orchestrator answers an asynchronous request with \texttt{202 Accepted} after the job is stored in the job store. Jobs remain in the store when an orchestrator restarts, and the store keeps a limited number of finished jobs. The order of last service used by Algorithm~\ref{alg:claim} is stored in a small table that is updated once per claim, so the ordering needs one primary-key lookup. Figure~\ref{fig:ha} shows the high-availability deployment. The orchestrator sends requests to the worker replica with the fewest requests in flight and tries another replica if a connection fails. The nginx gateway also handles the opening and closing of many connections, which a single Python event loop handles poorly.

\begin{figure}[htbp]
\centering
\includegraphics[width=\textwidth]{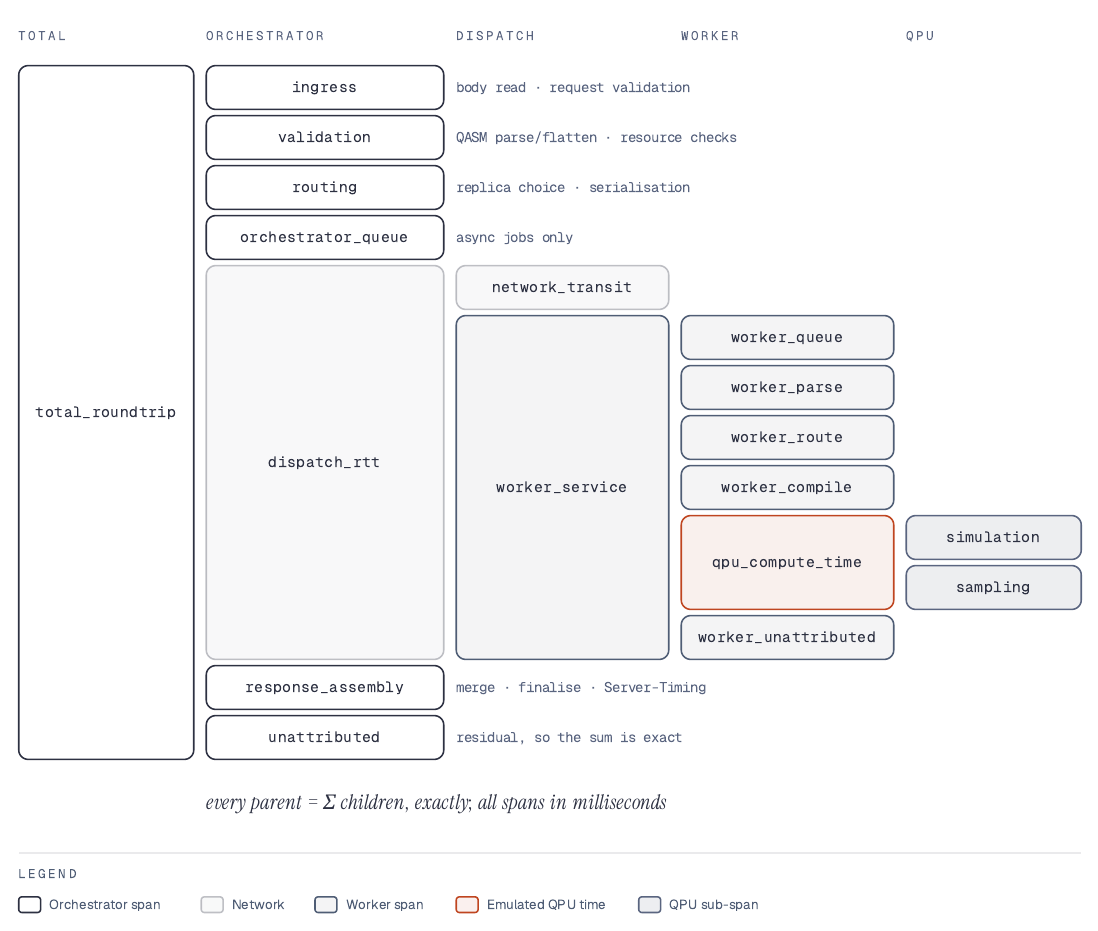}
\caption{Additive latency decomposition: each parent span equals the sum of its children.}
\label{fig:wbs}
\end{figure}

\begin{figure}[htbp]
\centering
\includegraphics[width=0.9\textwidth]{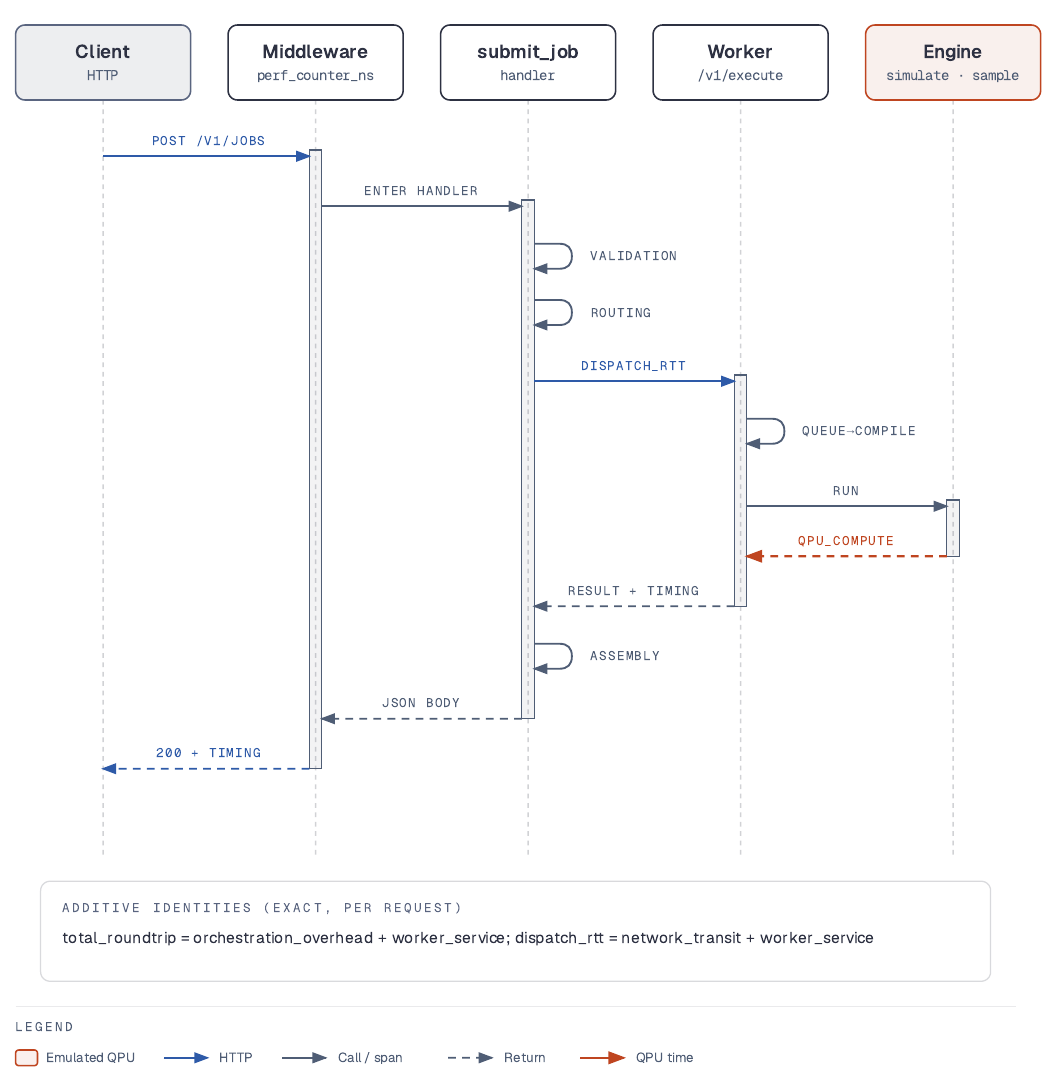}
\caption{Synchronous request sequence with its telemetry spans.}
\label{fig:syncseq}
\end{figure}

\paragraph{Telemetry.} Figure~\ref{fig:wbs} shows the additive decomposition of Section~\ref{sec:telemetry}, and Figure~\ref{fig:syncseq} shows the message sequence of a synchronous request with its spans. If an asynchronous job is executed by another instance or after a restart, the spans before dispatch are read from the job store, and the queue time is measured with the realtime clock of the host and marked in the record. The \texttt{Server-Timing} header contains a total that is measured after serialisation.

\section{Additional Results}
\label{sec:s-results}

\subsection{RQ1: correctness}
\begin{figure}[htbp]
\centering
\includegraphics[width=0.78\textwidth]{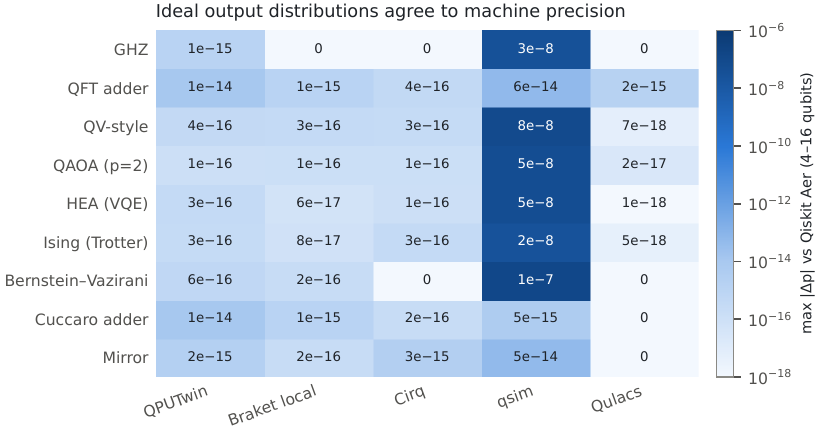}
\caption{Worst deviation of each simulator's ideal output distribution from Qiskit Aer~\cAer{}.}
\label{fig:correctness}
\end{figure}

\begin{figure}[htbp]
\centering
\begin{subfigure}[b]{0.5\textwidth}
\centering
\includegraphics[width=\linewidth]{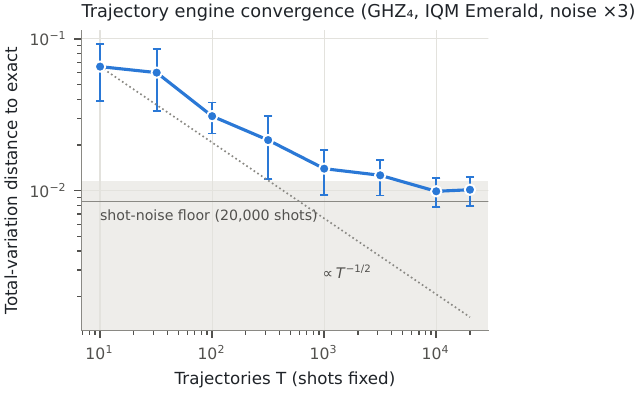}
\caption{Trajectory convergence}
\end{subfigure}\hfill
\begin{subfigure}[b]{0.46\textwidth}
\centering
\includegraphics[width=\linewidth]{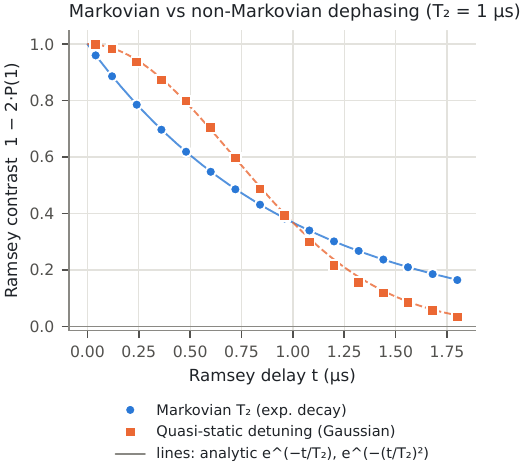}
\caption{Markovian vs.\ quasi-static dephasing}
\end{subfigure}
\caption{Trajectory engine: (a) convergence to the exact density matrix; (b) Ramsey decay with Markovian and quasi-static dephasing.}
\label{fig:trajectory}
\end{figure}

Figure~\ref{fig:correctness} gives the largest deviation of the ideal output distribution of each simulator from Qiskit Aer for all nine families at 4, 8, 12 and 16 qubits. Figure~\ref{fig:trajectory} tests the trajectory engine with GHZ$_4$ on Emerald at noise scale~3 and five seeds. The sampling error decreases from 0.066 at $T=10$ trajectories to 0.014 at $T=1000$, approximately as $T^{-1/2}$, and reaches the noise floor of 20\,000 shots (mean 0.0085, 95th percentile 0.0115) at about $T=10^4$. Both dephasing models give their analytic Ramsey curves: an exponential curve for Markovian $T_2$, and a Gaussian curve for quasi-static detuning, which a Markovian channel per window cannot represent. A separate test suite runs each large-state branch of the fused executor (chunked gathers, and cached and per-row phase tables) on small states by reducing the chunk and table limits, for each block width from one to five and for one or three threads.

\subsection{RQ2: what the twins predict}
\begin{figure}[htbp]
\centering
\begin{subfigure}[b]{0.48\textwidth}
\centering
\includegraphics[width=\linewidth]{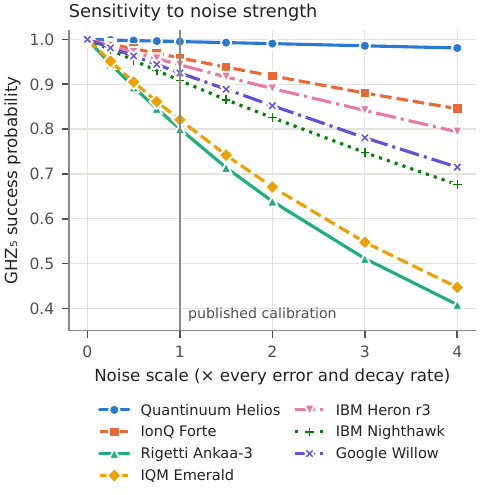}
\caption{Sensitivity to the noise scale}
\end{subfigure}\hfill
\begin{subfigure}[b]{0.5\textwidth}
\centering
\includegraphics[width=\linewidth]{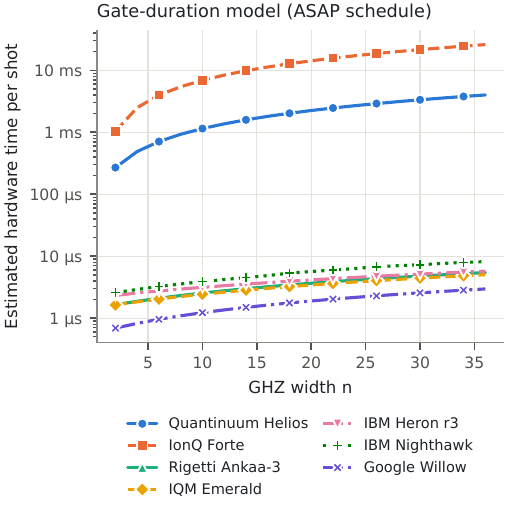}
\caption{Estimated hardware time per shot}
\end{subfigure}
\caption{(a) GHZ$_5$ success versus a global noise multiplier; (b) estimated hardware time per shot.}
\label{fig:sweep}
\end{figure}

\paragraph{Noise sensitivity and shot time.} When every error rate is multiplied by four, the GHZ$_5$ success probability decreases from 0.995 to 0.981 on Helios, from 0.959 to 0.845 on Forte, from 0.943 to 0.794 on Heron, from 0.925 to 0.715 on Willow and from 0.908 to 0.676 on Nighthawk, but from 0.800 to 0.408 on Ankaa-3 and from 0.821 to 0.447 on Emerald (Figure~\ref{fig:sweep}a). Figure~\ref{fig:sweep}b gives the estimated time per shot. Willow has the shortest shots, because its readout takes 600\,ns, compared with 1.5-2.4\,$\mu$s on the other superconducting twins. The estimates for the superconducting twins do not include overhead per shot, except the published repetition delay of IBM, which dominates the job time. For example, 1\,000 shots of a six-qubit GHZ circuit on Nighthawk take 4.0\,s, and the circuit itself takes 3.3\,ms of this time. For GHZ$_{10}$, the product of the gate and readout fidelities is 0.661 and 0.696 for Ankaa-3 and Emerald, and 0.919, 0.881 and 0.803 for Heron, Willow and Nighthawk. All of these values are higher than the exact values in Figure~\ref{fig:fidelity}.

\begin{figure}[htbp]
\centering
\includegraphics[width=\textwidth]{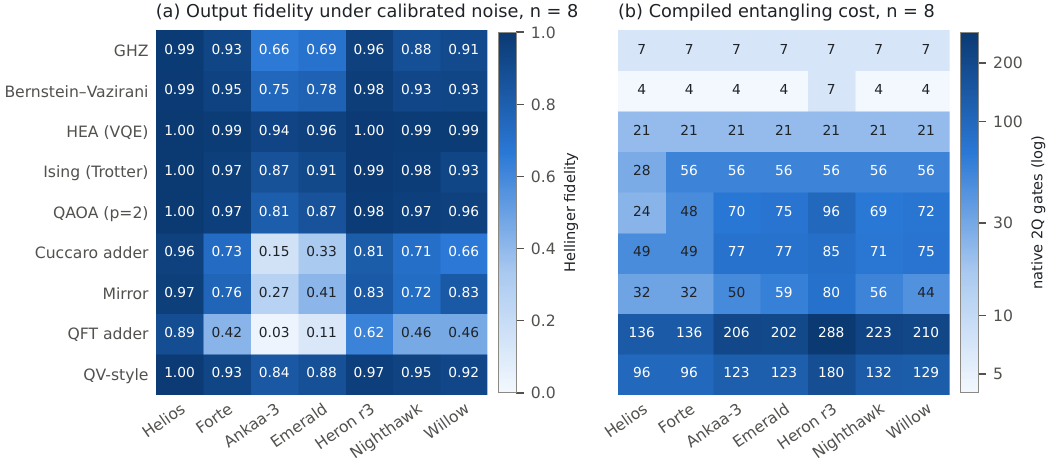}
\caption{(a) Hellinger fidelity of nine circuit families at eight qubits; (b) native two-qubit gate counts.}
\label{fig:families}
\end{figure}

\begin{figure}[htbp]
\centering
\includegraphics[width=\textwidth]{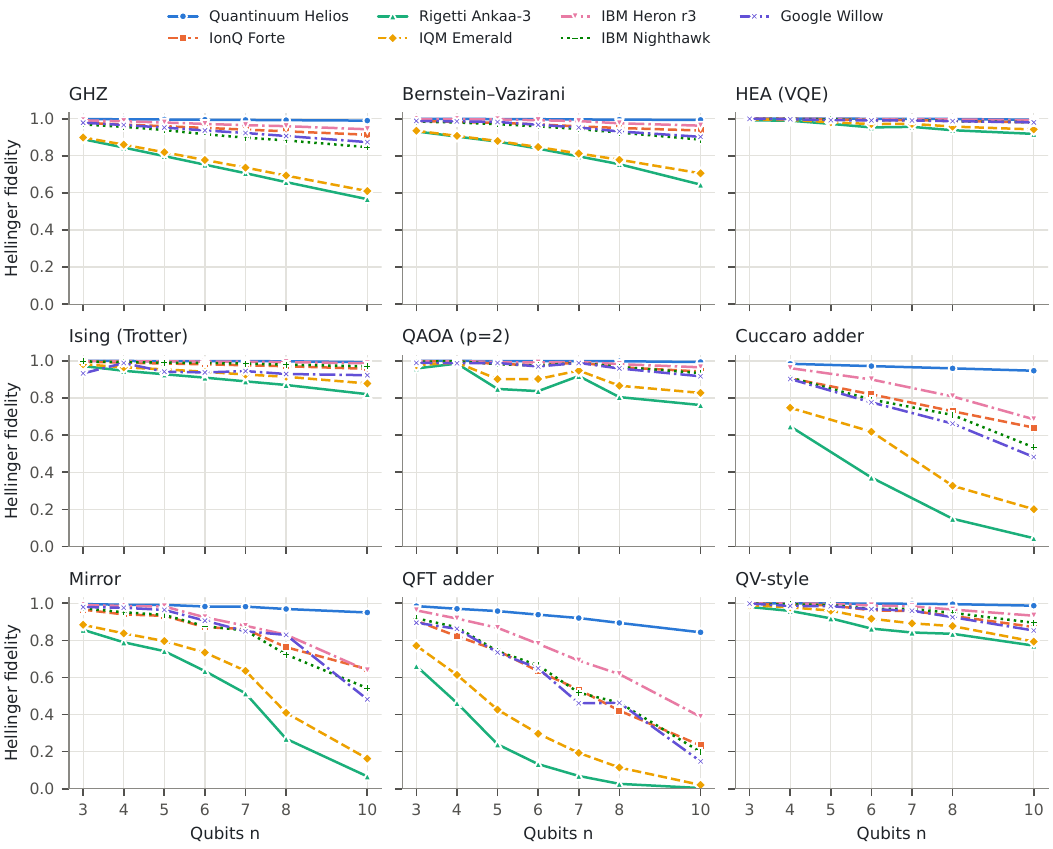}
\caption{Hellinger fidelity versus width for nine circuit families on the seven twins.}
\label{fig:width}
\end{figure}

\paragraph{Circuit families and width.} Figure~\ref{fig:families} gives the Hellinger fidelity and the native two-qubit gate counts of the nine families at eight qubits, and Figure~\ref{fig:width} gives the fidelity of each family as a function of width. Helios has the highest fidelity for every family and width. The order of the other twins depends on the circuit and, for the snapshot twins, on the placement. All snapshot-twin results in this section use the calibration-aware re-layout. With it, Heron, which has the lowest gate and readout errors of the superconducting twins, is second after Helios on GHZ and on the QFT adder at all widths, and on mirror circuits up to eight qubits. At ten qubits on Ankaa-3, the QFT adder, the Cuccaro adder and the mirror circuit reach 0.004, 0.044 and 0.066, so a single circuit is not sufficient to rank devices. On the heavy-hex lattice of Heron, routing places the ten-qubit mirror circuit on 15 physical qubits. Its density matrix needs 16\,GiB, or 32\,GiB with two buffers. The single-buffer executor ran it in-process in 60\,s with an estimated peak of 24\,GiB; a worker with the default limit of 12\,GiB would reject it. The Hellinger fidelity is also high for outputs with high entropy. For example, the eight-qubit QV-style circuit on Ankaa-3 has $F_H=0.84$, although its estimated success probability is only 0.15. Therefore, deterministic families and heavy-output tests distinguish devices better.

\begin{figure}[htbp]
\centering
\includegraphics[width=\textwidth]{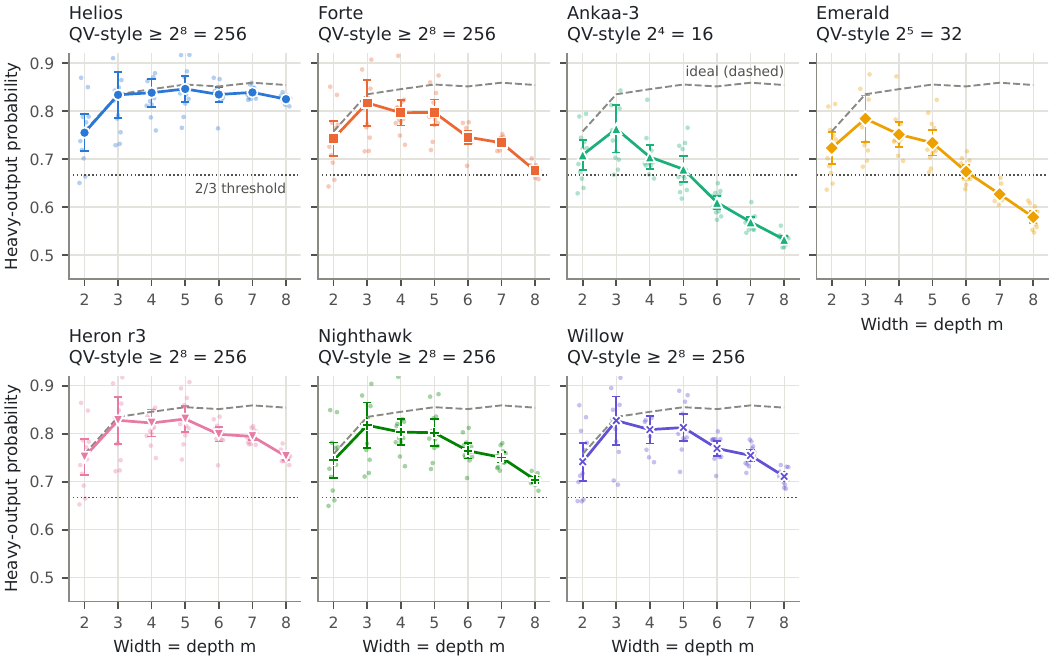}
\caption{Heavy-output probability of QV-style circuits under calibrated noise.}
\label{fig:qv}
\end{figure}

\paragraph{QV-style test.} The heavy-output test follows the protocol of Cross et al.~\cite{cross2019qv} with 12 random circuits per width. A width passes when the mean heavy-output probability minus two standard errors is larger than $2/3$ (Figure~\ref{fig:qv} and Table~\ref{tab:qv}). The test compares noise models; it is not a certified quantum volume.

\begin{table}[htbp]
\caption{QV-style heavy-output test (relative comparison of the noise models, not a certified quantum volume).}
\label{tab:qv}
\centering
\small
\rowcolors{2}{QPUTwinStripe}{white}
\begin{tabular}{@{}lll@{}}
\toprule
\rowcolor{QPUTwinHeader}
\textbf{Twin} & \textbf{Widths passing} & \textbf{QV-style result} \\
\midrule
Quantinuum Helios~\cHelios & 2-8 (all tested) & $\ge 2^8 = 256$ \\
IonQ Forte~\cForte & 2-8 (all tested; width 8 by a margin of 0.002) & $\ge 2^8 = 256$ \\
IBM Heron r3~\cHeron & 2-8 (all tested) & $\ge 2^8 = 256$ \\
Google Willow~\cWillow & 2-8 (all tested) & $\ge 2^8 = 256$ \\
IBM Nighthawk~\cNighthawk & 2-8 (all tested; width 8 by a margin of 0.03) & $\ge 2^8 = 256$ \\
IQM Emerald~\cEmerald & 2-5 & $2^5 = 32$ \\
Rigetti Ankaa-3~\cAnkaa & 2-4 & $2^4 = 16$ \\
\bottomrule
\end{tabular}
\end{table}

\begin{figure}[htbp]
\centering
\includegraphics[width=\textwidth]{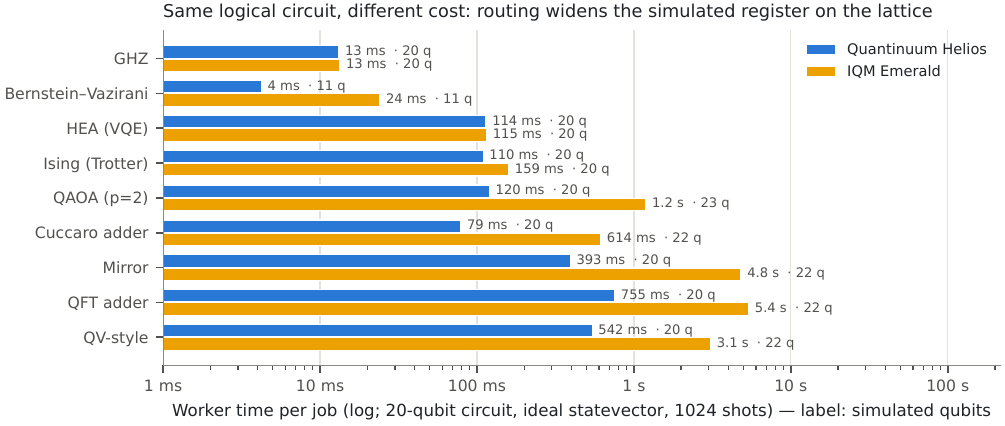}
\caption{Worker time per job for 20-qubit circuits on Helios and Emerald; labels give the simulated width.}
\label{fig:pipelinetime}
\end{figure}

\paragraph{Simulated register.} Routing adds entanglers, and it also increases the number of simulated qubits, because SABRE moves logical qubits through physical qubits that the circuit does not use (Figure~\ref{fig:pipelinetime} and Table~\ref{tab:register}). Families that embed without SWAPs take about the same time on Helios and Emerald. On the lattices, routing takes about as long as simulation, and for the Cuccaro adder it takes longer (366\,ms against 217\,ms).

\begin{table}[htbp]
\caption{Simulated register and worker time at 20 logical qubits. Routing on the lattices enlarges the register the emulator must simulate (bold: largest).}
\label{tab:register}
\centering
\small
\rowcolors{2}{QPUTwinStripe}{white}
\resizebox{\textwidth}{!}{%
\begin{tabular}{@{}lccccccr@{}}
\toprule
\rowcolor{QPUTwinHeader}
\textbf{Family} & \textbf{Helios / Forte} & \textbf{Ankaa-3} & \textbf{Emerald} & \textbf{Heron r3} & \textbf{Nighthawk} & \textbf{Willow} & \textbf{Emerald vs.\ Helios worker time} \\
\midrule
QFT adder & 20 & 24 & 22 & 24 & \textbf{25} & 22 & 5.4\,s vs.\ 0.76\,s ($7.1\times$) \\
QAOA & 20 & 22 & 23 & \textbf{24} & 21 & 22 & 1.19\,s vs.\ 0.12\,s ($9.9\times$) \\
Mirror & 20 & 20 & 22 & 20 & \textbf{25} & 20 & 4.8\,s vs.\ 0.39\,s ($12.3\times$) \\
Cuccaro adder & 20 & 23 & 22 & \textbf{26} & \textbf{26} & 22 & 0.61\,s vs.\ 0.08\,s ($7.8\times$) \\
QV-style & 20 & 22 & 22 & 21 & 21 & 22 & 3.1\,s vs.\ 0.54\,s ($5.7\times$) \\
GHZ & 20 & 20 & 20 & 20 & 20 & 20 & 13\,ms vs.\ 13\,ms ($1.0\times$) \\
\bottomrule
\end{tabular}}
\end{table}

\subsection{RQ3: engine performance}
\begin{figure}[htbp]
\centering
\includegraphics[width=\textwidth]{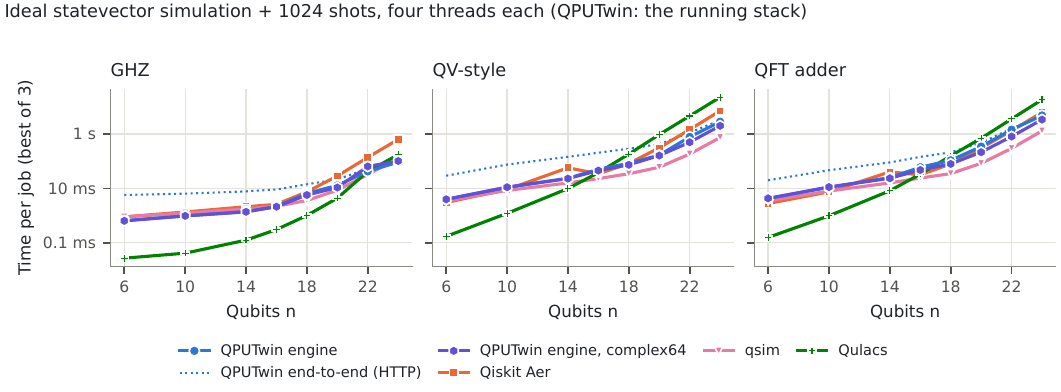}
\caption{Ideal statevector time with four threads; dotted: end-to-end round trip of the \qputwin{} service.}
\label{fig:sv4}
\end{figure}

\begin{figure}[htbp]
\centering
\includegraphics[width=\textwidth]{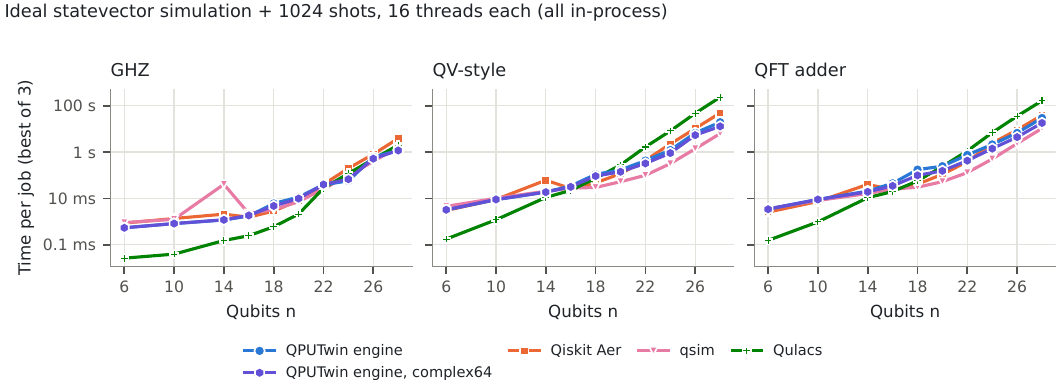}
\caption{Ideal statevector time with all 16 threads for every simulator.}
\label{fig:sv16}
\end{figure}

\paragraph{Four and 16 threads.} With the four threads of a worker (Figure~\ref{fig:sv4}), \qputwin{} is 1.9-$2.5\times$ faster than Aer on QV-style circuits at 20-24 qubits, while Aer is up to $1.15\times$ faster on the QFT adder at 20-22 qubits and $1.3\times$ slower at 24 qubits. With all 16 threads (Figure~\ref{fig:sv16}; \qputwin{} in-process, up to 28 qubits), \qputwin{} is the fastest on GHZ at 24 and 28 qubits (1.17\,s at 28 qubits, compared with 1.61\,s for qsim, 2.01\,s for Qulacs and 3.86\,s for Aer), but qsim and Qulacs are faster at 26 qubits. On deep circuits, qsim is the fastest at every width: at 28 qubits and equal precision, it is $2.0\times$ faster on QV-style circuits and $1.7\times$ faster on the QFT adder. \qputwin{} is faster than Aer from 24 qubits ($2.5\times$ on the 28-qubit QV-style circuit) and faster than Qulacs above 20 qubits. Its noisy density-matrix engine runs a 14-qubit QV-style circuit in 11.6\,s, compared with 32.9\,s for Aer.

\begin{figure}[htbp]
\centering
\includegraphics[width=0.6\textwidth]{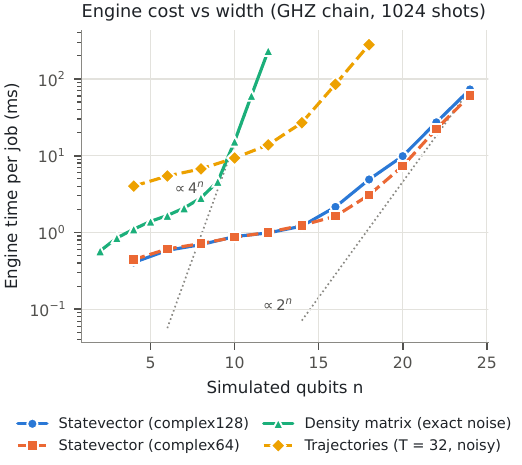}
\caption{\qputwin{} engine time versus simulated width; dotted guides show $2^n$ and $4^n$.}
\label{fig:scaling}
\end{figure}

\begin{figure}[htbp]
\centering
\includegraphics[width=\textwidth]{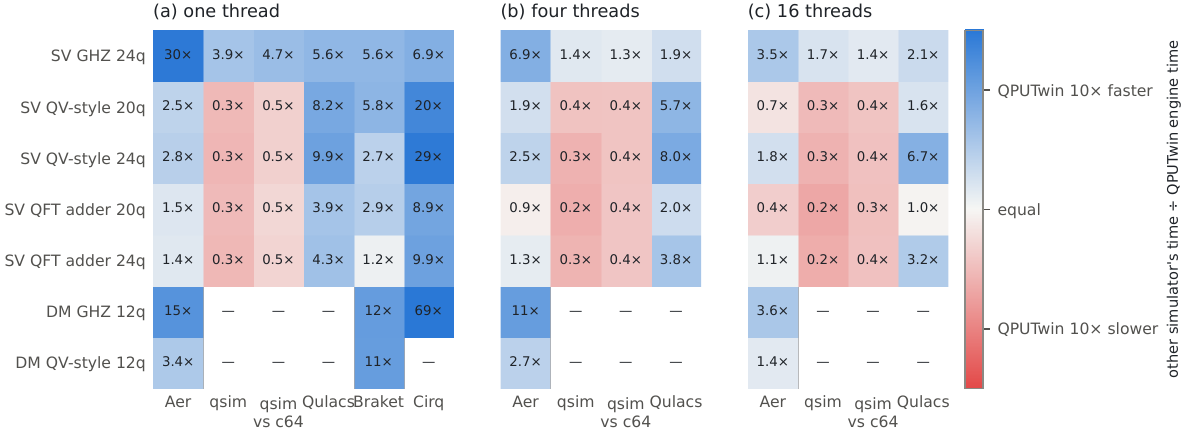}
\caption{Simulator time relative to the \qputwin{} engine (values $>1$: \qputwin{} faster).}
\label{fig:relative}
\end{figure}

\paragraph{Scaling and relative speed.} Figure~\ref{fig:scaling} shows the engine time of \qputwin{} as a function of width. The statevector engine runs a 24-qubit GHZ chain, which is the best case for lazy activation, in 73\,ms on one thread (61\,ms in complex64). The density-matrix engine runs 12 qubits in 0.23\,s, and the batched trajectory engine runs 18 qubits with 32 trajectories in 0.28\,s. Figure~\ref{fig:relative} gives the time of each other simulator relative to the engine time of \qputwin{} for all widths and thread counts.

\paragraph{Capacity.} In the capacity test of Figure~\ref{fig:capacity}, qsim is faster than \qputwin{} on GHZ at 30 qubits (6.8\,s against 10.5\,s) and equal at 31 qubits. In complex64 at 32 qubits, \qputwin{} takes 22.3\,s, compared with 27.5\,s for qsim and 72.2\,s for Aer. The single-buffer mode is slower on deep circuits, because its gather and scatter operations access the memory twice. The 31-qubit QV-style run in complex128 took 452\,s, compared with 71\,s at 30 qubits with two buffers, and Aer needed 438\,s. Noisy density matrices reach 15 qubits (a 16\,GiB matrix) on both \qputwin{} and Aer, and both refuse 16 qubits. At 15 qubits, \qputwin{} uses two buffers, while Aer uses one.

\subsection{RQ4: compilation and routing}
\begin{figure}[htbp]
\centering
\includegraphics[width=0.85\textwidth]{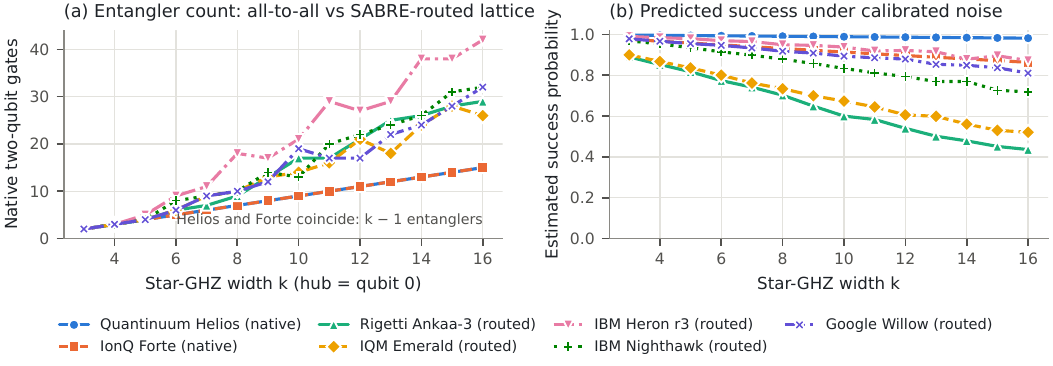}
\caption{(a) Native entanglers for a star GHZ state; (b) estimated success under calibrated noise.}
\label{fig:routing}
\end{figure}

\begin{figure}[htbp]
\centering
\begin{subfigure}[b]{0.48\textwidth}
\centering
\includegraphics[width=\linewidth]{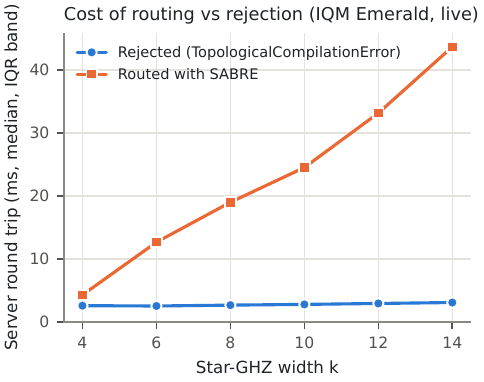}
\caption{Rejection vs.\ routing on Emerald}
\end{subfigure}\hfill
\begin{subfigure}[b]{0.48\textwidth}
\centering
\includegraphics[width=\linewidth]{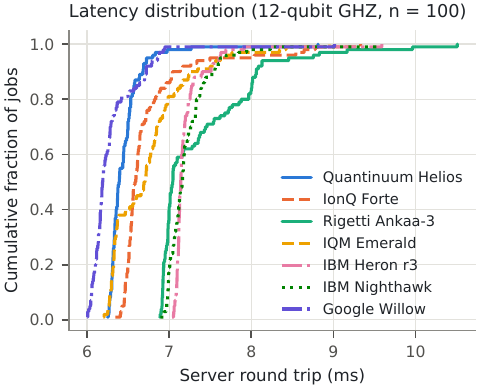}
\caption{Round-trip distribution}
\end{subfigure}
\caption{(a) Round trip of a star GHZ on Emerald, rejected versus routed; (b) round-trip CDF of a 12-qubit GHZ job.}
\label{fig:routelat}
\end{figure}

For the star GHZ circuit of Figure~\ref{fig:routing}, routing needs 26-32 entanglers on the square lattices at $k=16$, and 42 on the heavy-hex lattice of Heron, whose qubits have at most three neighbours. The calibration-aware re-layout places the routed star on well-calibrated qubits. Therefore, Heron has the highest estimated success probability of the lattices (0.87, compared with 0.81 on Willow and 0.72 on Nighthawk), although it needs the most entanglers. On the Emerald twin (Figure~\ref{fig:routelat}a; medians and interquartile ranges of 15 jobs), rejection takes 2.5-3.1\,ms of round-trip time at any width. Routing increases the round-trip time from 4.3\,ms at $k=4$, where the exact layout succeeds, to 43.7\,ms at $k=14$.

\begin{figure}[htbp]
\centering
\includegraphics[width=\textwidth]{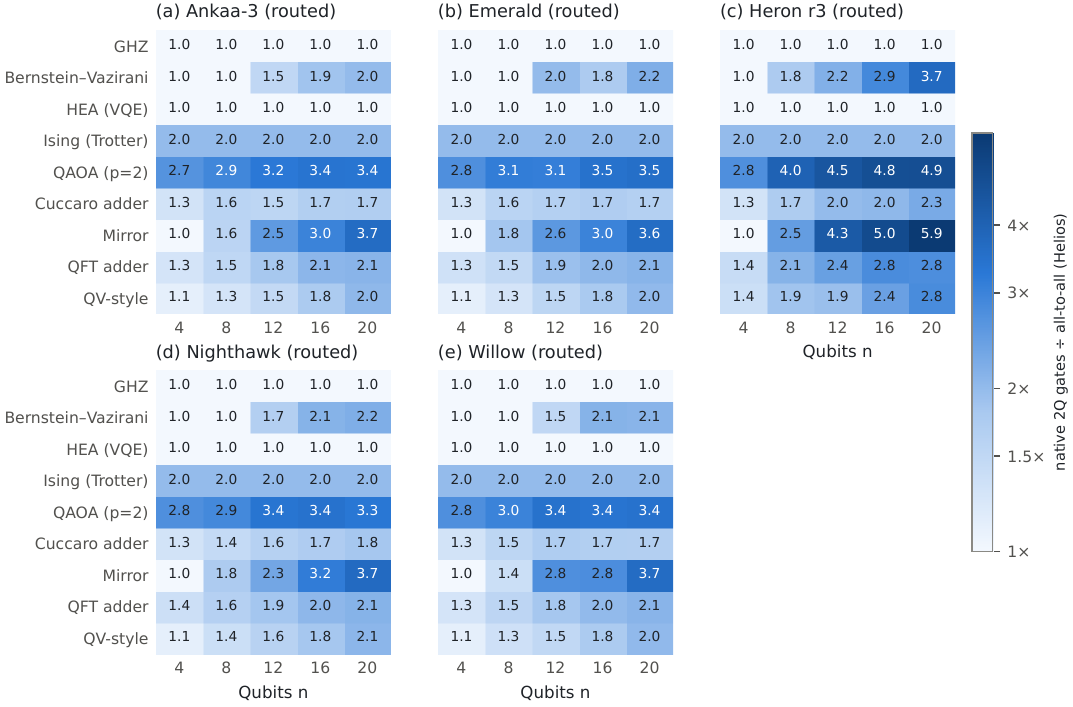}
\caption{Routing overhead: native two-qubit gates on the five lattices relative to all-to-all Helios.}
\label{fig:overhead}
\end{figure}

Figure~\ref{fig:overhead} gives the routing overhead of each family relative to the all-to-all Helios twin. Trotterised Ising has an overhead of $2.0\times$ on every other twin without any SWAP, because each \texttt{rzz} gate needs two native entanglers on these twins. At 20 qubits on the four square lattices, the overhead is about 2.0-$2.2\times$ for the QFT adder, QV-style and Bernstein-Vazirani circuits and 1.7-$1.8\times$ for the Cuccaro adder. It is 3.3-$3.6\times$ for QAOA, whose 3-regular interaction graph is not planar, and 3.6-$3.7\times$ for mirror circuits, whose random pairings need 175-181 SWAPs. On the heavy-hex lattice of Heron, the overhead is $2.8\times$ for the QFT adder and QV-style circuits, $3.7\times$ for Bernstein-Vazirani, $4.9\times$ for QAOA and $5.9\times$ for mirror circuits (328 SWAPs). Therefore, a device with the best two-qubit gates can give worse results on routed workloads than a device with better connectivity.

\begin{figure}[htbp]
\centering
\includegraphics[width=\textwidth]{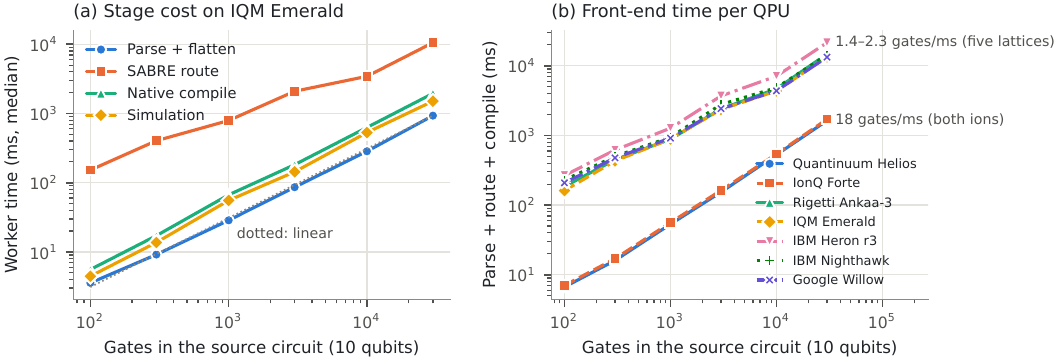}
\caption{Front-end cost versus circuit size: (a) stages on IQM Emerald; (b) parse, route and compile per twin.}
\label{fig:gatescaling}
\end{figure}

The time of the front end grows linearly with the circuit size (Figure~\ref{fig:gatescaling}). At 30\,000 gates, parsing processes 31-33 gates/ms on every twin (0.91-0.96\,s, and the orchestrator repeats it for validation). Native compilation processes 38-42 gates/ms on the trapped-ion twins, 12-18 gates/ms on the square lattices and 6.3 gates/ms on Heron, whose routed circuits are longer. Routing processes 2.6-2.8 gates/ms on the square lattices (10.6-11.4\,s) and 1.9 gates/ms on Heron (15.9\,s). Between 3\,000 and 10\,000 gates, the routing time grows more slowly than linearly, because the automatic number of trials decreases.

\subsection{RQ5: service performance}
\label{sec:s-rq5}
\begin{figure}[htbp]
\centering
\includegraphics[width=\textwidth]{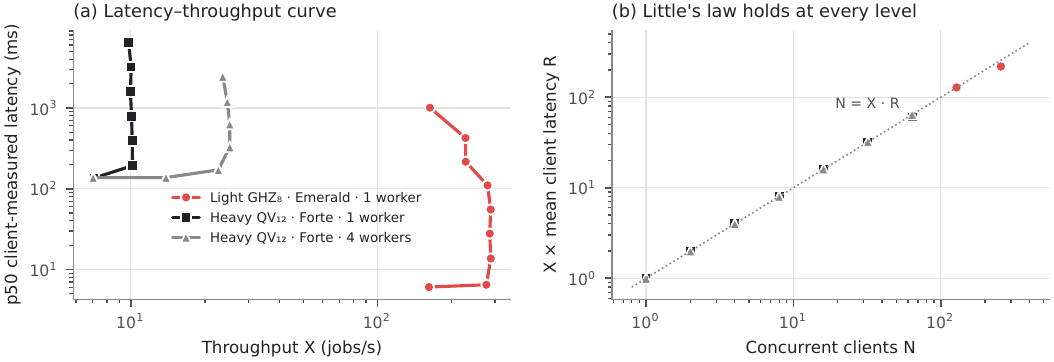}
\caption{(a) Latency-throughput curves; (b) Little's law check at the 23 single-twin load levels.}
\label{fig:little}
\end{figure}

\paragraph{Latency distribution and Little's law.} The latency distributions of Figure~\ref{fig:latency} are narrow (Figure~\ref{fig:routelat}b). The 90th percentile is 1.04-1.14 times the median, and the slowest of 700 jobs took 10.5\,ms. Figure~\ref{fig:little} shows the latency-throughput curves and the test of Little's law at the 23 load levels with a single twin. The largest deviation over all 59 levels, 14.8\%, occurs for light jobs on one twin with 256 clients, which is the most overloaded level.

\begin{figure}[htbp]
\centering
\includegraphics[width=\textwidth]{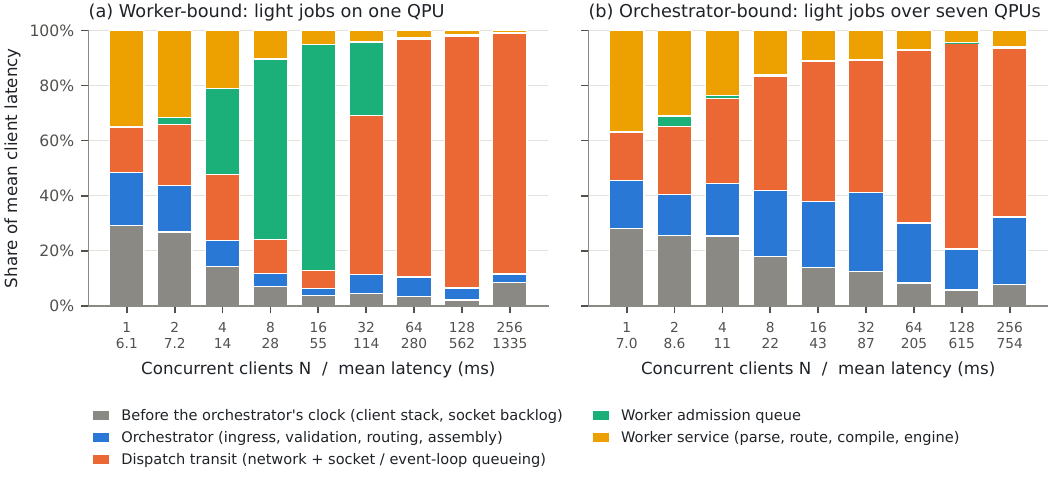}
\caption{Where a job waits as load rises: (a) worker-bound; (b) orchestrator-bound.}
\label{fig:queue}
\end{figure}

\paragraph{Location of the queue.} The additive decomposition shows where jobs wait as the load increases (Figure~\ref{fig:queue}). With light jobs on one twin, jobs wait in the admission queue of the worker (65\% of the client latency at 8 clients and 82\% at 16 clients). With more clients, they wait in dispatch transit (58\% at 32 clients and 86\% at 64 clients), that is, in socket backlogs and in the event loop of the orchestrator. When the jobs are distributed over seven twins, the workers have free capacity, and the queue forms in the dispatch path of the orchestrator. Its share increases from 18\% at one client to 51\% at 16 clients and 75\% at 128 clients.

\begin{figure}[htbp]
\centering
\includegraphics[width=\textwidth]{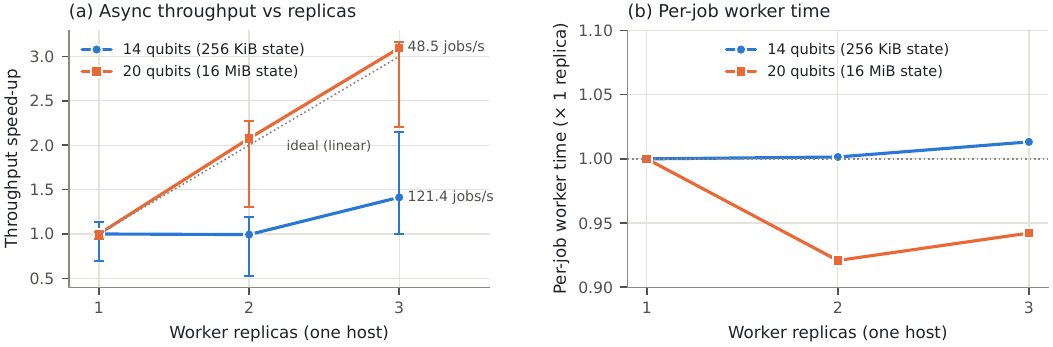}
\caption{Asynchronous throughput versus worker replicas: (a) speed-up, median and range of five runs; (b) relative per-job worker time.}
\label{fig:async-scaling}
\end{figure}

\paragraph{Asynchronous scaling.} Figure~\ref{fig:async-scaling} and Table~\ref{tab:asyncscaling} use the IonQ Forte twin, star GHZ circuits, 64 shots and 16 concurrent clients, and give the median of five runs. The throughput of 20-qubit jobs, whose state does not fit in the cache, increases linearly with the number of replicas, and the worker time per job does not increase, because the fused engine reads and writes the state once per block. The 14-qubit jobs, whose state fits in the cache, take only 4.2-4.3\,ms of worker time. Therefore, the asynchronous dispatch path of the single orchestrator, which handles every submission, claim and result, takes most of the time of each job, and single runs differ by a factor of two to four.

\begin{table}[htbp]
\caption{Asynchronous throughput versus worker replicas (IonQ Forte twin; median of five runs).}
\label{tab:asyncscaling}
\centering
\small
\rowcolors{2}{QPUTwinStripe}{white}
\begin{tabular}{@{}lrrrr@{}}
\toprule
\rowcolor{QPUTwinHeader}
\textbf{Workload} & \textbf{1 replica} & \textbf{2 replicas} & \textbf{3 replicas} & \textbf{Worker time per job} \\
\midrule
14 qubits (256\,KiB state) & 86 jobs/s & 85 ($0.99\times$) & 121 ($1.41\times$) & 4.2 $\rightarrow$ 4.2 $\rightarrow$ 4.3\,ms \\
20 qubits (16\,MiB state) & 15.7 jobs/s & 32.6 ($2.08\times$) & 48.5 ($3.10\times$) & 55 $\rightarrow$ 51 $\rightarrow$ 52\,ms \\
\bottomrule
\end{tabular}
\end{table}

\begin{figure}[htbp]
\centering
\includegraphics[width=0.7\textwidth]{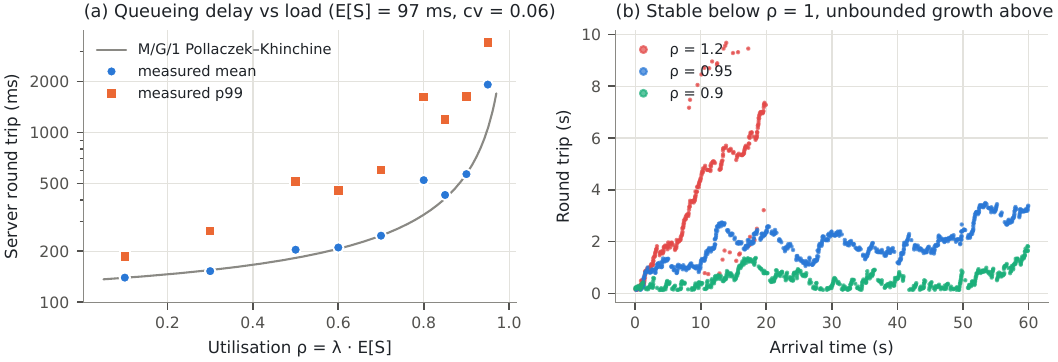}
\caption{Open-loop Poisson load on one worker: (a) M/G/1 prediction versus measurement; (b) response time over time.}
\label{fig:mg1}
\end{figure}

\paragraph{Queueing model.} Under Poisson arrivals at rate $\lambda$, a worker with an almost constant service time ($\mathbb{E}[S]=97$\,ms, coefficient of variation 0.06) is expected to behave as an M/G/1 queue. Its mean response time is given by the Pollaczek-Khinchine formula~\cite{kleinrock1975queueing}:
\begin{equation}
\bar R = R_0 + \frac{\lambda\,\mathbb{E}[S^2]}{2(1-\rho)},\qquad \rho=\lambda\,\mathbb{E}[S].
\end{equation}
The measured mean agrees with the prediction within 0.1-1.7\% at $\rho=0.1$, 0.3, 0.6, 0.7 and 0.9 (246.9\,ms measured against 247.1\,ms predicted at $\rho=0.7$), within 5\% at $\rho=0.85$ and within 12\% at $\rho=0.5$ (Figure~\ref{fig:mg1}). Close to saturation, single measurement windows vary more: the measured mean is 60\% higher than the prediction at $\rho=0.8$ and 82\% higher at $\rho=0.95$. The reason is that a finite window contains few busy periods of the queue, and the relaxation time of the queue grows as $(1-\rho)^{-2}$. Above saturation ($\rho=1.2$), the response time increases without limit by 0.32\,s per second of overload.

\begin{figure}[htbp]
\centering
\includegraphics[width=\textwidth]{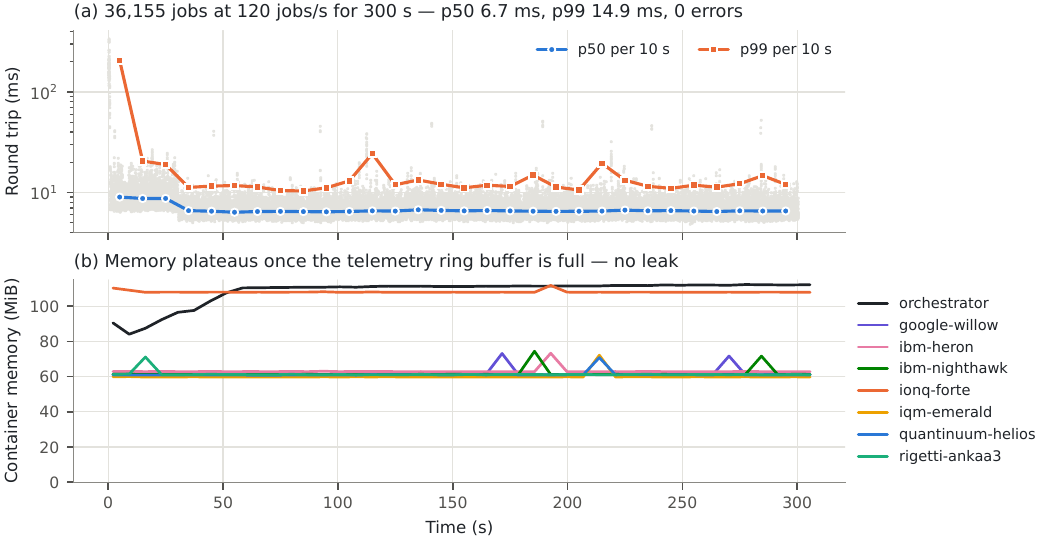}
\caption{Five-minute soak at 120 jobs/s: (a) round-trip p50 and p99; (b) container memory.}
\label{fig:soak}
\end{figure}

\begin{figure}[htbp]
\centering
\includegraphics[width=\textwidth]{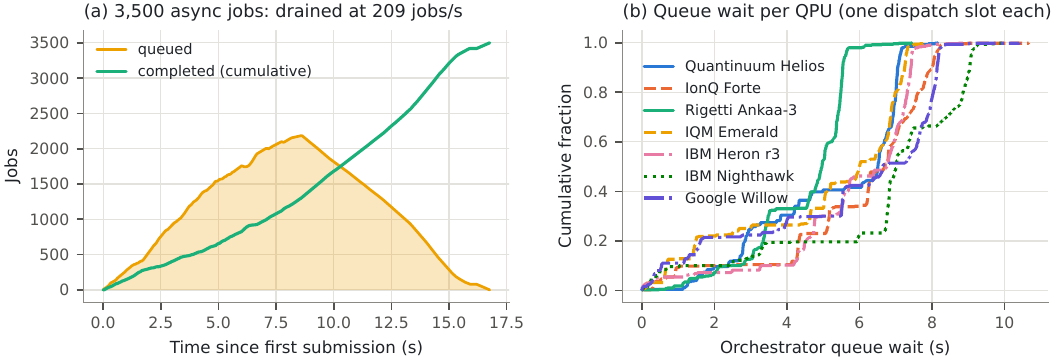}
\caption{Burst of 3\,500 asynchronous jobs, 500 per twin: (a) queued and completed jobs; (b) queue-wait CDF per twin.}
\label{fig:burst}
\end{figure}

\begin{figure}[htbp]
\centering
\includegraphics[width=0.6\textwidth]{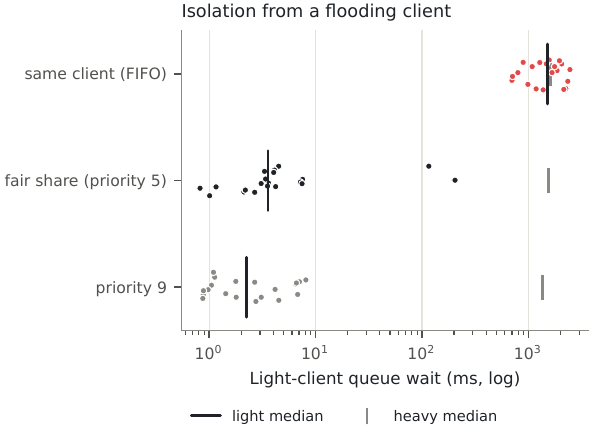}
\caption{Queue wait of a light client while another floods the Forte twin, under three scheduling policies.}
\label{fig:fair}
\end{figure}

\begin{figure}[htbp]
\centering
\includegraphics[width=\textwidth]{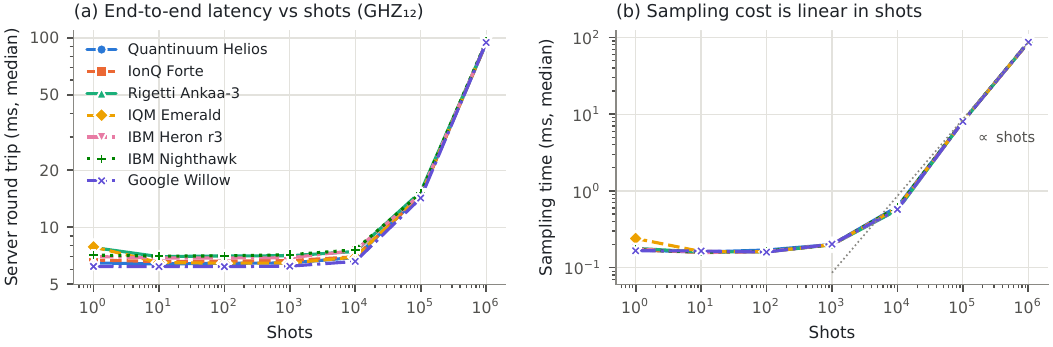}
\caption{Shot scaling of a 12-qubit GHZ job: (a) round trip; (b) sampling time.}
\label{fig:shots}
\end{figure}

\paragraph{Soak, burst, fairness and shots.} A five-minute soak test at 120 jobs/s over all seven twins (Figure~\ref{fig:soak}) completed 36\,155 jobs without an error. The server-side median was 6.7\,ms and the 99th percentile was 14.9\,ms. The median was between 6.4 and 9.0\,ms in every ten-second window, and the 99th percentile was at most 24.4\,ms after the first window, in which the system warmed up. The memory of the orchestrator increased from 84-91\,MiB to 110\,MiB in the first 60\,s, while its telemetry buffer of 10\,000 records filled, and then stayed at 110-112\,MiB. The memory of the workers did not change. A burst of 3\,500 asynchronous jobs, 500 per twin (Figure~\ref{fig:burst}), was accepted in 9.7\,s (362 jobs/s, median 7.8\,ms per acceptance with 16 concurrent submitters). At most 2\,188 jobs were in the queue, and all jobs completed within 16.8\,s, at 209 jobs/s overall and 269 jobs/s after the submission ended. When one client submits 300 jobs to the IonQ Forte twin (Figure~\ref{fig:fair}), the median wait of a light client is 1\,519\,ms (maximum 2.45\,s) with first-come-first-served ordering, 3.6\,ms with fair sharing and 2.2\,ms (maximum 8.1\,ms) at priority nine. The maximum of 204\,ms with fair sharing comes from a short pause in which no job of either client completed; we did not find the cause of this pause. The response time does not depend on the number of shots up to $10^4$ shots (6.2-7.9\,ms). For more shots, the sampling time grows linearly by about 86\,ns per shot (93-96\,ms in total at $10^6$ shots), while the response size stays at about 3.1\,kB, because only the counts are returned (Figure~\ref{fig:shots}).

\paragraph{Saturated host.} In the test of Figure~\ref{fig:saturation}, the light jobs arrived as a Poisson process, and the 28-qubit jobs were brickwork circuits with 12 layers. All 28-qubit jobs ran in the single-buffer mode, because two buffers did not fit in the memory limit of the worker, and all oversized jobs were refused with a resource-limit error. The median of the light jobs measured at the client was 4.9\,s, because the single load-generating process ran on the same saturated host and also waited for CPU time. When the host is not saturated, the client and server medians agree within 1.5\,ms (soak test). The memory use stayed well below the 62.8\,GiB of the host, because the memory guard of each worker keeps free memory.

\subsection{RQ6 and RQ7: cross-validation and vendor workflows}
\begin{figure}[htbp]
\centering
\includegraphics[width=\textwidth]{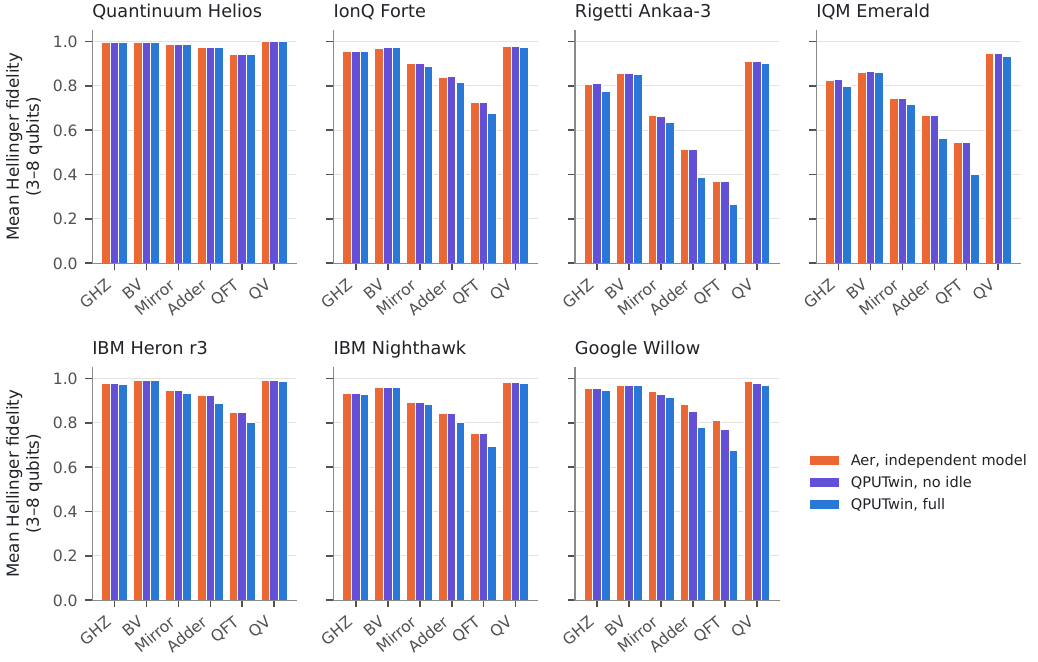}
\caption{Mean Hellinger fidelity per circuit family for the independent Aer model and \qputwin{} with and without idle noise, on identical circuits.}
\label{fig:xvalfamily}
\end{figure}

The independent Aer model of Section~\ref{sec:evaluation} is built with the channel functions of Qiskit. Its depolarising terms reach each published fidelity to $10^{-9}$, and each case uses 100\,000 shots. Figure~\ref{fig:xvalfamily} gives the mean fidelity of each circuit family for the independent model and for \qputwin{} with and without idle noise. In the comparison with the IBM models, neither model applies idle noise to an unscheduled circuit, so both models are compared under the same conditions. The thermal model of Google applies idle noise to the qubits in every moment, so the Willow twin is compared with its full model. The maximum differences from the IBM models are 0.007 on Heron and 0.011 on Nighthawk. The twin built from device medians has a total-variation distance 2.8 and 4.8 times larger than the per-qubit twin on Heron and Nighthawk. The reason is that the calibration-aware re-layout places circuits away from the worst qubits of the snapshots, which the medians do not show. The Willow twin applies the per-coupler entangler angle errors of Google as a coherent $\mathrm{PhasedFSim}(\theta,\varphi)$ gate inside the published total error, as the Google model does. The published $\theta$ and $\varphi$ have median magnitudes of 0.022 and 0.037\,rad (up to 0.21\,rad). Without our change, the Cirq model predicts up to 0.095 lower fidelity than the twin.

In the workflow comparison of Section~\ref{sec:rq7}, \texttt{AerSimulator.from\_backend} selects its own method: a density matrix up to eight qubits and noisy statevector trajectories above eight qubits. The simulator objects of each device were created outside the measured time. The fixed cost of Aer at small widths does not grow with the circuit, because the transpiled circuit is defined on all qubits of the device and the noise model on all of its gates. A 14-qubit QFT adder on Heron takes 12.4\,s with \qputwin{} and 131\,s with the vendor workflow. Compared with the density-matrix simulator of Cirq, which we ran up to six qubits, \qputwin{} is equal on a four-qubit mirror circuit and up to $2300\times$ faster in the other cases (for example, 0.14\,s against 314\,s for a six-qubit QAOA job). In the throughput test, the batch contained six families at 4-10 qubits with four seeds, the \qputwin{} replicas ran behind one orchestrator with 16 concurrent clients, and the median job time was 0.15\,s, compared with 0.88-2.5\,s for the vendor workflows.

\end{document}